\documentclass[reprint,twocolumn,secnumarabic,amssymb, aps, pra, a4paper,floatfix,nofootinbib,superscriptaddress]{revtex4-2}

\usepackage{mlmodern}
\usepackage[T1]{fontenc}%
\usepackage{microtype}
\usepackage{graphicx}
\usepackage{textcomp, gensymb}
\usepackage{amsmath, amssymb, amsthm}
\usepackage{nicefrac}
\usepackage{braket}
\usepackage{lipsum}
\usepackage[colorlinks,linkcolor=blue,citecolor=blue,urlcolor=blue,filecolor=black]{hyperref}
\usepackage{wrapfig}
\usepackage[dvipsnames]{xcolor}
\usepackage{wasysym}
\usepackage{outlines}
\usepackage{enumerate}
\usepackage{setspace}
\usepackage{xcolor}
\usepackage[export]{adjustbox}
\usepackage{float}
\usepackage{array}
\usepackage{multirow}
\usepackage{booktabs}
\usepackage{makecell}
\usepackage{siunitx}
\usepackage{tabularx}
\usepackage{subcaption}
\usepackage[scale=0.85]{FiraMono}%
\renewcommand\thesection{\arabic{section}}
\usepackage{appendix}
\usepackage{hyperref}
\usepackage{cleveref}
\usepackage{dsfont}
\usepackage{algpseudocode}
\usepackage[utf8]{inputenc}
\usepackage{verbatim}
\usepackage{transparent}
\usepackage{enumitem}
\usepackage{float}
\usepackage{tikz}
\usepackage{physics}
\AtBeginDocument{\RenewCommandCopy\qty\SI}

\usepackage{subcaption}
\usepackage{pifont}

\newcommand{\valDzone}{\qty{70}{\micro\metre}}
\newcommand{\valLambdaT}{\qty{850}{\nano\metre}}
\newcommand{\valWt}{\qty{700}{\nano\metre}}
\newcommand{\valUslm}{\qty{5}{\mega\hertz}}
\newcommand{\valUmt}{\qty{25}{\mega\hertz}}
\newcommand{\valTload}{\qty{50}{\micro\second}}

\newcommand{\valTauCoef}{0.027}
\newcommand{\valAcc}{\qty{5500}{\metre\per\second\squared}}
\newcommand{\valTcz}{\qty{100}{\nano\second}}
\newcommand{\valTone}{\qty{1}{\micro\second}}
\newcommand{\valTmeas}{\qty{50}{\micro\second}}
\newcommand{\valTcool}{\qty{300}{\micro\second}}
\newcommand{\valTreset}{\qty{20}{\micro\second}}
\newcommand{\valTproc}{\qty{1}{\milli\second}}
\newcommand{\valReload}{\qty{3e4}{\per\second}}
\newcommand{\valAODancArr}{8}
\newcommand{\valAODanc}{16}
\newcommand{\valAODreg}{6}
\newcommand{\valAODinterArr}{3}
\newcommand{\valAODinter}{6}
\newcommand{\valAODtraps}{\ensuremath{10^3}}
\newcommand{\valAODcap}{20}
\newcommand{\valAODtilt}{5}
\newcommand{\valPph}{\num{7.5e-4}}
\newcommand{\valEta}{\ensuremath{10^{-4}}}
\newcommand{\valSigmaI}{\qty{1}{\percent}}
\newcommand{\valTtwo}{\qty{10}{\second}}
\newcommand{\valYR}{\qty{1.81}{\micro\metre}}
\newcommand{\valEpsMax}{\qty{0.062}{\percent}}
\newcommand{\valYstar}{\qty{43.9}{\micro\metre}}

\newcommand{\valD}{7}
\newcommand{\valA}{\qty{17}{\micro\metre}}
\newcommand{\valB}{\qty{2}{\micro\metre}}
\newcommand{\valOmegaMax}{\ensuremath{2\pi\times\qty{11.4}{\mega\hertz}}}
\newcommand{\valW}{\ensuremath{8a}}
\newcommand{\valGx}{\ensuremath{4.5\,a}}
\newcommand{\valGz}{\ensuremath{2.5\,a}}
\newcommand{\valExtent}{\ensuremath{\qty{1.40}{\milli\metre}\times\qty{1.71}{\milli\metre}}}
\newcommand{\valClear}{\ensuremath{2.5\,a}}
\newcommand{\valPitchRow}{\qty{144.5}{\micro\metre}}
\newcommand{\valPitchCross}{\qty{178.5}{\micro\metre}}
\newcommand{\valNsites}{100}
\newcommand{\valNL}{97}
\newcommand{\valNQPU}{\ensuremath{10^4}}
\newcommand{\valNres}{300}
\newcommand{\valTse}{\qty{1.75}{\milli\second}}
\newcommand{\valTreact}{\qty{1}{\milli\second}}
\newcommand{\valDinject}{3}
\newcommand{\valDgrowth}{4}
\newcommand{\valEpsT}{\ensuremath{10^{-3}}}
\newcommand{\valAccInject}{0.92}
\newcommand{\valPfailI}{\num{2e-7}}
\newcommand{\valPfailH}{\num{4e-7}}
\newcommand{\valPfailS}{\num{1.5e-6}}
\newcommand{\valPfailCX}{\num{1.8e-6}}

\newcommand{\valThop}{\qty{0.33}{\milli\second}}
\newcommand{\valTmoveRow}{\qty{0.42}{\milli\second}}
\newcommand{\valTmoveCross}{\qty{0.46}{\milli\second}}
\newcommand{\valTseBegin}{\qty{1.12}{\milli\second}}
\newcommand{\valTseEnd}{\qty{0.63}{\milli\second}}
\newcommand{\valTrefill}{\qty{1.34}{\milli\second}}
\newcommand{\valTcx}{\qty{2.1}{\micro\second}}
\newcommand{\valTsl}{\qty{3.40}{\milli\second}}
\newcommand{\valThRot}{\qty{3.61}{\milli\second}}
\newcommand{\valHmoves}{9}
\newcommand{\valTgrow}{\qty{5.25}{\milli\second}}

\newcommand{\valPC}{\ensuremath{10^{-2}}}
\newcommand{\valIdleMax}{\qty{10}{\milli\second}}
\newcommand{\valGammaF}{0.05}
\newcommand{\valAf}{970}
\newcommand{\valFactRounds}{20}
\newcommand{\valTfact}{\qty{72}{\milli\second}}%
\newcommand{\valFTmin}{\num{5e-6}}
\newcommand{\valFT}{\num{6.5e-6}}
\newcommand{\valNidle}{9}
\newcommand{\valEpsDist}{\num{2e-6}}
\newcommand{\valPacc}{0.985}
\newcommand{\valSfOwn}{20}
\newcommand{\valSfShared}{10}
\newcommand{\valStack}{3}

\newcommand{\tablestyle}{\centering\small
  \setlength{\tabcolsep}{4pt}\renewcommand{\arraystretch}{1.1}}
\begin{document}

\title{Stacked-plane neutral-atom architecture for efficient fault-tolerant execution: \\ Instruction-set-level capabilities of a megaquop instance}
\author{Antoine Cornillot}
\author{Paul Rousset-Rouard}
\author{Evan Philip}
\author{Henrique Silverio}
\author{Pauline Mathiot}
\author{Victor Onofre}
\author{Igor O. Sokolov}
\author{François-Marie Le Régent}
\author{Loic Henriet}
\author{Mourad Beji}
\affiliation{Pasqal}
\author{Philippe Faist}
\affiliation{Dahlem Center for Complex Quantum Systems, Freie Universität Berlin}
\author{Pascal Scholl}
\author{Louis Vignoli}
\email{louis.vignoli@pasqal.com}
\affiliation{Pasqal}

\date{December 23, 2026}

\begin{abstract}
Fault-tolerant quantum computers perform syndrome extraction continuously.
We propose a neutral-atom architecture designed to make the syndrome extraction cycle simple, efficient, and scalable.
Atoms sit in planes stacked along the third dimension, each plane equipped with its own set of controls, which spatially separates atom loading, readout, and processing.
Every ancilla then makes the same short hop between planes, whatever the size of the array.
Instead of fixed zones, selective sequential illumination of strips of atoms enables high-fidelity entangling gates with strip-level addressability.
The architecture is independent of the error-correcting code used for fault-tolerant execution.
We describe a concrete instance of the architecture, a megaquop-capable processor holding up to 100 distance-7 surface-code patches, and define its programming layer with a companion logical instruction set architecture (ISA).
With this ISA, we evaluate the fault-tolerant arithmetic capability of the processor: we compile adders and magic-state factories at increasing levels of detail, from Clifford+T logical circuits to synchronized ISA programs, and find the largest computation allowed by the processor.
Within a failure probability of $10^{-2}$, the processor runs a 22-bit adder in \qty{3.6}{\second}.
The same methodology applies to any architecture described by such an ISA.
Because the architecture is independent of the code, high-rate codes would make the processor more cost-efficient.
\end{abstract}

\maketitle

\section{Introduction}

Fault-tolerant quantum computing (FTQC) based on quantum error correction (QEC) is required by the applications with the strongest quantum advantage guarantees, which need thousands of logical qubits and billions of gates~\cite{gidney2021, beverland2022, Gidney2025,schrottenloherOptimizedPointAddition2026}.
A megaquop machine~\cite{Preskill2025}, which runs $10^6$ logical operations before a failure, is an intermediate milestone towards this regime of fault-tolerant application-scale quantum computing (FASQ)~\cite{eisert2026mindgapsfraughtroad}.
It also tests logical computing schemes and their scaling towards FASQ.

Neutral atoms support a fault-tolerant architecture for universal quantum computation~\cite{Bluvstein_2025}, arrays of 6,100 coherent qubits~\cite{Manetsch2025}, and continuous operation of a 3,000-qubit array~\cite{Chiu2025}.
Syndrome extraction is the main activity of a fault-tolerant processor, so the hardware should make it cheap at any array size.
Fault tolerance also requires that the time between two rounds of syndrome extraction does not grow with the size of the processor.

Zoned architectures give each operation its own region of the array, where shared beams act on many atoms in parallel.
Processors with storage, entangling and readout zones have run logical circuits and repeated error correction~\cite{Bluvstein2023, Bluvstein_2025}, and dedicated compilers schedule the moves between zones~\cite{lin2025zac, Stade_2025}.
Aasen et al.~\cite{Aasen2026} compile the full cycle of a zoned surface-code memory, from gates and imaging to the replacement of lost atoms.
Sunami et al.~\cite{sunami2025transversalsurfacecodegamepowered} argue that zones placed side by side in a plane cannot keep the cycle time constant at large scale, because atoms travel further between larger zones.

Other proposals reduce or avoid the transport between zones.
Sunami et al.\ extract syndromes in place, with locally addressed gates and measurements.
Bergonzoni et al.~\cite{Bergonzoni2026} replace most of the transport with static buses of mediator atoms, which connect neighboring patches.
Both select the interacting atoms with locally addressed beams, which goes somewhat against a main strength of neutral atoms, the native parallelism of operations by optical multiplexing.

We keep the zones for this parallelism, and stack them along the third dimension so that the distance between them does not depend on the size of the array.
Huang et al.~\cite{Huang2026piqasso} also stack storage, entangling and readout planes, and compile physical circuits that run up to 7.3 times faster than on a planar layout.

We design our architecture for error correction: quantum information stays in one plane, transfers between planes need not preserve coherence, and a reservoir plane replaces lost atoms.
We make three contributions.
First, we describe a stacked-plane architecture that makes syndrome extraction cheap and scalable, with ancilla travelling a fixed distance at each processor size (Sec.~\ref{sec:hw_architecture}).
Three planes along the tweezer axis separate reservoir, readout, and gates, so that atoms travel a fixed distance between the plane where gates act and the plane where qubits are read out.
Sequential illumination, one strip of atoms at a time, keeps the laser intensity high on large arrays, for fast and high-fidelity entangling gates.
Second, we instantiate it as a surface-code processor with $10\times10$ patches of distance 7, which targets the megaquop regime (Sec.~\ref{sec:archi_surface_code}), and we define an instruction set architecture (ISA) for it (Sec.~\ref{sec:isa}).
The ISA is high-level for atoms and low-level for logical qubits, enabling programming of logical circuits while still capturing the dominating execution costs in atoms, time and error.
Third, we use the ISA to determine the arithmetic capability of this processor on a ubiquitous adder subroutine (Sec.~\ref{sec:arithmetic}).

A processor of this size can run only small complete applications.
For example, it would factor semiprimes of a few digits only.
We therefore benchmark it on a building block of larger applications, the ripple-carry adder of Gidney~\cite{Gidney2019}.
It fits in small processors but still requires non-trivial fault-tolerant features and magic states.
The width of the largest adder that the processor can run with a moderate failure rate measures its logical capability.
Within a failure probability of $10^{-2}$, our processor adds two 22-bit numbers in \qty{3.57}{\second}.
Still, we have started to probe the impact of the stacked plane idea we develop here on much larger circuits while using high-rate codes~\cite{Zink2026}.

We want to stress that the surface code, not the number of atoms, limits the processor instance that we describe in~\Cref{sec:archi_surface_code} to small applications.
Cain et al.~\cite{Cain2026} estimate that about 10{,}000 atoms can run Shor's algorithm on 256-bit elliptic curves (ECC-256)~\cite{Babbush2026} by using high-rate codes~\cite{Bravyi2024, xu2023constantoverheadfaulttolerantquantumcomputation}.
Khan et al.~\cite{Khan2026} find a similar number, 11{,}495 atoms, for the dynamics of a 100-site Ising model.

Here, we choose to explore the proposed architecture with surface code for simplicity.
It is a very well described code, and its transversal gates have a tested logical noise model~\cite{Ismail_2026} allowing us to conduct the analysis of~\Cref{sec:results}.
The architecture itself does not depend on this choice.

\section{Stacked-plane architecture with sequential Rydberg illumination\label{sec:hw_architecture}}

This section describes the quantum processing unit (QPU) architecture independently of the error-correcting codes used on top of the physical qubits.

\begin{figure*}
  \centering
  \begin{subfigure}[t]{0.45\textwidth}
    \subcaption{}\label{fig:arch-a}
    \includegraphics[width=\linewidth]{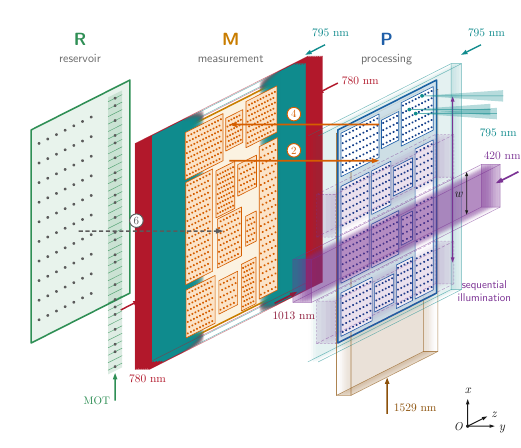}
  \end{subfigure}\hspace{4mm}%
  \begin{subfigure}[t]{0.45\textwidth}
    \subcaption{}\label{fig:arch-b}
    \includegraphics[width=\linewidth]{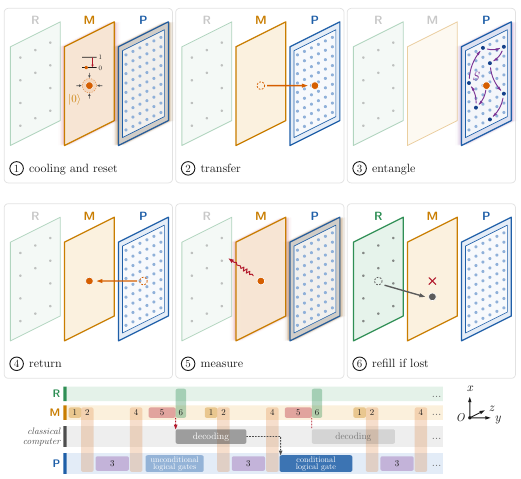}
  \end{subfigure}
  \caption{\textbf{Stacked plane neutral-atom architecture.}
  \textbf{(a)}~The atomic register is organized in three planes stacked along the tweezer axis $Oy$, as in a \emph{mille-feuille}~\cite{millefeuille}.
  An optical lattice from the MOT chamber feeds the reservoir plane~\textsf{R} along $Ox$.
  The measurement plane~\textsf{M} holds the ancilla qubits, which imaging and cooling light at \SI{780}{\nano\metre} (red sheet) reads out, checks for loss and resets to $|0\rangle$.
  The processing plane~\textsf{P} holds the data atoms in code blocks of various sizes and shapes, which stand for any choice of code.
  Each data block has an ancilla block, here shown in~\textsf{M}. A \SI{1529}{\nano\metre} light sheet on~\textsf{P} (brown) shelves the data qubits from the \SI{780}{\nano\metre} light while~\textsf{M} is imaged. Rydberg excitation uses counter-propagating \SI{420}{\nano\metre} and \SI{1013}{\nano\metre} beams along $Oz$, shaped into a light sheet of width $w$ along $Ox$ that covers a strip of qubits and is illuminated sequentially along $Ox$ (opaque: current row; shaded: previous and next rows, same width). Qubits are placed only within the sheet's flat-top strips, which are separated by gaps that absorb the flat-top imperfect extinction at boundaries, so that neighboring qubits stay dark. A code block may span over several rows. Local Raman beams at \SI{795}{\nano\metre} propagate along $Oy$. Arrows are numbered as the steps in~\textbf{(b)} and show inter-plane transfers.
  \textbf{(b)}~Life cycle of an ancilla. (1)~In~\textsf{M}, the ancilla is cooled and reset to $\ket{0}$; (2)~it is transferred to~\textsf{P}; (3)~it takes part in the syndrome-extraction circuit with the data qubits supporting a stabilizer~$S$; (4)~it returns to~\textsf{M}; (5)~fluorescence imaging reads it out as $\ket{0}$, $\ket{1}$ or lost; (6)~if it was lost, a fresh atom is brought from~\textsf{R} to take its place, ready for step~(1) of the next round. During the cooling and imaging steps (1) and~(5), the \SI{1529}{\nano\metre} sheet shelves the data atoms in~\textsf{P} from the \SI{780}{\nano\metre} light. Bottom: timing of three consecutive rounds. The inter-plane moves (2) and~(4) involve both planes. As an illustration, the outcomes of one round are decoded while the next round runs, and the decoder may then trigger a conditional logical Clifford gate in~\textsf{P}.}
  \label{fig:architecture}
\end{figure*}

The processor uses rubidium atoms individually trapped in optical tweezers.
Inside the computing chamber, rubidium atoms are cooled in a magneto-optical trap (MOT) and optical lattices transport them from the MOT to the computing atomic register, providing a controlled, continuous flow of single atoms~\cite{Chiu2025}.
There, atoms sit in three planes stacked along the tweezer axis (\Cref{fig:arch-a}), each equipped with different sets of controls suiting fault-tolerant computing.
We describe the atomic register (Sec.~\ref{sec:register}), the operations in the processing plane (Sec.~\ref{sec:operations}) and the mapping of logical qubits and QEC rounds onto the register (Sec.~\ref{sec:qec_cycle}). We then define the primitives and the cost model (Sec.~\ref{sec:primitives}), on which the surface-code instance of Sec.~\ref{sec:archi_surface_code} and the ISA of Sec.~\ref{sec:isa} build.

\subsection{Atomic register architecture\label{sec:register}}
The atomic register is organized in three dimensions (\Cref{fig:arch-a}).
We define three orthogonal axes. Along the continuous-reloading axis $Ox$, a flow of cold atoms enters the computing chamber. The tweezers propagate along $Oy$, and an external magnetic field sets the quantization axis $Oz$.
Traditional tweezer architectures use two dimensions and leave the tweezer axis unused, although static arrays extend along it~\cite{Barredo2018, Schlosser2023} and nuclear-spin qubits have been manipulated plane by plane~\cite{Kusano2025}.
We use it to stack three planes, spaced by $\Delta_{\mathsf{P}\mathsf{M}} \sim \valDzone$ (\Cref{tab:hardware}).
We discuss how we set this spacing in \Cref{app:spacing}.
Each plane has its own function, depending on the laser beams focused on it:
\begin{itemize}
	\item The reservoir plane $\mathsf{R}$ receives and stores freshly trapped atoms from the continuous flow from the optical lattice to tweezers. Acting as a reservoir, it replaces atoms lost during the computation.
	\item The measurement plane $\mathsf{M}$ reads out the qubit states and detects atom losses. It also cools and resets atoms after measurement.
	\item The processing plane $\mathsf{P}$ hosts the quantum gates. Quantum information is processed and actively preserved in this plane.
\end{itemize}
Spatial light modulators (SLMs) create the static traps of $\mathsf{P}$ and $\mathsf{R}$. Atoms move between planes in the tweezers of acousto-optic deflectors (AODs)~\cite{bluv2021}, whose focus is translated along $Oy$~\cite{Lu2026, Picard2026, Guo2025} (Appendix~\ref{app:transport}).
Being an active field of research and engineering, other technological solutions may be considered in the future for fast atom movement in 2D and 3D.

An atom moving between $\mathsf{P}$ and $\mathsf{M}$ travels $\Delta_{\mathsf{P}\mathsf{M}}$ whatever the size of the array, whereas in a planar layout the readout zone moves away as the computation zone grows.
The inter-plane part of the QEC cycle therefore does not slow down on large arrays, which addresses a key limitation of current movement-based neutral-atom devices~\cite{sunami2025transversalsurfacecodegamepowered}.
Moves inside a plane remain, and their length follows the geometry of the code blocks.

Let us mention the recent experimental work of Duan et al.~\cite{Duan2026}, where authors suggest that such 3D separated zones would let one plane be measured while another stores qubits.

\subsection{Operations in the processing plane\label{sec:operations}}
We now detail the processing plane, where most quantum operations take place.

Single-qubit gates use local Raman beams at \SI{795}{\nano\metre} propagating along $Oy$, which address qubits arbitrarily~\cite{Bluvstein2023}.
A global Raman beam covering the whole plane and propagating along $Oz$ provides in particular dynamical decoupling~\cite{Levine2022}.

Two-qubit CZ gates use the Rydberg blockade.
A two-photon transition at \SI{1013}{\nano\metre} and \SI{420}{\nano\metre}, with counter-propagating beams along $Oz$ and a flat-top profile, excites atoms to Rydberg states~\cite{Evered2023}.
AOD movements bring atom pairs within the blockade distance $b$, which selects the pairs that undergo a CZ.

The two-qubit gate fidelity depends strongly on the laser intensity at the atoms, which seems incompatible with large arrays.
Existing demonstrations focus the Rydberg beams on a narrow entangling zone~\cite{Bluvstein2023, Bluvstein_2025}, at the cost of many atom movements from and to the zone, which limits the QPU speed.
We instead sweep a flat-top Rydberg light sheet along $Ox$ and illuminate the atoms strip by strip, each strip having a width $w$ (\Cref{fig:arch-a}).
The laser then works during a larger fraction of the cycle: Cain et al.~\cite{Cain2026} note that current experiments use it about 0.1\% of the time, and that sweeping the beam could entangle up to $10^3$ times more atoms at high fidelity.

The processing plane is thus organized in strips of width $w$ separated by gaps $g$.
The gaps absorb the imperfect edges of the flat-top profile, so that atoms in neighboring strips stay dark.
We call \emph{strip} the region lit at one sheet position, \emph{block} the atoms that encode one logical qubit, \emph{site} the location of a block (a block can span over multiple sites), and \emph{row} the sites inside one strip.
Atoms outside the lit strip keep their state and receive no CZ.
Combined with atom movement, the sheet therefore addresses CZ gates flexibly: atoms of a lit strip that must not interact can be shelved temporarily into a dark strip via movement.

\subsection{Logical qubits and QEC cycle\label{sec:qec_cycle}}

Logical qubits are encoded in code blocks of data atoms whose stabilizers are measured regularly.
The syndromes are decoded to track the error state of each block and to interpret later logical measurements.
Each data block in $\mathsf{P}$ has a matching ancilla block in $\mathsf{M}$.
Ideally, the code block footprints match the strip width $w$, so that a block stays local to one strip; larger blocks may span several strips.

A syndrome extraction round follows the ancilla life cycle of \Cref{fig:arch-b}, whose step numbers we give in parentheses.
The round starts in \textsf{M}, where the ancillas are cooled, then reset to $\ket{0}$~(1).
They are then transferred to \textsf{P}~(2).
The syndrome extraction circuit is performed between ancilla and data qubits~(3).
According to the code and precise SE circuit, some data and ancilla qubits are swapped, refreshing the physical support of the logical information.
Ancillas are transferred back to \textsf{M}~(4).
They are measured by fluorescence imaging resolving their state between $\ket{0}$, $\ket{1}$, or lost~(5).
Two things now happen in parallel.
In the \textsf{P} plane, execution of the logical circuit can resume.
Unitaries are applied to data qubits, that are moved as necessary.
In parallel, in the \textsf{M} plane, lost ancilla atoms must be refilled before the next syndrome extraction round: fresh, cold atoms are brought from \textsf{R} to \textsf{M}~(6).
Once these two processes are over, a new syndrome extraction round starts.

From the viewpoint of logical qubits, the stacked layout also simplifies the system.
First, a single readout plane needs a single imaging system, as in current neutral-atom devices.
Second, transfers between planes need not preserve coherence. Qubits transferred to $\mathsf{P}$ are always in $\ket{0}$ while those transferred to $\mathsf{M}$ invariably undergo a subsequent $Z$-basis measurement.
Phase errors of the transferred atoms therefore do not matter, and their transfers need no dynamical decoupling.
Third, the continuous reloading is separated from the processing plane, so that the globally addressing gate lasers do not cross the flow of cold atoms, which prevents unwanted charges from photoionization.

\subsection{Primitives and cost model\label{sec:primitives}}
The architecture exposes five primitives to any code.
\begin{itemize}
	\item \emph{Transfer} between planes, in parallel for all atoms of a grid, and \emph{move} inside a plane.
	\item \emph{Single-qubit layer}, local or global, by Raman beams.
	\item \emph{CZ layer}: under a Rydberg pulse, every pair closer than $b$ in the lit strip receives a CZ.
	Strip-selective sequential illumination allows partial addressability of the physical CZ gates.
	\item \emph{Cooling and reset} of the ancillas in $\mathsf{M}$, at the start of a syndrome extraction round, and their \emph{measurement} in $\mathsf{M}$, at its end.
	\item \emph{Refill} of atoms detected as lost from $\mathsf{R}$ to $\mathsf{M}$.
\end{itemize}

{
Three rules constrain a schedule.
First, all atoms in the lit strip see the sheet: pairs closer than $b$ undergo a CZ, and every other atom stays at least a spacing $a$ away from its neighbors, so that the crosstalk remains negligible.
Second, a gate between two blocks needs both blocks in the same strip at the same time; otherwise, one block moves.
Third, readout, reset, and loss detection take place in $\mathsf{M}$ only, so every measured atom crosses planes.

For a rectilinear move of length $\ell$, we estimate the duration as $\tau(\ell)=2\sqrt{\ell/A}$ with $A=\valAcc$.
Moves are decomposed in lengths $\ell_i$ along AODs' axes to be sure not to collide with trapped atoms. A move takes:
\begin{equation}
  T_\text{Move} = T_\text{load} + T_\text{store} + \sum_i \tau(\ell_i), \qquad \tau(\ell) = \valTauCoef\sqrt{\ell},
  \label{eq:move}
\end{equation}
with $\ell$ in meters and $\tau$ in seconds.
With the pick-up and release times of \Cref{tab:hardware}, a hop of $\Delta_{\mathsf{P}\mathsf{M}}$ between planes takes \valThop, and a move to the neighboring site inside a plane, \valPitchRow{} along a row or \valPitchCross{} across rows (\Cref{sec:layout}), takes \valTmoveRow{} or \valTmoveCross.
The ramp makes three quarters of such a move, so that the cost grows with distance, and a schedule gains from short and parallel moves.
The coefficient $\valTauCoef$ scales the onset of atom loss in Ref.~\cite{bluv2021}, \qty{55}{\micro\metre} in \qty{200}{\micro\second} in traps about \qty{4}{\mega\hertz} deep, with the heating of a move, $\propto\ell^2/T^4$, which is the same for every length at this speed.
Our moving AOD tweezers have a depth $U_0^\text{ax}/h = \valUmt$, and the static SLM traps $U_0/h = \valUslm$. A move then adds about $0.4$ motional quanta instead of $6$, and the trap holds about $75$ quanta before losing the atom instead of $30$, so that an atom could make $75/0.4\approx190$ moves before being lost. With a margin of two, it makes $\sim100$ moves before it needs cooling.

Moves run in parallel.
One AOD pair carries any set of patches that move in the same direction along each axis without crossing, and several AOD pairs move disjoint sets of patches at the same time, the move lasting as long as the longest of them.
A gate or an SE round starts only once the move is over, and no move runs during a measurement.
A move that needs more AOD pairs than the processor has is split into successive moves, and a move that finds no free pair, or shares a patch with the move it runs alongside, is serialized after it.
The number of AODs thus bounds the parallelism.
We do not fix it at this stage, because it depends on the code and on the moves that programs run in parallel: we deduce it from compiled programs in \Cref{sec:tweezer_count}.

A CZ layer on $N_\text{s}$ strips takes $N_\text{s}\,T_{CZ}$.
For $T_{CZ} = \valTcz$, this stays below 10\% of one AOD pick-up and release up to $N_\text{s} = 100$ strips, so that sequential illumination does not limit the cycle: transport and measurement do.
\Cref{tab:hardware} lists these hardware parameters; \Cref{sec:archi_surface_code} adds those of the code instance.
}

\begin{table*}
  \caption{Hardware parameters of the architecture, used by every layer above it.
  Values without a reference are choices, estimates or results of this work.
  }
  \label{tab:hardware}
  \tablestyle
  \begin{tabular}{@{}lllll@{}}
    \toprule
    Symbol & Parameter & Value & Ref. & Discussed in \\
    \midrule
    \multicolumn{5}{@{}l}{\emph{Planes and traps}} \\
    $\Delta_{\mathsf{P}\mathsf{M}}$ & spacing between planes & \valDzone & & \Cref{app:spacing} \\
    $\lambda_t$, $w_t$ & wavelength and waist of the tweezers & \valLambdaT, \valWt & & \Cref{app:gaussian} \\
    $U_0/h$ & depth of the static SLM traps & \valUslm & & \Cref{sec:primitives} \\
    $U_0^\text{ax}/h$ & depth of the moving AOD tweezers & \valUmt & & \Cref{sec:primitives}, \Cref{app:transport} \\
    -- & continuous reloading rate & \valReload & \cite{Chiu2025} & \Cref{sec:register} \\
    \addlinespace
    \multicolumn{5}{@{}l}{\emph{Transport}} \\
    $T_\text{load}$, $T_\text{store}$ & AOD pick-up and release & \valTload & & \Cref{eq:move} \\
    $\tau(\ell)$ & ramp of a move of length $\ell$, in SI units & $\valTauCoef\sqrt{\ell}$ & \cite{bluv2021} & \Cref{eq:move} \\
    $A$ & equivalent constant acceleration, $\tau=2\sqrt{\ell/A}$ & $\approx\valAcc$ & \cite{bluv2021} & \Cref{app:transport} \\
    -- & tweezers generated by one AOD pair & up to \valAODtraps & & \Cref{sec:tweezer_count} \\
    \addlinespace
    \multicolumn{5}{@{}l}{\emph{Operations}} \\
    $T_{CZ}$ & Rydberg pulse on one strip & \valTcz & & \Cref{sec:primitives} \\
    $T_H$, $T_S$ & single-qubit layer (Raman) & \valTone & & \Cref{sec:primitives} \\
    $T_\text{Meas}$ & ancilla readout in $\mathsf{M}$ & \valTmeas & & \Cref{app:physical} \\
    $T_\text{cool}$ & ancilla cooling in $\mathsf{M}$ & \valTcool & & \Cref{app:physical} \\
    $T_\text{reset}$ & ancilla reset in $\mathsf{M}$, after cooling & \valTreset & & \Cref{app:physical} \\
    $T_\text{proc}$ & computation of the refill moves from the images & \valTproc & & \Cref{app:physical} \\
    \bottomrule
  \end{tabular}
\end{table*}

These primitives and rules do not depend on the code.
Any code whose blocks fit the strips and whose stabilizer circuits use these primitives runs on the architecture.
\Cref{sec:archi_surface_code} fixes the code, the geometry, and the resulting costs; high-rate codes are left to future work.

\section{Surface-code instance for megaquop computation \label{sec:archi_surface_code}}

We instantiate the architecture of \Cref{sec:hw_architecture} with the rotated surface code at distance $d=7$, to reach the megaquop regime of about $10^6$ logical operations per failure.
Logical error rates below $10^{-6}$ for \emph{all} logical operations would be sufficient, but they are not necessary.
What matters is the error of the whole circuit, which \Cref{sec:arithmetic} evaluates for an adder.

The surface code is expensive in atoms, with an encoding rate $1/d^2$, but it is well understood and combines transversal Clifford gates, high-threshold with low-weight stabilizers, and a local two-dimensional structure~\cite{Dennis_2002, Bravyi_2010, Fowler_2012}.
With transversal logic based on parallel atom movement and optical multiplexing, and algorithmic fault tolerance enabled by correlated decoding~\cite{Cain2024, cain2025fastcorrelateddecodingtransversal, Zhou_2025b}, it needs $\mathcal{O}(1)$ syndrome extraction (SE) rounds per logical Clifford gate~\cite{Zhou_2025b, Ismail_2026}.

To meet the megaquop regime while keeping the hardware requirements within the reasonable envelope of demonstrated technology, we describe an architecture using 10{,}000 atoms operated as $100$ distance-7 rotated surface code qubits.

We first describe the logical qubits and gates (Sec.~\ref{sec:sc_logical}), then derive from them the layout of the processing plane (Sec.~\ref{sec:layout}), before discussing magic state generation (Sec.~\ref{sec:magic}).

\begin{figure*}
  \centering
  \begin{subfigure}[t]{0.48\textwidth}
    \subcaption{}\label{fig:sc-a}
    \includegraphics[width=\linewidth]{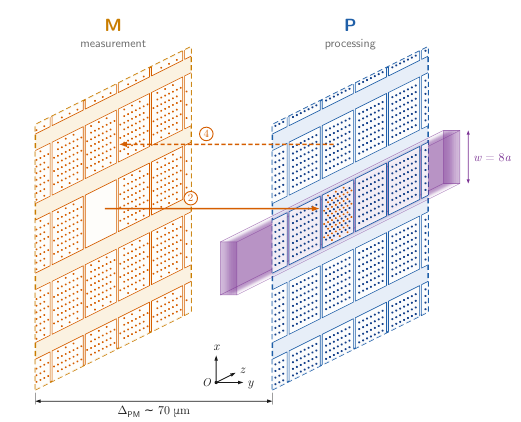}
  \end{subfigure}\hfill
  \begin{subfigure}[t]{0.509\textwidth}
    \subcaption{}\label{fig:sc-b}
    \includegraphics[width=\linewidth]{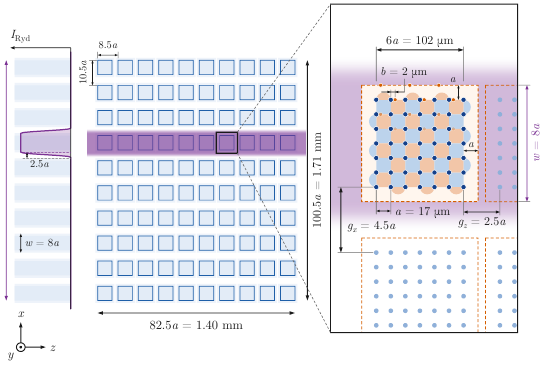}
  \end{subfigure}\\[2mm]
  \begin{subfigure}[c]{0.384\textwidth}
    \subcaption{}\label{fig:sc-c}
    \includegraphics[width=\linewidth]{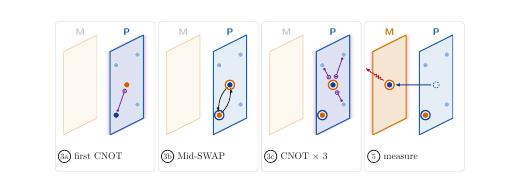}
  \end{subfigure}\hfill
  \begin{minipage}[c]{0.60\textwidth}%
    \centering
    \includegraphics[width=0.50\linewidth]{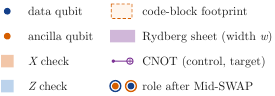}%
  \end{minipage}
  \caption{\textbf{100 $d=7$ surface code instance.}
  \textbf{(a)}~Excerpt of the measurement and processing planes around a few sites; the planes continue beyond the dashed edges, where neighboring blocks are cut. Each site of~\textsf{P} holds a distance-7 rotated surface-code patch (49 data atoms), and the matching site of~\textsf{M} holds its ancilla block (48 ancillas, one per stabilizer). Ancilla blocks move as a whole between the two planes, following the steps of Fig.~\ref{fig:arch-b}: (2)~a block is transferred from~\textsf{M} to~\textsf{P} and interleaves with its data patch; (4)~it returns to~\textsf{M} after syndrome extraction. The Rydberg sheet has width $w=8a$ along $Ox$ ($a=\SI{17}{\micro\metre}$), the footprint of a code block, so that it covers exactly one row of sites.
  \textbf{(b)}~Processing plane organized as $10\times10$ sites, each holding a distance-7 rotated surface-code patch of 49 data atoms spanning $6a\times6a$. During syndrome extraction, each code block, ancillas included, occupies an $8a\times8a$ footprint. Site pitches are $8.5a$ along $Oz$ and $10.5a$ along $Ox$, i.e.\ gaps $g_z=\valGz$ and $g_x=\valGx$ between data patches, and the plane spans $82.5a\times100.5a=\SI{1.40}{\milli\metre}\times\SI{1.71}{\milli\metre}$. One row is lit by the Rydberg sheet, whose flat-top transverse profile $I_\mathrm{Ryd}$ is shown on the left. It covers the code block, spectator ancillas included, and decays to zero inside the $2.5a$ margin between the lit footprints and those of the next row, so that neighboring rows stay dark. Right: zoom on one code block ($X$ and $Z$ checks shaded; dashed: $8a$ footprint, one~$a$ beyond the data on each side), with parts of its neighbors along $z$ and $x$ showing the two gaps. In the top rows, some $X$-check ancillas are drawn to illustrate the spatial extent of the syndrome footprint schedule.
  \textbf{(c)}~Mid-SWAP syndrome extraction, used at every round (Fig.~7 of Ref.~\cite{liu2026achievingoptimaldistanceatomlosscorrection}); it details steps (3)--(5) of the generic ancilla life cycle of Fig.~\ref{fig:arch-b}. Orange: the fresh ancilla atom; dark blue: the data atom $q_1$ it is paired with; light blue: the other data atoms of the plaquette. A ring marks the role an atom takes after the swap (blue: data, orange: ancilla). (3a)~First CNOT, with $q_1$ as control (dot) and the fresh atom as target ($\oplus$); each CNOT is a CZ between Hadamard gates on the target. (3b)~Mid-SWAP: the two atoms exchange positions by shuttling, so that the fresh atom becomes the data qubit and the former data atom becomes the ancilla. (3c)~The former data atom is the target of the three remaining CNOTs, controlled by the other data atoms of the plaquette. It then returns to~\textsf{M}~(4) for fluorescence readout and loss detection~(5), and is replaced if lost, as in step~(6) of Fig.~\ref{fig:arch-b}. The fresh atom stays as data until the next round, where it is swapped out in turn, so that every atom is measured within two rounds.
}
    \label{fig:surfacecode}
\end{figure*}

\begin{table*}
  \caption{Parameters of the distance-7 surface-code instance, on top of the hardware parameters of \Cref{tab:hardware}.
  The durations and failure probabilities of the logical Clifford gates are in \Cref{tab:failure_probabilities}.}
  \label{tab:instance}
  \tablestyle
  \begin{tabular}{@{}lllll@{}}
    \toprule
    Symbol & Parameter & Value & Ref. & Discussed in \\
    \midrule
    \multicolumn{5}{@{}l}{\emph{Code and atom budget}} \\
    $d$ & code distance & \valD & \cite{Ismail_2026} & \Cref{sec:archi_surface_code} \\
    $N_L$ & atoms per live patch: $d^2$ data, $d^2-1$ ancillas & \valNL & & \Cref{sec:sc_logical} \\
    $S_\text{QPU}$ & sites in $\mathsf{P}$, $10\times10$ & \valNsites & & \Cref{sec:layout} \\
    $N_\text{res}$ & spare atoms for continuous reloading & \valNres & & \Cref{sec:magic} \\
    $N_\text{QPU}$ & atoms in the processor, $S_\text{QPU}N_L+N_\text{res}$ & \valNQPU & & \Cref{sec:magic} \\
    \addlinespace
    \multicolumn{5}{@{}l}{\emph{Geometry of $\mathsf{P}$}} \\
    $b$ & distance of a CZ pair & \valB & & \Cref{sec:layout} \\
    $\Omega_\text{max}$ & largest Rabi frequency at distance $b$ & \valOmegaMax & & \Cref{sec:layout} \\
    $a$ & atom spacing in a patch & \valA & & \Cref{sec:layout} \\
    $g_x$, $g_z$ & gaps between patches: between rows ($Ox$), along a row ($Oz$) & \valGx, \valGz & & \Cref{sec:layout} \\
    $w$ & width of the Rydberg sheet & \valW & & \Cref{sec:layout} \\
    -- & clearance from the sheet to the footprints of the next row & \valClear & & \Cref{sec:layout} \\
    -- & site pitch, along and across rows & \valPitchRow, \valPitchCross & & \Cref{sec:layout} \\
    \addlinespace
    \multicolumn{5}{@{}l}{\emph{QEC cycle}} \\
    $\tau_\bullet$ & duration of an SE round & \valTse & & \Cref{app:physical} \\
    $T_\text{react}$ & classical reaction time: decode, commit a fix-up & \valTreact & & \Cref{app:reaction} \\
    \addlinespace
    \multicolumn{5}{@{}l}{\emph{Magic-state inputs}} \\
    $d_\text{inject}$ & injection distance & \valDinject & & \Cref{sec:magic} \\
    $\Delta d_\text{growth}$ & distance gained per growth round & \valDgrowth & & \Cref{app:physical} \\
    $\varepsilon_T$, -- & infidelity and acceptance of an injected $\ket{T}$ & \valEpsT, \valAccInject & \cite{Jacoby_2025, Zhou_2025} & \Cref{app:magic_states} \\
    \bottomrule
  \end{tabular}
\end{table*}

\subsection{Logical qubits and Clifford gates\label{sec:sc_logical}}

A logical qubit is a data patch of $49$ atoms arranged in a square, which realizes the $[[49,1,7]]$ rotated surface code.
Each data patch has a matching ancilla patch of $48$ atoms, one per stabilizer, so that a live logical qubit uses $97$ atoms (\Cref{fig:sc-a}).
The data patch stays in $\mathsf{P}$ and visits $\mathsf{M}$ only at initialization and readout, whereas the ancilla patch follows the life cycle of \Cref{fig:arch-b} in every SE round.

Each SE round uses the Mid-SWAP circuit~\cite{liu2026achievingoptimaldistanceatomlosscorrection} (\Cref{fig:sc-c}); the choice of this circuit and of its schedule is discussed in Appendix~\ref{app:se}.
After the first CNOT, a fresh ancilla atom and its paired data atom exchange roles: the fresh atom joins the data patch, and the former data atom is measured.
Every atom of a data patch is thus replaced within two rounds, which enables atom loss correction without a dedicated reload step.

A round runs as follows.
The ancilla patch, cooled and reset in $\mathsf{M}$, is transferred to $\mathsf{P}$, where it lands at the centers of the plaquettes of its data patch.
The ancillas then visit their four data atoms in turn, with a CZ layer under the Rydberg sheet at each stop and single-qubit layers in between; the mid-SWAP exchanges each fresh ancilla with its first data atom.
The ancilla patch, which now holds the former data atoms, returns to $\mathsf{M}$, where it is imaged.
Its lost atoms are replaced from $\mathsf{R}$,
and transversal logic is performed in $\mathsf{P}$.
Ancillas are then cooled, reset, and start a new round.
The ancillas stay in their own AOD tweezers, which carry them along their axis between $\mathsf{M}$ and $\mathsf{P}$, then within $\mathsf{P}$, so that these moves need no pick-up or release.
At $d=7$, a round lasts $\tau_\bullet=\valTse$ (\Cref{tab:instance}, compiled in Appendix~\ref{app:physical}): the move ramps take $\SI{1.36}{\milli\second}$, the ancilla cooling and reset $\SI{0.32}{\milli\second}$, the ancilla measurement $\SI{0.05}{\milli\second}$, and the gate layers $\SI{9}{\micro\second}$: four CZ layers, each swept over the $N_\text{s}=10$ rows in $10\,T_{CZ}=\SI{1}{\micro\second}$, and five single-qubit layers of $T_H=\valTone$ (\Cref{tab:hardware}).

\begin{figure}
    \centering
    \includegraphics[width=1\linewidth]{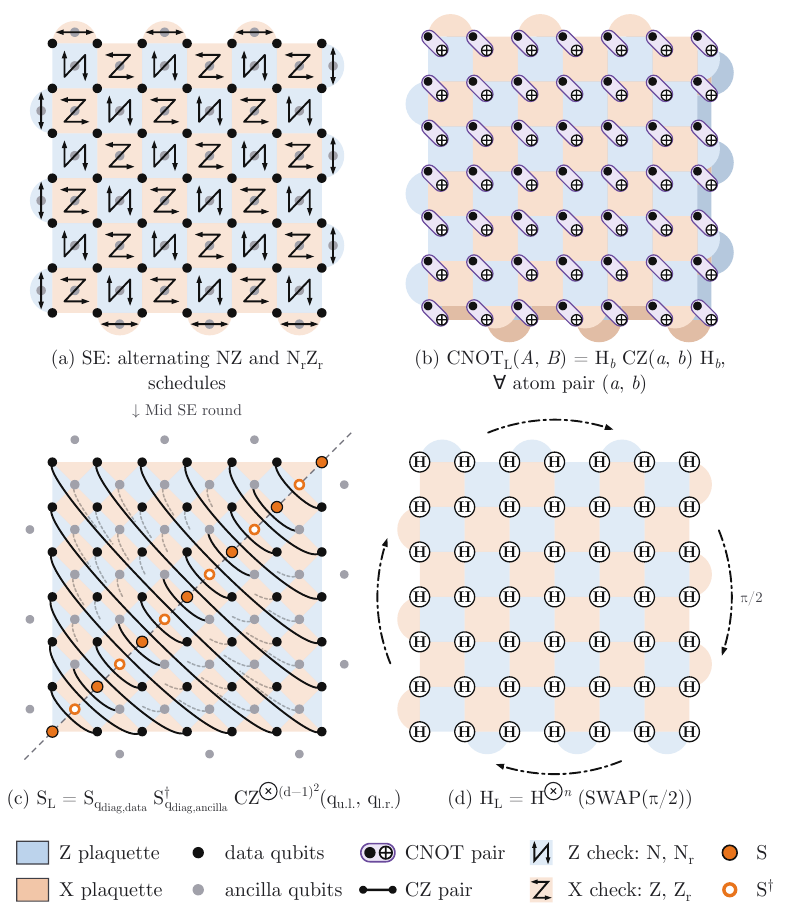}
    \caption{Logical Clifford gates on a distance-7 surface-code patch. (a)~Syndrome extraction with alternating $\rm NZ$ and $\rm N_rZ_r$ schedules to refill every atom loss in $2$ rounds. (b)~Transversal $\rm CNOT_L$ between two stacked patches. (c)~Logical $\rm S_L$ by folding about the diagonal, mid-way through a syndrome-extraction round. (d)~Logical Hadamard: transversal H followed by a $\pi/2$ rotation of the patch.}
    \label{fig:clifford_operations}
\end{figure}

Clifford gates are transversal or fold-transversal.
As stated above, a Clifford gate needs only $\mathcal{O}(1)$ SE rounds, which compensates for the slow SE round of neutral atoms~\cite{Bluvstein_2025}.
The price is a heavier decoding problem~\cite{ikari2026letcnotsoverwhelmdecoder}.
The three generators of the Clifford group $\set{\mathrm{CNOT}, \mathrm{H}, \mathrm{S}}$ are realized as follows (\Cref{fig:clifford_operations}):
\begin{itemize}
    \item $\mathrm{CNOT_L(A,B)}$ between two patches $A,B$ applies $\mathrm{CNOT}(a,b) = \mathrm{H_b} \; \mathrm{CZ}(a,b) \; \mathrm{H_b}$ between the data-atom pairs $(a,b)$.
    \item $\mathrm{H_L} = \mathrm{H^{\otimes{n}}} \; (\mathrm{SWAP(\pi/2)})$ is fold-transversal. It applies a global $\mathrm{H^{\otimes{n}}}$ on the $n= d^2$ data atoms and, depending on context, a $\pi/2$ patch rotation $\mathrm{SWAP(\pi/2)}$. Fast SLMs~\cite{wei202610megahertzspatiallight, bytyqi2026devicemhzraterasteringarbitrary} would make this movement trivial; without them, two consecutive reflections, with a regular then a tilted AOD pair, implement it~\cite{chen2024transversallogicalcliffordgates}.
    \item The phase gate $\mathrm{S_L}$ is more stringent: a fold-transversal $\mathrm{S}$ exists on the rotated code, but at reduced distance $d-1$~\cite{Ismail_2026}; its distance-preserving form requires the unrotated surface code~\cite{Moussa_2016}. As such, it is performed in the middle of an SE round~\cite{chen2024transversallogicalcliffordgates, Ismail_2026}, when ancilla and data patches together form an unrotated code (see Appendix~\ref{app:Logical-protocols} for the alternatives): $\mathrm{S_L} = \mathrm{S^{}_{q_{diag,data}}} \,\mathrm{S^{\dagger}_{q_{diag,ancilla}}} \,\mathrm{CZ^{\otimes{(d-1)^2}}(q_{u. l.},q_{l. r.})} $. The folding here is along the diagonal axis ${q_{diag,data}}+{q_{diag,ancilla}}$, such that upper left ($\mathrm{u.l.}$) qubits interact with their corresponding lower right ($\mathrm{l.r.}$) ones. Boundary ancillas have no partner and idle.
\end{itemize}
The rationale behind these choices and the alternatives considered are given in Appendix~\ref{app:Logical-protocols}.

The ancillas and the data patches use separate AODs.
The ancillas of all the patches are held and moved at once, so the size of the instance sets how many AOD pairs carry them.
The data patches move for the gates and for their transfers to $\mathsf{M}$, and the number of AODs they need depends on how many patches a program moves in parallel.
We give both numbers in \Cref{sec:tweezer_count}, once a program is compiled.

\paragraph{Logical error model.}
We use the logical noise model developed by Ismail et al.~\cite{Ismail_2026} to approximate the logical error rates of logical Clifford gates executed in our architecture.
We recall the error rates in~\Cref{tab:failure_probabilities}.
The independent failure probability of every Clifford gadget at $d=7$ lies between \valPfailI{} and \valPfailCX{}, within a factor~2 of the $10^{-6}$ target.
Reference~\cite{Ismail_2026} verified that this logical noise model was composable, so that error combinatorics at the logical gadget level can be used to approximate the failure probability of logical circuits, as we do in~\Cref{sec:arithmetic}.
Because the gadget failure probabilities differ by a factor~9 across the Clifford gates, the exact gate mix of a circuit matters.

The physical noise model~\cite{Ismail_2026} at the origin of these figures is given in~\Cref{tab:stated-noise-amplitudes}, corresponding to a physical error scale of $p_\text{ph}=\valPph$.
We discuss some details in~\Cref{app:noise_model}.

\paragraph{Atom losses and reloading rate\label{sec:reloading}}
Under the self-imposed budget 10{,}000 atoms manipulated simultaneously, the 100 distance-7 surface-code patches leave 300 atoms, living in the reservoir plane $\mathsf{R}$.

Each SE round measures $100\times48=4{,}800$ ancillas and replaces those found lost.
Assuming the reload rate of \valReload{} demonstrated in Ref.~\cite{Chiu2025}, with a round duration of $\tau_\bullet = \valTse$, up to $52$ lost ancillas can in theory be refilled.
Per the above discussion on heating power of moves in~\Cref{sec:primitives}, the mid-SWAP protocol refreshes each atom, which is cooled after about ten times fewer moves than it would take to lose it.
Regarding CZ gates, for the assumed physical noise model (\Cref{tab:stated-noise-amplitudes}), a round of 16{,}800 CZ gates should lose a single-digit number of ancillas.
Under this accounting, refilling atom losses is thus not an issue.

As long as they are detected and converted into erasure frequently enough during the lifecycle of an atom, losses are easier to decode and correct than Pauli errors~\cite{Freire2026}.
Hence, in practice, design choices may favor protocols with a relatively larger loss rate, increasing the demand for fresh atoms.

\medskip
The next subsection derives the layout of the processing plane from the SE round and from the Clifford gate protocols of~\cref{fig:clifford_operations}.

\begin{table*}
\caption{Clifford gates of the distance-7 instance: physical realization (\Cref{fig:clifford_operations}), duration (Appendix~\ref{app:physical}). Total gadget failure probability is extracted from Ref.~\cite{Ismail_2026}, see Table III there.}
\label{tab:failure_probabilities}
\tablestyle
\begin{tabular}{@{}llcc@{}}
\toprule
Logical gate & Physical protocol & Duration & Failure probability \\
\midrule
$\mathrm{I_L}$  & One SE round & \valTse & \valPfailI \\
\addlinespace[3pt]
$\mathrm{H_L}$  & \makecell[l]{Raman $\mathrm{H}$ on all data atoms; if a two-patch gate follows,\\ $\pi/2$ rotation by two AOD reflections (\valHmoves{} moves)} & \makecell{\valTone,\\ $+\,$\valThRot{} for the rotation} & \valPfailH \\
\addlinespace[3pt]
$\mathrm{S_L}$  & \makecell[l]{Fold along the diagonal mid-SE: tilted-AOD moves,\\ CZ layer, physical $\mathrm{S}$, unfold (8 moves, no dilation)} & \valTsl & \valPfailS \\
\addlinespace[3pt]
$\mathrm{CNOT_L}$ & \makecell[l]{One patch moved onto the site of the other,\\ then $\mathrm{H}$, CZ, $\mathrm{H}$ on atom pairs} & \makecell{\valTcx,\\ plus the move} & \valPfailCX \\
\addlinespace[3pt]
$\mathrm{X_L}, \mathrm{Y_L}, \mathrm{Z_L}$ & Pauli frame update & 0 & --- \\
\bottomrule
\end{tabular}
\end{table*}

\subsection{Layout of the processing plane\label{sec:layout}}
A patch has $7\times7$ data atoms at lattice spacing $a$ and spans $6a\times6a$ along $Ox$ and $Oz$ (\Cref{fig:sc-b}).
Each site of $\mathsf{P}$ holds one patch, and the plane has $10\times10$ sites.

\paragraph{Atom spacing and column gap.}
Three constraints set the geometry.
First, atoms placed close enough at a distance $b$ must interact strongly to allow high-fidelity parallel CZ gates.
Second, neighboring pairs of an SE round must interact weakly to prevent crosstalk errors.
$b=\valB$ is a reasonable pick.
At this value, the blockade of thermally jittering atoms bounds the Rabi frequency to $\Omega_\text{max}=\valOmegaMax$ (Rb, $n=55$, finite-blockade error $10^{-4}$).
At $\Omega_\text{max}$, requiring $a\geq\SI{12.5}{\micro\metre}$ puts the crosstalk error on the worst pair below $10^{-5}$.

Third, the fold of $\mathrm{S_L}$ brings atoms (data and ancillas) of a patch next to each other (\Cref{fig:clifford_operations} (c)), putting the closest pair of atoms at $0.59\,a$.
Its crosstalk error stays below $3\times10^{-5}$ at $\Omega_\text{max}$ for $a\geq\SI{16.4}{\micro\metre}$.
Therefore, the S-gate folding sets the interatomic data spacing.
We take $a=\valA$.

We impose that the gaps between the border data atoms of two neighboring patches be half-integers of $a$.
In doing so, the lattices of two neighbors are shifted by half a spacing and the stray traps of a shared tilted AOD fall between atoms, which lets neighboring patches fold at the same time using the same tilted AOD.
We expand on this in~\Cref{app:physical}, see~\Cref{fig:s_parallel,fig:s_fold}.

Along a row, the boundary ancillas of an SE round sit one spacing out of their patch: a gap of $1.5\,a$ brings them $\SI{6.5}{\micro\metre}$ from an atom of the neighbor, whereas at $g_z = \valGz$ the crosstalk is comparable to the one between data qubits of a same patch.

\paragraph{Sequential illumination and row gap.}
We match the Rydberg sheet width to the patch footprint with $w=\valW$, guaranteeing uniform illumination of data and ancilla for all configurations of the syndrome extraction cycle.
The flat-top edges of the Rydberg sheet must decay to extinction before reaching the footprints of the next row.
Setting $g_x = 2a + \valClear = \valGx$ gives a clearance of \valClear{} to do so.

A data patch of $\mathsf{P}$ therefore occupies a site with a rectangular footprint of $8.5\,a=\valPitchRow$ along the row by $10.5\,a=\valPitchCross$ across rows, and the $10\times10$ sites span $82.5\,a\times100.5\,a=\valExtent$ from the first to the last data atom.

\subsection{Magic-state factories\label{sec:magic}}
The $S_\text{QPU}=\valNsites$ sites of $\mathsf{P}$, each the location of one patch (\Cref{sec:operations}), hold $\valNsites\times\valNL=9{,}700$ atoms in patches, and the processor keeps $N_\text{res}=\valNres$ spare atoms for continuous reloading, for $N_\text{QPU}=\valNQPU$ atoms in total (\Cref{tab:instance}).
Universality requires magic states, and their production occupies a sizable share of these patches. The 100 sites therefore do not give 100 computational qubits. For comparison, Sunami et al.~\cite{sunami2025transversalsurfacecodegamepowered} estimate that a processor with 100 computational qubits at distance 9, running $10^8$ $\rm T$ gates, needs 76{,}500 atoms, about four fifths of them for its factories. Factories here distill magic $\ket{T}$ states with a 15-to-1 circuit tailored for neutral-atom architectures (see \Cref{sec:distillation_circuit} and Ref.~\cite{fazio2025lowoverheadmagicstatecircuits}).
As in Ref.~\cite{Zhou_2025}, $\ket{T}$ state inputs are generated using Lao--Criger~\cite{LaoCriger} injection at low distance ($d_{\mathrm{inject}}=\valDinject$) and augmented using patch growth to $d=7$ (Appendix~\ref{app:magic_states}). Since the distillation output is Clifford-limited, better-performing injection schemes, such as the highly optimized hook injection~\cite{gidney2023cleanermagicstateshook}, were not considered. Key metrics on the distillation circuit, such as the emission rate $\Gamma_f$ (expected $\ket{T}$ states per SE round per factory), require detailed atomic instructions and their respective timings. As such, we report these figures in \Cref{sec:distillation_circuit}.
The medium for conducting such an analysis is the programming layer of our architecture, its companion instruction set architecture.

\section{Instruction Set Architecture (ISA)}
\label{sec:isa}

To estimate the space--time cost of algorithms on the architecture described above, we propose a logical Instruction Set Architecture (ISA) and a software tool that compiles it (Appendix~\ref{app:tool}). Every instruction carries a duration and an atom count derived from a physical model of the machine, so that a program written in the ISA is at the same time a logical circuit description and the support of a space--time cost estimate. The model is written for any code distance $d$, but the numbers quoted below are given at $d=7$ with the device parameters of the surface code instance described above.

\begin{figure}[t]
  \centering
  \includegraphics[width=\linewidth]{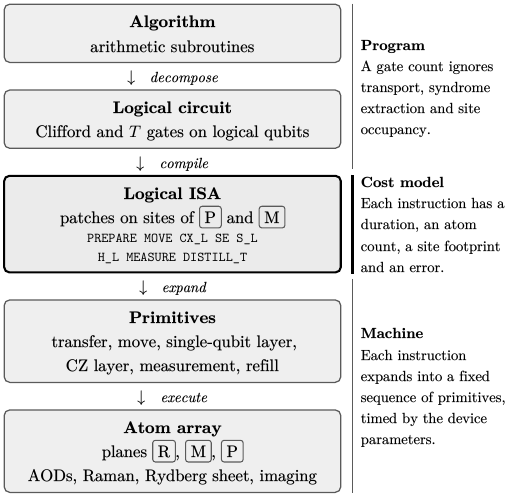}
  \caption{\textbf{The ISA in the quantum stack.} Each layer re-expresses the program in the language of the layer below.
  Costs are counted at the Logical ISA level marked in bold.
  $\mathsf{P}$, $\mathsf{M}$ and $\mathsf{R}$ are the processing, measurement and reservoir planes of Fig.~\ref{fig:architecture}; the ISA does not model $\mathsf{R}$.}
  \label{fig:isa-stack}
\end{figure}

Fig.~\ref{fig:isa-stack} places the ISA in the execution stack of a fault-tolerant computer.
Layered architectures separate the logical qubits and gates that an algorithm uses from the error correction and the physical operations that realize them~\cite{jones2012layered}.
Beverland et al.~\cite{beverland2022} cut such a stack at the ISA: the layers above are program representations, the layers below are machine models.
Our ISA is this interface for the architecture of Sec.~\ref{sec:hw_architecture}.
Its operands are surface-code patches placed on sites of the planes $\mathsf{P}$ and $\mathsf{M}$, which makes it high-level for atoms and low-level for logical qubits.
Two works define such an interface for the transversal surface code on planar arrays.
Sunami et al.~\cite{sunami2025transversalsurfacecodegamepowered} describe the patches as cells on a grid and give the rules of their moves and gates.
From the same company, NAQsim~\cite{ueno2026naqsim} compiles Clifford+T programs to a logical instruction set, adds an SE round after each layer of instructions, and simulates the laser operations and atom moves below.
Both extract syndromes in place with locally addressed Rydberg beams.
Our instructions instead include the transfers between planes and the sequential illumination.
To make our description concrete and self-contained, the explicit physical layer supporting the ISA is described in Appendix~\ref{app:physical}, with detailed physical protocols for ISA instructions.

We count the cost at the ISA level because it is the lowest level at which a program is still a logical circuit and the highest level at which instructions can be assigned a trusted physical cost.
Above it, a gate count assigns a cost to each logical operation, as lattice-surgery instruction sets do in code cycles~\cite{Litinski_2019}.
This misses the cost on neutral atoms, where logical gates are nearly free compared with syndrome extraction and transport.
Transport and syndrome extraction also occupy sites, which a logical circuit does not describe.
Below the ISA, the code layout fixes the atom moves inside each instruction (Sec.~\ref{sec:archi_surface_code}), and the device parameters of Sec.~\ref{sec:primitives} give its duration and atom count.
The ISA eases the programming of algorithms on neutral-atom QPUs: instead of programming $\valNQPU$ physical qubits, we program using $\valNsites$ logical patches. In the future, it can be expected to enable the production of optimized machine-level codes, that would benefit from keeping the structure of the logical computations while going to the physical qubits~\cite{Unrolling2026}. The ISA provides a set of rules for patches of logical qubits, on top of which compilers can be used to go from the logical circuit to an ISA program. Compilers for neutral atom arrays~\cite{Enola, lin2025zac, Stade_2025} could be reused to optimize the placement and routing of the logical patches, as well as the scheduling of logical gates.

Appendix~\ref{app:bell} gives a concrete example of an ISA program, which prepares two patches in a Bell state and reads them out, and illustrates the concepts of this section.
Syndrome extraction takes most of the duration of this program and transport most of the rest, whereas the $\mathrm{CNOT_L}$ is nearly free.

\subsection{Assumptions}

\paragraph{Zones and planes.} The ISA sees the atomic register as zones, each a grid of $n_x\times n_y$ sites that can hold patches. It defines three types of zones. Gates act in an entangling zone $E$, under the Raman and Rydberg beams. Ancillas are initialized and measured in a measurement zone $M$. Patches can idle in a storage zone $S$, out of the Rydberg light.
On the architecture of Sec.~\ref{sec:hw_architecture}, we make the zones coincide with the planes. The entangling zone is the processing plane $\mathsf{P}$, and the measurement zone is the measurement plane $\mathsf{M}$. The programs of this paper use no storage zone, and idle patches stay in $\mathsf{P}$. The reservoir plane $\mathsf{R}$ is not modeled, and fresh atoms are assumed available. In the rest of the paper, we refer to the planes only. Inside a plane, atoms are moved by AOD pairs, along $Ox$ and $Oz$, or by tilted AODs by $45^\circ$, along the diagonals of a patch.

\paragraph{Geometry of a site.} The atom spacing $a$, the CZ pair distance $b$ and the gap $g$ between patches follow from the Rydberg physics of the $\mathrm{CZ}$ gate and from the fold of $\mathrm{S_L}$, derived in Sec.~\ref{sec:layout}. A site of $\mathsf{P}$ is a rectangle of $(d-1)a+g_z$ along a row by $(d-1)a+g_x$ across rows, \valPitchRow{} by \valPitchCross{} at $d=7$.

\paragraph{Patches.} The user programs with data patches. Up to three patches can share a site of $\mathsf{P}$, offset by $\pm b$: two of them to perform a $\mathrm{CNOT_L}$, or the three of them to let them temporarily idle there. A patch is assigned to a site by:
\begin{itemize}
    \item preparing it in $\ket{0}_L\,$, $\ket{1}_L\,$, $\ket{+}_L\,$ or $\ket{-}_L\,$: patches are prepared in $\ket{0}^{\otimes{d^2}}$ or $\ket{+}^{\otimes{d^2}}$ depending on the intended logical state, with no other patch on their lines of $\mathsf{P}$. The preparation is completed by the next SE round of the patches, which can be shared with other patches. The Pauli frame is updated to efficiently reach $\ket{1}_L$ or $\ket{-}_L\,$;
    \item injecting a $\ket{T}$ state at distance $d_{\mathrm{inject}}$, post-selected over its first two SE rounds, then growing it to distance $d$;
    \item distilling a $\ket{T}$ state: either with another ISA program describing a distillation, like the 15-to-1 distillation below, or by running the distillation inside the program itself and assigning the distilled patch to the algorithm when the checks of the distillation are measured (\texttt{DELIVER}). In the first case, the duration and footprint of the program price the instruction. In the second case, the instructions are defined within the program and are priced the same as any instruction, sharing the SE rounds, the sites and the AODs of the algorithm. The synchronized adder of~\Cref{sec:level_isa_sync} is compiled using this;
    \item moving it from another site. It costs a \texttt{MOVE} (\Cref{tab:isa}).
\end{itemize}

\paragraph{Operations.} The logical gates are the transversal and fold-transversal gates described above; the ISA sets how the atoms are moved and operated upon, and therefore their space-time cost:
\begin{itemize}
    \item $\mathrm{X_L}$ and $\mathrm{Z_L}$ update the Pauli frame and cost nothing.
    \item An SE round cools and resets the $d^2-1$ ancillas in $\mathsf{M}$ (Appendix~\ref{app:physical}) and brings them to the center of their plaquettes, then $b$ away from the first data atom of each plaquette.
    It performs one $\mathrm{CNOT}$ with each of the 4 neighboring data atoms, in four $\mathrm{CZ}$ layers separated by moves and 5 $\mathrm{H}$ moments at $d=7$, and brings the ancillas back to $\mathsf{M}$ to be measured. At $d=7$, an SE round lasts $\tau_\bullet=\valTse$ (\Cref{tab:isa}). All the patches of $\mathsf{P}$ can undergo an SE round at the same time, their ancillas staying in AOD pairs of their own (\Cref{sec:tweezer_count}).
    \item $\mathrm{H_L}$ applies a physical $\mathrm{H}$ on every atom of a patch. If a two-patch operation involving said patch is scheduled afterwards, the required $\mathrm{SWAP}(\pi/2)$ rotation of its atoms is done as a reflection about the horizontal axis (horizontal AOD) followed by a reflection about the diagonal (tilted AOD)~\cite{chen2024transversallogicalcliffordgates}. Each reflection reverses the order of $n$ lines, the $d$ rows then the $2d-1$ diagonals of the patch, using the divide-and-conquer algorithm~\cite{xu2023constantoverheadfaulttolerantquantumcomputation}, in $\lceil\log_2 n\rceil+1$ moves: 4 then 5, i.e.\ \valHmoves{} AOD moves (\valThRot), for $d=7$.

    \item $\mathrm{S_L}$ happens in the middle of an SE round, and is followed by an SE round~\cite{Ismail_2026}. A tilted AOD moves the atoms above its diagonal next to their mirror atom ($b$ away) for the $\mathrm{CZ}$ layer. The fold is performed in 4 moves at $d=7$, and the unfold in 4 more: an $\mathrm{S_L}$ costs 8 AOD moves (\valTsl) at $d=7$. A tilted AOD can fold several patches at once as long as its traps sweep no other patch. Patches in the way are moved off and back, and several tilted AODs can fold at the same time (\Cref{app:physical}, \Cref{fig:s_parallel}).
    \item The logical measurement stores its outcome, if asked, in a classical bit.
    \item The logical $\mathrm{SWAP}$ is done in software, by exchanging the sites of the two patches.
    \item $\mathrm{CNOT_L}$ is applied on the two patches of a site of $\mathsf{P}$, the target's $\mathrm{H}$ layers and the $\mathrm{CZ}$ layer acting on the whole site.
\end{itemize}
Every instruction (assignment and operation) can be conditioned on a classical bit. If this bit depends on recent measurements, the operation waits for the classical processing (decoding) to be over.

Beyond durations and atom counts, the tool can also bound the time a patch idles between two SE rounds.

\Cref{tab:isa} gives the full instruction set.

\begin{table*}
\caption{The instruction set. Every instruction takes lists of patches and sites and is executed in parallel over them. The cost of a program is the sum of the instruction durations, so that each instruction acts as a synchronization barrier. Convenience wrappers compose the primitives: \texttt{se} $=$
\texttt{SE\_half\_first} $+$ \texttt{SE\_half\_second}, and \texttt{s\_se} $=$
\texttt{SE\_half\_first} $+$ \texttt{S\_mid\_SE} $+$ \texttt{SE\_half\_second}. Any instruction
may be made classically conditional; \texttt{MEASURE} stands for \texttt{MEASUREMENT}. Appendix~\ref{app:instructions} gives the
full reference. Durations are given in the parameters of \Cref{tab:hardware,tab:instance}, and at $d=7$ as compiled in Appendix~\ref{app:physical}; an SE round, \texttt{SE\_half\_first} then \texttt{SE\_half\_second}, lasts $\tau_\bullet=\valTse$.}
\label{tab:isa}
\tablestyle
\newcommand{\isacell}[1]{\begin{tabular}[t]{@{}l@{}}#1\end{tabular}}
\begin{tabular}{@{}lllll@{}}
\toprule
Instr. & Effect & Plane & Duration & At $d=7$ \\
\midrule
\texttt{PREPARE}    & \isacell{patches in\\ $\ket{0},\ket{1},\ket{\pm}$} & $\mathsf{P}$ & \isacell{free ($T_H$ for $\ket{\pm}$),\\ next SE round owed} & \isacell{0; \valTone{}\\ for $\ket{\pm}$} \\
\texttt{INJECT\_T}  & \isacell{start injecting\\ a noisy $\ket{T}$} & $\mathsf{P}$ & \isacell{injection, growth\\ in next SE rounds} & 3 SE rounds \\
\texttt{GROW\_T}    & \isacell{noisy $\ket{T}$,\\ injected, grown} & $\mathsf{P}$ & throughput model & \isacell{\valTgrow{} ($3\tau_\bullet$) per\\ $\ket{T}$ and site} \\
\texttt{DISTILL\_T} & \isacell{distilled $\ket{T}$\\ (15-to-1)} & $\mathsf{P}$ & factory program & \Cref{sec:distillation_circuit} \\
\texttt{DELIVER}    & \isacell{outputs of a\\ distillation run in\\ the program, handed\\ to the algorithm} & any & free & 0 \\
\texttt{MOVE}       & \isacell{transport\\ patches} & any & \isacell{$T_\text{load}+\tau(\ell)$\\ per axis $+\,T_\text{store}$} & \isacell{next site: \valTmoveRow,\\ \valTmoveCross{} across rows;\\ between planes: \valThop} \\
\texttt{RELABEL}    & \isacell{swap two\\ patch names} & any & free & 0 \\
\texttt{CX\_L}      & \isacell{$\mathrm{CNOT_L}$ on\\ co-located pairs} & $\mathsf{P}$ & $T_{CZ}+2T_H$ & \valTcx \\
\texttt{SE\_half\_first}  & \isacell{first half\\ of an SE round} & $\mathsf{P}$ & \isacell{ancilla cooling, reset,\\ transport $+$ 2 $\mathrm{CZ}$ layers\\ $+$ mid-SWAP} & \valTseBegin \\
\texttt{SE\_half\_second}    & \isacell{second half\\ of an SE round} & $\mathsf{P}$ & \isacell{2 $\mathrm{CZ}$ layers $+$\\ ancilla transport\\ $+\,T_\text{Meas}$} & \valTseEnd \\
\texttt{S\_mid\_SE} & \isacell{$\mathrm{S_L}$, in the\\ middle of a round} & $\mathsf{P}$ & \isacell{$2n_\text{fold}(d)$ moves\\ $+\,T_{CZ}+2T_S$,\\ $n_\text{fold}(7)=4$} & \valTsl \\
\texttt{H\_L}       & physical $\mathrm{H}$ & any & \isacell{$T_H$ ($+$ rotation\\ in $\mathsf{P}$)} & \isacell{\valTone{}\\ $+\,$\valThRot} \\
\texttt{X\_L}, \texttt{Z\_L} & logical Pauli & any & \isacell{free\\ (Pauli frame)} & 0 \\
\texttt{MEASURE}    & \isacell{logical readout\\ to a classical bit} & $\mathsf{M}$ & $T_\text{Meas}$ & \valTmeas \\
\bottomrule
\end{tabular}
\end{table*}

\subsection{Rules}

The rules of the ISA define which programs are valid. Each instruction carries
preconditions that a compiler must satisfy, and the tool rejects a program that
violates them:

\begin{itemize}\itemsep2pt
  \item \textbf{Locality.} A $\mathrm{CNOT_L}$ can only be done between patches
  sharing a site of $\mathsf{P}$. Everything else is transport.
  \item \textbf{Site occupancy.} An SE round, $\mathrm{S_L}$ and $\mathrm{H_L}$ need a
  patch alone on its site, for the movement of its ancillas and data atoms and the $\mathrm{CZ}$ between them to be
  performed, without being disturbed by the data of another patch. A site of $\mathsf{P}$ can temporarily
  hold up to 3 idling patches, while enabling patch shuttling through the site.
  \item \textbf{Transport by AOD.} The patches of a \texttt{MOVE} are carried
  by the same AOD pair: along each axis they all move in the same direction, and they
  cannot cross each other. Moves of disjoint patches run in parallel on separate AOD pairs, and conditional moves can be scheduled in parallel like unconditional ones, within the number of AOD pairs of the processor (\Cref{sec:tweezer_count}). A move that needs more pairs is split into successive moves.
  \item \textbf{Extraction after preparation and Clifford operation.} A patch that has just
  been prepared, or has participated in a $\mathrm{CNOT_L}$, an $\mathrm{H_L}$ or an $\mathrm{S_L}$, needs an SE round, and no further
  gate, measurement or relabeling may touch it until that round has completed.
  A transversal $\mathrm{CNOT_L}$ therefore costs an SE round.
  \item \textbf{Mid-round logical $\mathrm{S_L}$ gate.} A patch in the middle of a round
  (\texttt{SE\_half\_first} issued, \texttt{SE\_half\_second} not yet) accepts only
  \texttt{S\_mid\_SE} and \texttt{SE\_half\_second}. Conversely, $\mathrm{S_L}$ is legal
  \emph{only} mid-round, because the fold-transversal protocol acts on the
  half-cycle state of the round.
  \item \textbf{Parallel $\mathrm{S_L}$.} Patches performing $\mathrm{S_L}$ together must leave
  the region swept by the tilted AOD free of other patches, and fit on the available tilted AOD pairs (\Cref{sec:tweezer_count}); otherwise they are folded
  in successive $\mathrm{S}$ stages.
  \item \textbf{Rotating a patch after $\mathrm{H_L}$.} A patch that takes part in a
  two-patch operation after an $\mathrm{H_L}$ must pay the rotation of its atoms,
  in $\mathsf{P}$ and one patch at a time per AOD pair; a patch about to be measured need not.
 \item \textbf{Plane-dependent instructions.} \texttt{PREPARE} happens in $\mathsf{P}$ (it is completed by an SE round), \texttt{MEASUREMENT} happens in $\mathsf{M}$ and the
  patch must already have been transported there.
  \item \textbf{Classical control and reaction time.} A conditional instruction cannot be issued
  before the reaction time $T_\text{react}$ (\valTreact, \Cref{tab:instance}) has elapsed since the measurement it
  depends on; if it is, the program is charged the difference. The cost model thus accounts for the reaction time, which a gate count ignores (Appendix~\ref{app:reaction}).
\end{itemize}

\subsection{Logical error of a program}
\label{sec:isa_error}

The tool counts the failure probability of a program instruction by instruction, as the sum of the gadget failure probabilities of \Cref{tab:failure_probabilities} over its patches.
At each SE round, a patch that no gate touched since its previous round costs $p^{(I)}=\valPfailI$.
A gate replaces this idling cost of its next round by its own failure probability: \valPfailH{} for $\mathrm{H_L}$, \valPfailS{} for $\mathrm{S_L}$, and half of \valPfailCX{} on each patch of a $\mathrm{CNOT_L}$.
The SE round after the one of an $\mathrm{S_L}$ is the second round of its gadget and costs nothing more.
A gate conditioned on a measurement outcome is applied half the time: it costs $(p_\text{gate}+p^{(I)})/2$, and the second round of a conditioned $\mathrm{S_L}$ costs $p^{(I)}/2$.

Distillations are charged through their output only.
Whether it runs as a \texttt{DISTILL\_T} instruction or inside the program up to its \texttt{DELIVER} (\Cref{app:instructions}), a distillation hands the program states of infidelity $\varepsilon_\text{dist}=\valEpsDist$.
This infidelity follows from the distillation circuit with the gadget failure probabilities of \Cref{tab:failure_probabilities} (\Cref{fig:clifford_floor}), not from the compiled program of the factory, whose patches the tool does not charge.
A $\mathrm{CNOT_L}$ from a patch onto a delivered $\ket{T}$ state teleports a $\mathrm{T_L}$ gate.
It costs \valFTmin{} (the distilled state, the $\mathrm{CNOT_L}$, the readout and the $\mathrm{S_L}$ fix-up, \Cref{par:t-gate-error}), plus $1.5\times10^{-7}$ for each SE round of the state between its delivery and this $\mathrm{CNOT_L}$.

The tool charges no error to a \texttt{MOVE}.
The moves inside a gadget, such as those of a $\mathrm{CNOT_L}$, enter its simulated failure probability (\Cref{tab:stated-noise-amplitudes}).
The moves between gadgets, which carry patches from site to site, are not counted.
The logical error model of Ref.~\cite{Ismail_2026} makes the same choice and does not count the moves of transversal gates either.
Charging these moves requires a noise model of the transport of a patch, which we leave for future work.
\Cref{sec:largest_adder} applies these rules to the adder at each level of detail and compares its failure probability with $p_C$.

\section{Quantum arithmetic capabilities\label{sec:arithmetic}}

We benchmark the processor described in Sec.~\ref{sec:archi_surface_code} on the ripple-carry adder of Gidney~\cite{Gidney2019}. Encoded ripple-carry adders of up to five bits have run on a trapped-ion processor, with error-detecting codes~\cite{Nelson2026}. This choice reflects two decisions. First, we implement an adder consuming $T$ states rather than $\ket{CCZ}$ states. Although a Toffoli gate could be teleported from a $\ket{CCZ}$ state~\cite{fazio2025lowoverheadmagicstatecircuits}, a single round of the $CCZ$ circuit leaves an infidelity of at least $3\times10^{-5}$ with our injected $\ket{T}$ states (\Cref{app:magic_states}), over ten times the error of our Clifford gates, so two levels of distillation would be necessary, which is costly. Second, among adders built from $T$ states, Gidney's requires fewer than other implementations~\cite{gidney2020quantumblocklookaheadadders}, halving the $T$ count of the ripple-carry adder of Cuccaro et al.~\cite{Cuccaro2004}.

We first discuss the distillation protocol that supplies the $T$ states in \Cref{sec:distillation_circuit}, fixing the emission rate of a single, lone factory compiled at the ISA level.
\Cref{sec:largest_adder} then sets the method that bounds the width of the adder.
In \Cref{sec:results}, we estimate the largest adder that can fit in the architecture described in~\Cref{sec:archi_surface_code}, taking four approaches with increasing levels of accuracy.
Finally, \Cref{sec:tweezer_count} deduces the number of AODs of the processor from the compiled adders.

\begin{figure}[h]
  \centering
  \includegraphics[width=\columnwidth]{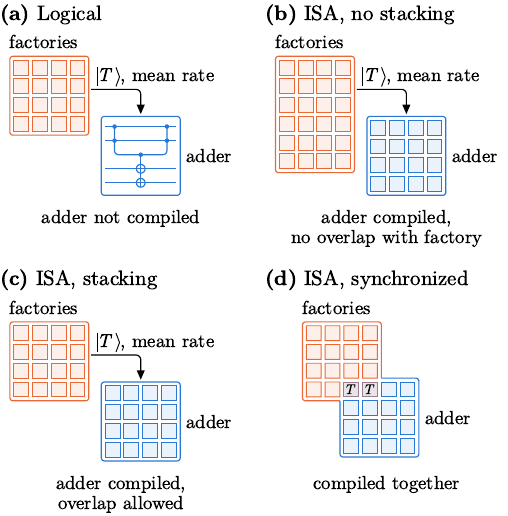}
    \caption{\label{fig:four_levels}
    We analyze the capabilities of the 100-qubit surface-code megaquop-capable processor of~\Cref{sec:archi_surface_code} at executing a Gidney adder with 4 levels of detail.
    Common to all of them is the use of a $\ket{T}$-state distillery compiled at the ISA level.
    Squares represent surface code patches treated at the ISA level.
    \textbf{(a)} Logical: we count space and errors at the logical circuit level.
    \textbf{(b)} ISA, no stacking: we compile the adder circuit at the ISA level.
    \textbf{(c)} ISA, stacking: we allow logical qubit data patches to stack in a single site, reducing the space footprint of distilleries.
    \textbf{(d)} ISA, synchronized: we write a single ISA program that precisely synchronizes the execution of distilleries with the consuming adder routine.
}
\end{figure}

\subsection{Compiled $\ket{T}$-state distillation. \label{sec:distillation_circuit}}

\begin{figure*}
  \centering
  \includegraphics[width=1\textwidth]{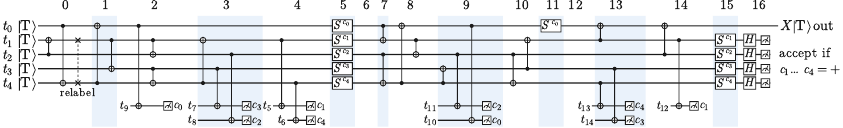}
  \caption{Circuit of one 15-to-1 distillation: the CNOTs of Fig.~8 of
  Reference~\cite{fazio2025lowoverheadmagicstatecircuits} reordered by commutation into 11 $\mathrm{CNOT_L}$ layers, one
  column per SE round; the SWAP of $t_1$ and $t_4$ after round 0 (dashed) is a relabeling of the patches, with no
  move. The data patches $t_0\ldots t_4$ start in $\ket{T}$; each of the 10 consumed states $t_5\ldots t_{14}$ teleports
  a $T$ gate onto its control and is measured at the end of the round of its $\mathrm{CNOT_L}$, its outcome $c_i$
  conditioning an $S$ correction on $t_i$. The corrections are grouped in 3 $S$ stages (rounds 5, 11 and 15), each in a round of its own. The checks
  $t_1\ldots t_4$ are measured in the $X$ basis and the output $t_0$, $T^\dagger\ket{+}$, is kept if they all read $+$.}
  \label{fig:factory-circuit}
\end{figure*}

\begin{figure*}
  \centering
  \includegraphics[width=\textwidth]{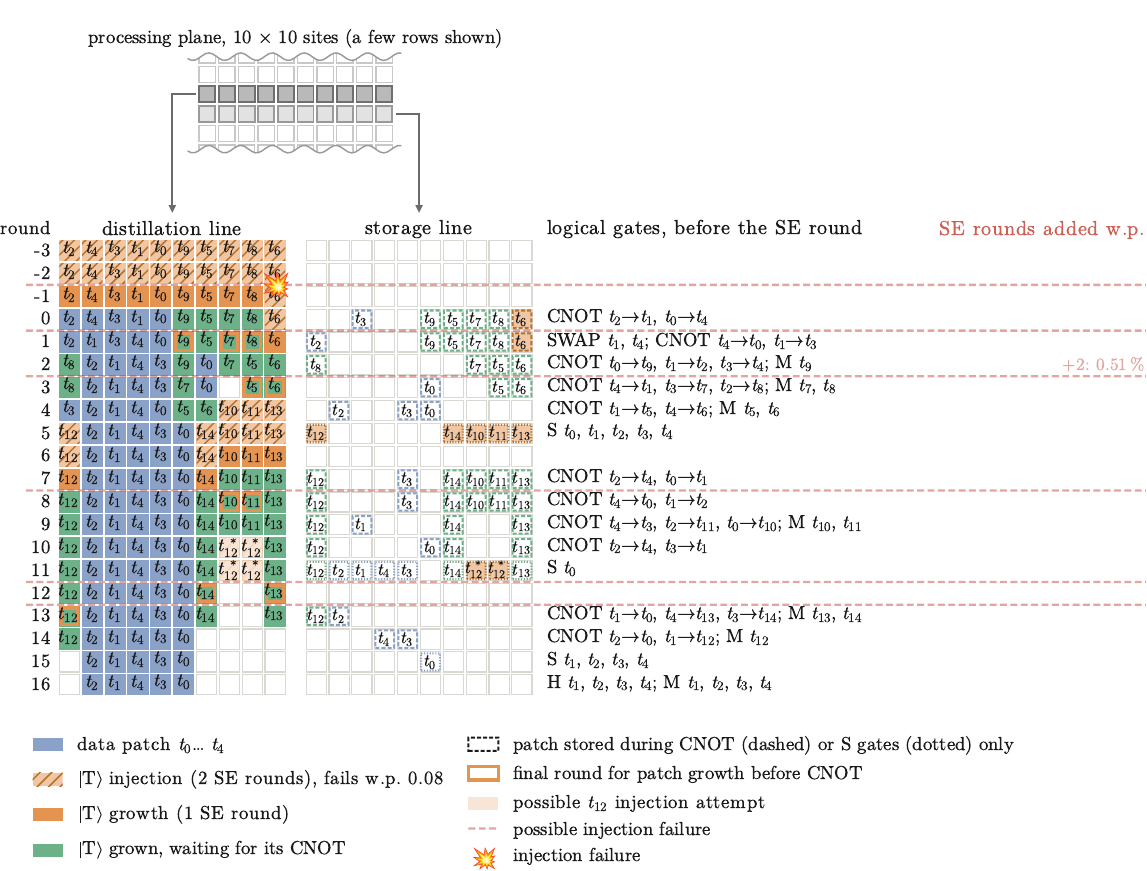}
    \caption{One distillation, round by round (one of three running in parallel). Left: its line at the SE round, which every
    patch undergoes in every round. Middle: its storage line during the $\mathrm{CNOT_L}$ or $\mathrm{S}$ operations, where
    the patches out of the operation idle. Right: the gates before the SE round. A $\ket{T}$ state is injected in 2 SE
    rounds (hatched), post-selected (failure probability $0.08$), then grown in 1 SE round. Dashed: injection checks, placed before the last growth round that can still serve a $\mathrm{CNOT_L}$ layer.
    If fewer injections have succeeded than the layer needs, SE rounds are inserted there and delay the rest of the schedule.
    This adds 2 rounds for a new injection (between round -3 and 4) and 1 when an injection started a round later on another site completes after the check (from round 4 and on).
    We here show an injection failure for the first injection on \texttt{t6}: a new injection attempt is performed, shown as succeeding after round 0.
    Right margin: number of inserted rounds and probability
    per distillation. Failure event probabilities lower than $5\times10^{-4}$ and their added number of rounds are not shown. Framed: last growth round of a state in time for its $\mathrm{CNOT_L}$.}
  \label{fig:factory}
\end{figure*}

A 15-to-1 distillation based on Fig.~8 of Ref.~\cite{fazio2025lowoverheadmagicstatecircuits} is used. Some CNOTs are reordered and the structure is optimized further so that the circuit spans $11$ $\mathrm{CNOT_L}$ layers over 17 SE rounds, and that the 10 potential $\rm S$ corrections after $\ket{T}$ state teleportation are grouped in 3 stages (\Cref{fig:factory-circuit}). This circuit is then compiled, such that it uses one entangling line for $\mathrm{CNOT_L}$, $\mathrm{S_L}$ and SE rounds, and one storage line to temporarily store idling patches during $\mathrm{CNOT_L}$ and $\mathrm{S_L}$ (\Cref{fig:factory}). When $N_f$ distillations are executed in parallel, the entangling line of distillation $j$ is line $j$, and its storage line is line $N_f+j$. We call \emph{factory} the lines of one distillation, which run distillations one after the other: $N_f$ counts both the factories and the distillations running at the same time. In the following, lines $\ell_{e} \in[\![0,N_f-1]\!]$ are thus dedicated to entangling operations, while lines $\ell_{s} \in[\![N_f, 2N_f-1]\!]$ are storage lines. More distillations can be run in parallel by having two distillations share their storage line. In this case, two stored patches can share a site while physically idling. Distillation $j$ is then assigned the storage line $\ell_{s, j}=N_f + \left(j \bmod \left\lceil N_f/2 \right\rceil\right)$. This packs more distillations on the plane, and we use it for $N_f\ge5$. The distillation starts by injecting 10 $\ket{T}$ states on the 10 sites of the line (\Cref{fig:factory}). The successful injections are grown into patches of distance $7$ and provide the data patches $t_0\ldots t_4$ and the first consumed states $t_5\ldots t_9$. A failed injection is retried in the next round (such as $t_6$ in \Cref{fig:factory}). Injections are resumed after round 3 such that $5$ new $\ket{T}$ states are grown on time for their consumption.\\

We now turn to the expected costs. A distillation takes $3 + 17=\valFactRounds$ SE rounds and \valTfact, whatever the number of distillations running in parallel. Each $\ket{T}$ state is injected in two SE rounds on an available site, after which the injection is checked: a successful one is grown in one SE round, a failed one is repeated on the site. Before each $\mathrm{CNOT_L}$ layer, the distillation checks that enough injections have succeeded, and otherwise inserts SE rounds. This is unlikely at every layer but one, where two SE rounds are inserted in $0.51\%$ of the distillations (\Cref{fig:factory}). Furthermore, the footprint $A_f$ of a distillation is priced at around \valAf{} atoms. We can estimate the emission rate, $\Gamma_f \approx \valGammaF$ per SE round, thanks to the ISA and the given compilation. A $\rm T_L$ gate fails at a rate of around \valFTmin{} when consuming a $\ket{T}$ state right after production. Each SE round the distilled state undergoes between its delivery and its consumption adds about $1.5\times10^{-7}$: with the \valNidle{} rounds it waits on average in the synchronized adder with $N_f=3$ distillations at $n=22$, the average failure chance is \valFT{} (error model in \Cref{par:distillation_perf,par:t-gate-error} and \Cref{fig:clifford_floor}).
The infidelities and space-time costs of the full magic state production and consumption stack are summarized in Table~\ref{tab:distillation_quantities}.

\begin{table}[h]
\caption{Expected performance of the $\ket{T}$ state production (\Cref{fig:factory-circuit}) and consumption circuits (\Cref{fig:t_state}) with the logical gadget noise of Table~\ref{tab:failure_probabilities}. The $\rm T_L$ minimum failure chance represents the noisy teleportation gadget using a $\ket{T}$ state straight out of the distillery while the average one includes its expected waiting time before consumption (\valNidle{} SE rounds, the average in the synchronized adder with $N_f=3$ distillations at $n=22$, \Cref{par:t-gate-error}). The injection of a distillation lasts $3\,\tau_\bullet$: its 5 data patches and its first 5 consumed $\ket{T}$ states are injected together on the 10 sites of its line (2 SE rounds), any 5 successes becoming the data patches, and grown in 1 SE round. Fewer than 5 succeed with probability $4\times10^{-5}$ (\Cref{fig:factory}). These quantities enter the adder analysis (\Cref{tab:application}).}
\label{tab:distillation_quantities}
\tablestyle
\newcommand{\blockhead}[1]{{\footnotesize\makecell{#1}}}
\begin{tabular}{@{}lccc@{}}
\toprule
\multirow{2}{*}[-1.2ex]{\emph{Injection}} & \blockhead{Output\\infidelity} & \blockhead{Duration in\\the distillation} & \blockhead{Acceptance\\rate} \\
\cmidrule(l){2-4}
 & \valEpsT & $3\,\tau_\bullet$ & \valAccInject \\
\midrule
\multirow{2}{*}[-1.2ex]{\emph{Distillation}} & \blockhead{Output\\infidelity} & \blockhead{Emission\\rate $\Gamma_f$} & \blockhead{Acceptance\\rate} \\
\cmidrule(l){2-4}
 & \valEpsDist & \valGammaF{} per round & \valPacc \\
\midrule
\multirow{2}{*}[-1.2ex]{\emph{$\mathrm{T_L}$ gate}} & \blockhead{Minimum\\failure chance} & \blockhead{Average $\ket{T}_L$\\idling rounds} & \blockhead{Average\\failure chance} \\
\cmidrule(l){2-4}
 & \valFTmin & \valNidle & \valFT \\
\bottomrule
\end{tabular}
\end{table}

\subsection{Adder}
\label{sec:largest_adder}

\begin{figure}[!htbp]
  \centering
  \begin{minipage}[c]{0.48\textwidth}
    {\raggedright\textbf{(a)}\par}
    {\centering\includegraphics[width=\linewidth]{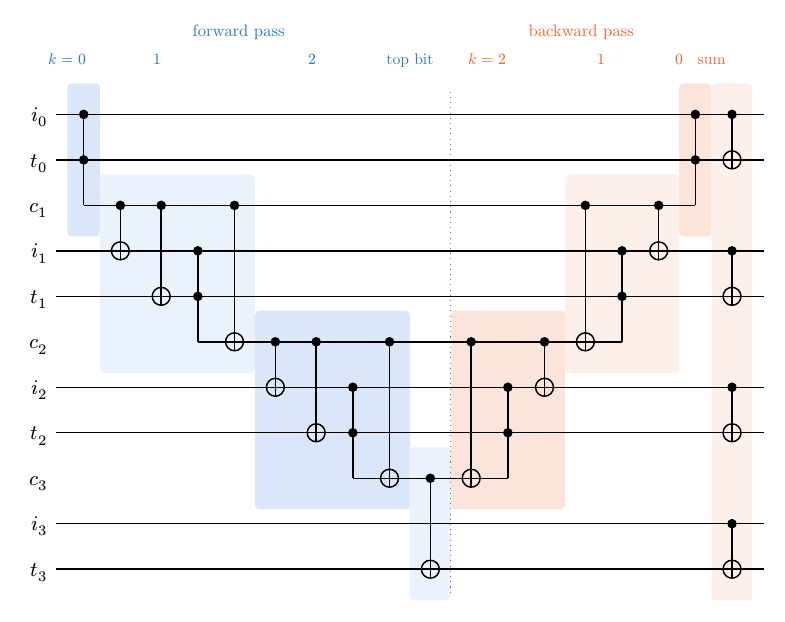}\par}
  \end{minipage}\hfill
  \begin{minipage}[c]{0.48\textwidth}
    {\raggedright\textbf{(b)}\par}
    {\centering\includegraphics[width=0.7\linewidth]{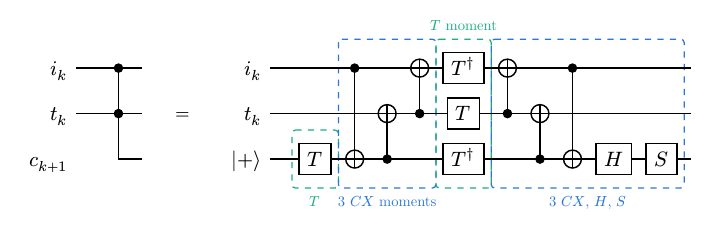}\par}
    \medskip
    {\raggedright\textbf{(c)}\par}
    {\centering\includegraphics[width=0.7\linewidth]{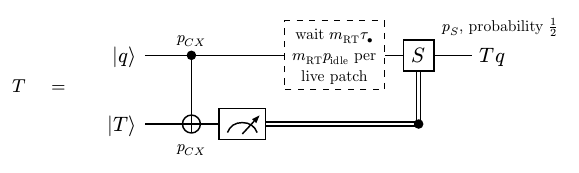}\par}
    \medskip
    {\raggedright\textbf{(d)}\par}
    {\centering\includegraphics[width=\linewidth]{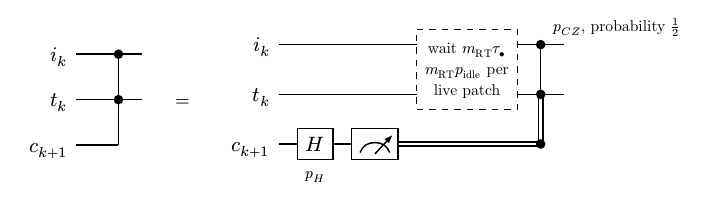}\par}
  \end{minipage}
  \caption{Ripple-carry adder of Ref.~\cite{Gidney2019} and its logical AND. (a) Adder for $n_\mathrm{add} = 4$: the inputs $a_k$ and $b_k$ sit on $i_k$ and $t_k$, and each carry $c_{k+1}$ starts under the controls of its logical AND and ends under those of its uncomputation. Tinted boxes: the stages of the forward (blue) and backward (orange) passes, over the wires each stage acts on. (b) A logical AND is a $\ket{T}$ input and three $T$ gates~\cite{Gidney2019}. (c) Each $T$ gate is teleported from a distilled $\ket{T}$, with an $S$ fixup after the reaction time. (d) The uncomputation reads the carry out in the $X$ basis and, after the reaction time, applies a $CZ$ on the controls with probability $1/2$. The boxes relate the error of each step to the error rates of \Cref{tab:failure_probabilities,tab:distillation_quantities}.}
  \label{fig:adder}
\end{figure}

We seek the largest ripple-carry adder of Ref.~\cite{Gidney2019} (\Cref{fig:adder}) that the processor of \Cref{sec:archi_surface_code} can run. Its width $n_{\mathrm{add}}$ is the number of bits of each of the two numbers it adds, and its circuit error $p_\mathrm{add}$ must stay below a target $p_C$. We call the largest such width $n_\mathrm{max}$. The processor parameters are those of \Cref{tab:hardware,tab:instance}, the logical error rates those of \Cref{tab:failure_probabilities,tab:distillation_quantities}, and \Cref{tab:application} gathers the inputs of the analysis. Three constraints bound the width: the circuit error, the sites and the atoms. They give the bounds $n_{\mathrm{err}}$, $n_{\mathrm{sites}}$ and $n_{\mathrm{atoms}}$, and $n_{\mathrm{add}} = \min(n_{\mathrm{err}}, n_{\mathrm{sites}}, n_{\mathrm{atoms}})$. Once a layout is selected, the three bounds depend on a single variable, the number $N_f$ of $T$-factories.

\paragraph{Circuit error rate.}
The circuit error rate is set by the noise accumulated on the logical qubits throughout the adder circuit, with contributions from idling, logical gates, and $T$ gates implemented by teleportation, whose reaction time introduces additional idling. Because the $T$-state production rate may fall short of the rate at which the adder consumes them, the logical qubits may be forced to wait, so increasing the number of parallel $T$-factories $N_f$ reduces idling, lowering the circuit error rate and raising $n_{\mathrm{err}}$. The matched supply $N_f^*=\lceil r/\Gamma_f\rceil$ is the smallest number of factories whose mean emission $N_f\Gamma_f$ covers the consumption rate $r$ of the adder (\Cref{tab:key}); more factories no longer reduce idling.

\paragraph{Spatial footprint.}
Because of Rydberg addressing, compiled ISA routines occupy more sites of the $10 \times 10$ processor than their atomic footprint, and this space is shared between the adder and the $T$-factories, so increasing $N_f$ leaves fewer sites for the adder itself, lowering $n_{\mathrm{sites}}$.

\paragraph{Atom budget.}
The processor's atoms are shared between the adder and the $T$-factories, so increasing $N_f$ leaves fewer atoms for the adder itself, lowering $n_{\mathrm{atoms}}$. In the scenarios considered involving the ISA, the number of sites, rather than the number of atoms, was the limiting resource ($n_{\mathrm{sites}} < n_{\mathrm{atoms}}$), so the atom budget was never exhausted.

\begin{figure*}
  \centering
  \includegraphics[width=0.65\textwidth]{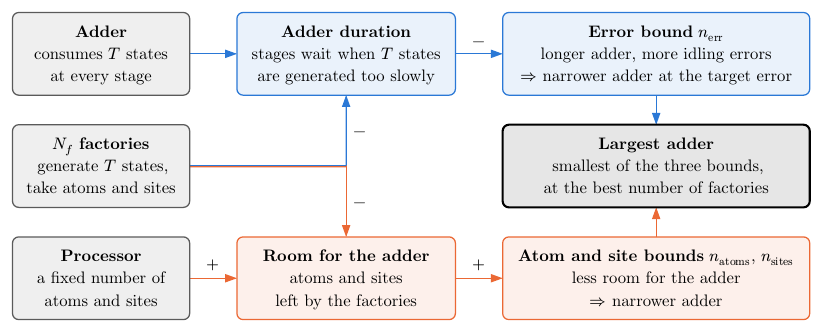}
      \caption{
      How atom footprints, site footprints and error bound the width of an adder consuming $\ket{T}$ states from factories.
      The consumption and generation rates of $T$ states set a lower bound on the duration of the adder, hence an upper bound $n_\mathrm{err}$ on its width at the target error $p_C$; the atoms and the sites of the factories set two more upper bounds, $n_\mathrm{atoms}$ and $n_\mathrm{sites}$. Signs: effect of an increase of the source on the target. Detailed in \Cref{fig:methodology}.}
  \label{fig:methodology-simple}
\end{figure*}

The procedure is summarized in \Cref{fig:methodology-simple}, and detailed in \Cref{fig:methodology}. \Cref{sec:results} gives the results at the four levels, and \Cref{app:levels} derives them, with the key quantities of the logical and compiled levels in \Cref{tab:key}.

\begin{table*}
  \caption{Inputs of the adder analysis.
  The processor is that of \Cref{tab:hardware,tab:instance}; the results are in \Cref{tab:key,tab:nmax,tab:distillations,tab:synchronized}.
  }
  \label{tab:application}
  \tablestyle
  \begin{tabular}{@{}llll@{}}
    \toprule
    Symbol & Parameter & Value & Discussed in \\
    \midrule
    \multicolumn{4}{@{}l}{\emph{Targets and scan}} \\
    $p_C$ & target error of the adder circuit & \valPC & \Cref{sec:largest_adder} \\
    $N_f$ & factories, or distillations per batch when synchronized & 1 to 6 & \Cref{sec:largest_adder,sec:level_isa_sync} \\
    $n_\mathrm{add}$ & compiled adder widths & 3 to 31 bits & \Cref{sec:level_isa20} \\
    \addlinespace
    \multicolumn{4}{@{}l}{\emph{Magic states}} \\
    $\Gamma_f$ & emission rate of one factory & \valGammaF{} per SE round & \Cref{sec:distillation_circuit} \\
    $A_f$ & atoms of one factory & \valAf & \Cref{sec:distillation_circuit} \\
    -- & SE rounds and duration of one distillation & \valFactRounds, \valTfact & \Cref{sec:distillation_circuit} \\
    -- & failure of a $\mathrm{T_L}$ gate, on average & \valFT & \Cref{tab:distillation_quantities} \\
    \addlinespace
    \multicolumn{4}{@{}l}{\emph{Compilation rules}} \\
    $s_f$ & sites per factory: own storage line, shared & \valSfOwn, \valSfShared & \Cref{sec:level_isa20,sec:level_isa10} \\
    -- & patches stacked on one site & up to \valStack & \Cref{sec:isa} \\
    -- & longest idle of a patch between two SE rounds & \valIdleMax & \Cref{sec:level_isa20} \\
    \bottomrule
  \end{tabular}
\end{table*}

\subsection{Results\label{sec:results}}
We now try to determine the largest Gidney adder size $n_\text{add}$ that can be hosted in the surface-code megaquop-capable 100 logical qubit architecture instance described in~\Cref{sec:archi_surface_code}.
We compute this at four levels, each refining the previous one.
The adder is a logical circuit at the first level and an ISA program at the others. In the first ISA level, each of its $N_f$ factories takes $s_f = 20$ sites with its own storage line. In the second, a factory shares this line with the adder, which lowers $s_f$ to $10$. Up to this level, the factories supply $T$ states at their mean rate $N_f \Gamma_f$. Finally, at the synchronized level, the adder and its distillations are compiled as a single program, which schedules every delivery. In addition to the shared storage, the entangling line of the adder also stores patches, which step aside onto shared sites of the storage lines during the gates in which they do not take part.
\Cref{fig:four_levels} illustrates these four approaches.

\begin{figure}[!htbp]
  \centering
  \includegraphics[width=\linewidth]{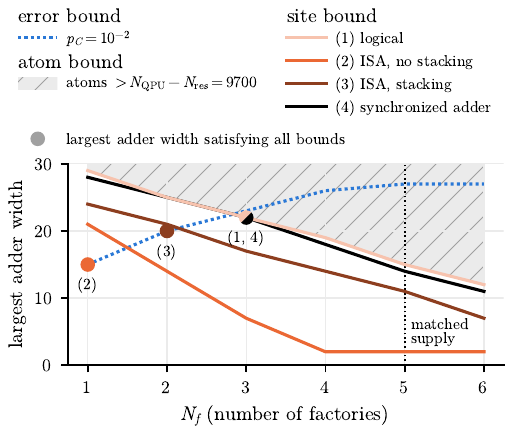}
  \caption{The largest adder width at $N_f$ T-state factories, allowed by the error bound (dotted), atom bound (hatched) and site bound (solid). The site bound depends on the level of analysis (summarized in \Cref{fig:four_levels}, detailed in \Cref{app:levels}). Circles denote the largest adder width satisfying all three bounds simultaneously. Dotted vertical line marks the factory count at which magic-state supply matches the adder's consumption rate; every optimum falls below it, so every adder waits for $T$ states. Widths of the synchronized adder within $p_C = 10^{-2}$ are in \Cref{tab:distillations}.}
  \label{fig:factories}
\end{figure}

\Cref{fig:factories} and \Cref{tab:nmax} compare the four levels at $p_C=\valPC$; \Cref{app:levels} details each of them.

At the logical level, the adder is a circuit whose error we count, fed by factories at their mean emission rate.
Three factories then feed an adder of 22 bits, bounded by the site budget.

At the two compiled levels, the tool compiles the adder as an ISA program, and each factory enters it as a \texttt{DISTILL\_T} instruction, with its mean rate and a fixed footprint.
Compilation leaves the error bound unchanged, since it does not change the supply $N_f\Gamma_f$.
But, because of row-wise addressability of $\text{CNOT}_\text{L}$ gates, a compiled adder occupies more sites than its atoms.
With its own storage line, a factory takes $s_f=\valSfOwn$ sites, and the best layout is one factory with an adder of 15 bits.
Stacking the idle patches of the factories on the sites of the adder ($s_f=\valSfShared$) brings it to 20 bits, with two factories.

\begin{figure}[!htbp]
  \centering
  \includegraphics[width=\linewidth]{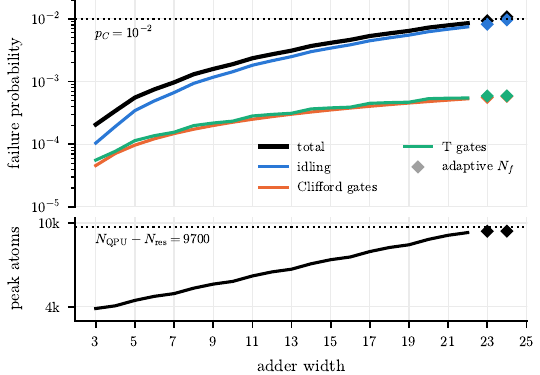}
  \caption{Error breakdown and footprint of the adder. The adder is synchronized with its factories, with three distillations in parallel up to $n_\mathrm{add} = 22$ (solid), where the sites stop it, and an approach adapting the number of parallel distillations per batch with the space left by the adder from $n_\mathrm{add} = 23$ (diamonds). It exceeds the target at $n_\mathrm{add} = 24$ ($p_\mathrm{add} = 1.08\times10^{-2}$). \emph{Top}: failure probability $p_\mathrm{add}$ of the adder versus its width $n_\mathrm{add}$, split into its contributions from idling, Clifford gates and teleported $T$ gates; the target failure probability $p_C = 10^{-2}$ (dotted). \emph{Bottom}: peak number of atoms used by the adder and the atom bound (dotted).}  \label{fig:synchronized}
\end{figure}

At the synchronized level, the adder and its distillations form a single ISA program that shares their SE rounds.
Every delivery of a $T$ state is scheduled, every wait counts in the error, and a site is held only while a patch is on it.
The adder stores patches on the storage lines of the distillations and takes over their lines after their last batch, which recovers the 22 bits of the logical level with three distillations per batch.
Adapting the number of distillations to the space left by the adder reaches 23 bits (\Cref{fig:synchronized}).

\medskip

The ISA level adds three things that a count of logical gates misses.
First, space: a compiled program occupies more sites than its atoms, which costs up to 7 bits until the schedule shares the sites.
Second, time: a synchronized round lasts \qty{5.1}{\milli\second} on average instead of the \valTse{} of an SE round, because the moves, the $\mathrm{CNOT_L}$ layers and the $\mathrm{S_L}$ folds between two rounds are not free.
Third, feasibility: the tool checks every rule of the hardware, from the \valIdleMax{} idle limit to the AOD count and the sweeps of the folds, so that the program it validates is the one the machine would run.

The synchronized adder reaches $n_\mathrm{max} = 22$ at $p_C = \valPC$
($p_{\mathrm{add}} = 8.53\times10^{-3}$, Table~\ref{tab:synchronized}), in $9{,}312$ atoms and \qty{3.57}{\second}.

\begin{table}
  \caption{Largest adder within a target error $p_C = \valPC$, with the number of factories $N_f$ that maximizes its width. The levels are the logical circuit (Sec.~\ref{sec:level_logical}), the compiled adder with factories on their own storage line ($s_f = 20$, Sec.~\ref{sec:level_isa20}) or sharing it with the adder ($s_f = 10$, Sec.~\ref{sec:level_isa10}), and the adder synchronized with its distillations (Sec.~\ref{sec:level_isa_sync}, detailed in \Cref{tab:synchronized}). Atoms and sites: fractions in use of the 9{,}700 atoms available to patches ($N_\mathrm{QPU}-N_\text{res}$) and of $S_\mathrm{QPU}$. ``Binding'' names the budget that stops the adder.}
  \label{tab:nmax}
  \tablestyle
  \begin{tabular}{@{}lccccl@{}}
    \toprule
    Level & $n_\mathrm{max}$ & $N_f$ & Atoms & Sites & Binding \\
    \midrule
    Logical circuit & 22 & 3 & 99\% & 99\% & sites \\
    ISA, no stacking & 15 & 1 & 59\% & 83\% & error \\
    ISA, stacking & 20 & 2 & 84\% & 94\% & error \\
    ISA, synchronized & 22 & 3 & 96\% & 100\% & sites \\
    \bottomrule
  \end{tabular}
\end{table}

\begin{table}
  \caption{Adder synchronized with its factories, compiled as one ISA program (3 distillations per batch, $10\times10$
  sites in $\mathsf{P}$, $d = 7$, SE round of \valTse, $T_\mathrm{react} = \valTreact$). At $n = 23$ no site of $\mathsf{P}$ is left.}
  \label{tab:synchronized}
  \tablestyle
  \begin{tabular}{@{}ccccc@{}}
    \toprule
    $n$ & Duration & SE rounds & Atoms & $p_{\mathrm{add}}$ \\
    \midrule
    8 & \qty{1.19}{\second} & 253 & 5{,}335 & $1.31\times10^{-3}$ \\
    16 & \qty{2.45}{\second} & 504 & 7{,}566 & $4.63\times10^{-3}$ \\
    22 & \qty{3.57}{\second} & 700 & 9{,}312 & $8.53\times10^{-3}$ \\
    \bottomrule
  \end{tabular}
\end{table}

\begin{figure*}
  \centering
  \includegraphics[width=\textwidth]{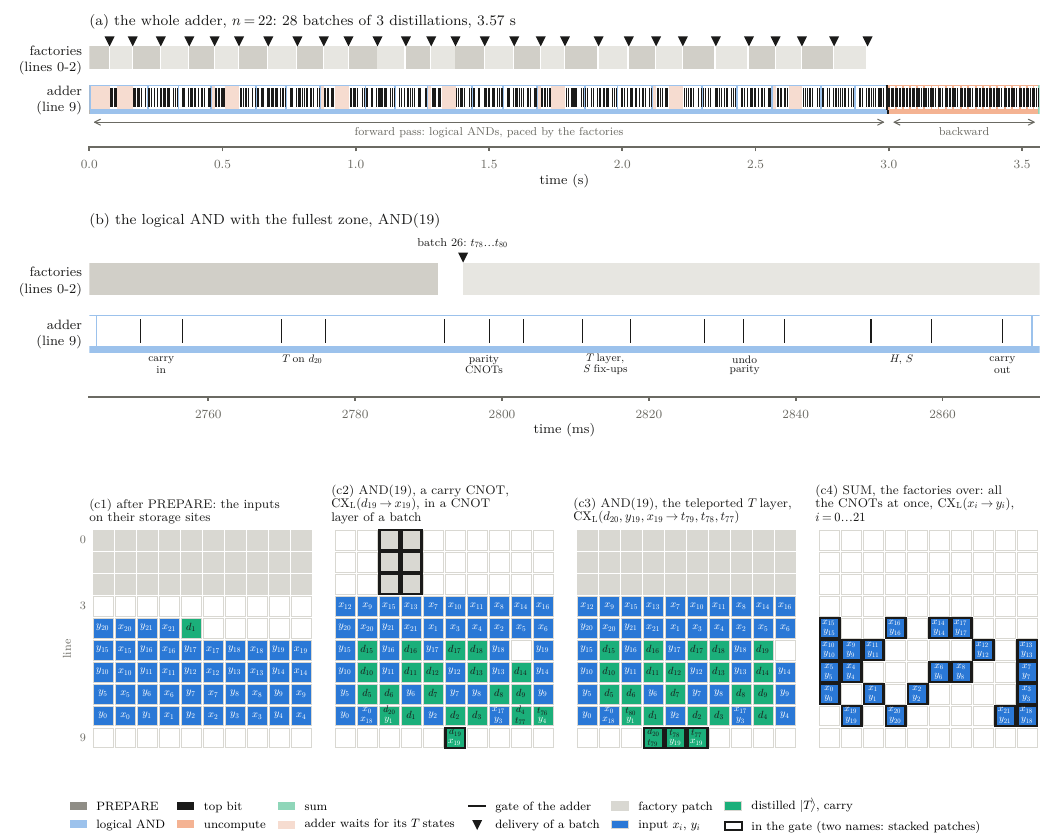}
  \caption{Profiled schedule of the synchronized adder, $n = 22$, 3 distillations per batch, $T_\mathrm{react} = \valTreact$
  (\qty{3.57}{\second}). (a) The batches of the factories (lines 0--2) and their deliveries, the stages of the adder (line 9),
  its gates and the time it waits for its $T$ states (shaded). (b) The logical AND during which $\mathsf{P}$ holds the most patches, AND(19), and the delivery of batch 26. (c) The
  processing plane at four instructions.}
  \label{fig:schedule}
\end{figure*}

\begin{itemize}
    \item The adder spends most of the time in the forward pass (\qty{3.00}{\second} of its \qty{3.57}{\second}), of which \qty{0.54}{\second} waiting for the $T$ states to be distilled
  (Fig.~\ref{fig:schedule}). This is because a forward stage takes 18 rounds and consumes 4 $T$ states, while the 3 distillations of a batch deliver 3 $T$ states every 20 rounds.
  \item The adder spans 700 SE rounds, but a round lasts \qty{5.1}{\milli\second} on average. Besides the SE round itself (\valTse), it includes the moves, the $\mathrm{CNOT_L}$ layers and the $S$ folds (\qty{3.4}{\milli\second} each) between two rounds. The mean-rate analysis counts one cycle of \valTse, the SE round alone, per round: the error, counted per round, is unaffected, but the duration is underestimated by a factor of $3$.
  \item Idling makes $87\%$ of the error, because the gates of the ripple-carry adder are sparse and every live patch accumulates $p^{(I)}$ in each of its rounds.
  Clifford gates make $6\%$ of the error, and the teleported $T$ gates $6\%$ (\valFT{} each, Table~\ref{tab:distillation_quantities}). A reaction time of \qty{1}{\milli\second} has no impact on the computation: it makes the patches idle only when the instructions issued since the
  measurement do not cover $T_\mathrm{react}$, which never happens here.
  \item The program uses $96\%$ of the atoms available to patches at $n = 22$, but no site is left for
  $n = 23$. The mean-rate analysis at the compiled level adds the sites of each factory to those of the adder.
  It stops at $n = 15$ when each factory has its own storage line and at $n = 20$ when they share it (Table~\ref{tab:nmax}).
  The synchronized program instead stacks the patches of the adder on the storage sites of the distillations, uses line 9 as storage and takes over the lines of the factories after their last batch.
  This brings it to the $n = 22$ of the logical circuit.
  \item The tool rejects a program in which a patch idles longer than \valIdleMax{} between two SE rounds. With rounds of \qty{5.1}{\milli\second} on average, this constraint shapes the schedule (Sec.~\ref{sec:level_isa_sync}), and the longest gap between two SE rounds is \qty{8.0}{\milli\second}.
\end{itemize}

\subsection{Estimated number of tweezer arrays and AODs\label{sec:tweezer_count}}

\Cref{sec:archi_surface_code} leaves open how many tweezer arrays the processor moves independently.
This number sets a trade-off: each array needs its own AODs, but a move that finds no free array waits and lengthens the program.
It can be fixed beforehand, and then constrains the compilation, or deduced from the moves that compiled programs run in parallel.
We follow the second approach on the synchronized adders of \Cref{sec:level_isa_sync}.
\Cref{tab:tweezers} gives the resulting numbers, and \Cref{app:aod_count} details the count.

We count AODs in pairs.
One pair of crossed AODs generates a rectangular array of up to \valAODtraps{} tweezers, which move together in a plane.
An array that also moves along $Oy$, from one plane to another, takes two pairs, because three-dimensional control requires 4 AODs (\Cref{app:transport}).

\begin{table}[h]
  \caption{Tweezer arrays of the $d=7$ instance and the pairs of AODs that control them. An array has up to \valAODtraps{} tweezers.}
  \label{tab:tweezers}
  \tablestyle
  \begin{tabular}{@{}llcc@{}}
    \toprule
    Type & Moves & Arrays & AOD pairs \\
    \midrule
    Ancilla & \makecell[tl]{ancillas, $\mathsf{M}$ to $\mathsf{P}$\\ and inside $\mathsf{P}$} & \valAODancArr & \valAODanc \\
    \addlinespace[3pt]
    \makecell[tl]{Regular\\ (per plane)} & \makecell[tl]{data patches\\ inside a plane} & \valAODreg & \valAODreg \\
    \addlinespace[3pt]
    Inter-plane & \makecell[tl]{measured data\\ patches, $\mathsf{P}$ to $\mathsf{M}$} & \valAODinterArr & \valAODinter \\
    \addlinespace[3pt]
    Tilted & $\mathrm{S_L}$ folds in $\mathsf{P}$ & \valAODtilt & \valAODtilt \\
    \bottomrule
  \end{tabular}
\end{table}

The size of the instance sets the number of ancilla arrays, since every SE round moves all the ancillas at once.
The adder sets the other numbers.
Compared with an unlimited number of arrays, the adders last at most $1.2\%$ longer with \valAODreg{} regular arrays per plane, and at most $4.1\%$ longer with 4.
A program with more parallel moves needs more arrays or lasts longer.
This count leaves out the AODs that replace lost atoms from $\mathsf{R}$, because the ISA counts only the duration of this refill (\Cref{app:physical}).
We leave this description for future work.

\section{Discussion and outlook}

We described a neutral-atom computing architecture made for simple and scalable execution of ancilla-mediated syndrome extraction.
By leveraging the third dimension, we are able to spatially separate the atomic operations and architectural mechanisms of fault-tolerance in a scalable way, benefiting fully from the natural optical multiplexing of the neutral-atom platform while relaxing the constraints of a 2D architecture.
Laser power gives rigid limits to the spatial extent of entangling zones.
By introducing row-wise sequential illumination, our proposal keeps the high-fidelity physical entangling operations necessary for below-threshold QEC, while asking for a moderate increase in the optical complexity of the design.
Coupled with movement, sequential illumination also provides an addressability solution at the logical level for fault-tolerant execution strategies based on transversal logic.

Under the realistic budget of $10{,}000$ atoms, we described a surface-code megaquop-capable processor instance made of 100 distance-7 rotated surface code patches.
We also described a logical programming interface for this architecture in the form of a logical instruction set architecture.
This allowed us to report precisely the space, time and logical error features of 15-to-1 distilleries following Ref.~\cite{fazio2025lowoverheadmagicstatecircuits}, and to estimate the width of the largest Gidney adder~\cite{Gidney2019} that this instance can execute with a moderate failure rate of 1\%.

\medskip

Several improvements could be made to make our proposed architecture stronger.

Further investigation of the many physical processes at play in the stacked-plane architecture would strengthen our proposal.
Essentially, this work argues that all the atomic operations of the stacked-plane architecture can be performed at high fidelity, and this without incurring large errors on data qubits, so that the processor can operate far enough below the threshold of a code to execute logical quantum circuits fault-tolerantly.
Lower-level quantitative analysis, numerical simulations of atom-light processes and partial experimental demonstrations would strengthen our proposal.

The surface-code megaquop-capable processor instance could be equipped with a logical noise model representing more faithfully its operation, backed by numerical simulations tailored to the described architecture, rather than one borrowed from Ismail et al.~\cite{Ismail_2026}.
An obvious addition would be a better description of logical idling and logical movement errors.
Moreover, timescales and constraints associated with correlated decoding could be made more precise.

We have not discussed in depth the topic of rearranging and refilling the lossy ancilla pattern in $\mathsf{P}$ with atoms from the reservoir $\mathsf{R}$ in a time competitive with logic that happens in parallel in $\mathsf{P}$.

The retained Hadamard and S gate protocols require diagonal atom movements.
This induces additional complexity in the processor by adding diagonal AOD pairs.
Hartweg et al.~\cite{Hartweg2026} decompose both rearrangements into horizontal and vertical moves of a single AOD pair, 10 for the Hadamard gate and fewer than 24 for the S gate at distance 7, which would remove the diagonal pairs at the price of longer gate protocols.
The use of magic states would incur some space costs but simplify the processor design.
We leave such trade-off studies for future work.

The ISA prototyped for the surface-code instance could be simplified and generalized into a well-defined intermediate representation of a logical compiler.
Moreover, this ISA could be lifted into a more generic one capable of describing transversal logic for any code.

\medskip
Our architecture can be extended in several directions.

We described a 3-plane architecture, with each plane being attributed a well-scoped role.
Architectures with more planes could easily be envisioned.
Multiple planes of each type would increase the execution parallelism while keeping the number of control lines low.
For example, magic state generation could be performed in its own plane, separated from the magic state consumption.
Similarly, cold memory could be stored in its own plane $\mathsf{P}_\text{mem}$ while processing of live data happens in another, relaxing the requirements on data qubit movements in $\mathsf{P}_\text{mem}$.
Wu et al.~\cite{Wu2026} make use of the third dimension as a new degree of freedom for embedding 3D codes, spreading one block of the $[[144,12,12]]$ code over four planes, packing its spacetime footprint.
One could also consider adding planes with new responsibilities different from the ones identified in this work (namely reservoir, measurement and processing), and equipped with different sets of controls.

Surface code was picked as a safe and sound choice of a code for evaluating the benefits and drawbacks of the proposed architecture.
Thanks to great progress in QEC, logical gate protocols of high-rate codes are now numerous and well-understood.
Transversal gates are one way of performing logical gates in such codes, where code automorphisms~\cite{Grassl2013, Bravyi2024}, extractors~\cite{He2025}, and other code morphisms~\cite{Xu2025} are usually also available.
Some codes even entangle all the logical qubits of a block by relabelling its physical qubits in software, without any physical operation~\cite{Koh2026}.
Besides, high-rate codes are very well suited to neutral-atom processors equipped with coherent movement, because they offer dynamic physical connectivity allowing to consider virtually any QEC code.
Our proposed architecture is agnostic of the choice of QEC codes and capable of hosting any stabilizer code whose realization is based on ancilla-mediated measurements of its stabilizers.

Future work will report on the implementation details, costs and capabilities of processor instances using high-rate codes.

\subsection*{Author contributions}
P.M., P.S. and L.V. had the idea of the stacked-plane architecture and sequential illumination.
P.R.R. and F.M.L.R. investigated the surface code logical gate protocols.
A.C. and H.S. defined the ISA with the help of P.F. and L.V., and A.C. developed its python implementation.
E.P., V.O., I.S. and L.V. scoped the use cases of megaquop processors.
A.C., E.P., P.R.R. and L.V. conducted the largest adder analysis.
P.F. and F.M.L.R. gave regular technical feedback on QEC topics.
A.C., E.P., P.R.R., P.S. and L.V. wrote the paper.
M.B. and L.H. gave regular feedback on the work and manuscript, and sponsored the project.

\subsection*{Acknowledgements}
We thank Lucas Lassabliere and Diane Zink for proofreading the manuscript,
Antoine Browaeys for pointing to relevant publications,
and Clément de Terrasson and Yohann Machu for useful discussions.
Overall, we extend our thanks to all of Pasqal for providing the technical and human environment that made this work possible.

\clearpage

\bibliography{paper-bibliography}

\appendix
\crefalias{section}{appendix}
\crefalias{subsection}{subappendix}
\crefalias{subsubsection}{subsubappendix}
\makeatletter
\renewcommand{\p@subsection}{\thesection.}
\renewcommand{\p@subsubsection}{\thesection.\thesubsection.}
\makeatother

\clearpage
\section{Physical layer of the stacked-plane architecture\label{app:stack}}

This appendix details the physical layer behind Sec.~\ref{sec:hw_architecture}. We describe how each plane is controlled and what it does (\cref{app:planes}), the spacing between planes (\cref{app:spacing}), the axial transport between them (\cref{app:transport}), and the light that tweezers deposit on data qubits (\cref{app:tweezer_light}).

\subsection{Plane functions and parallel control\label{app:planes}}

\paragraph{Parallel control.}
An AOD replicates the action of a single beam over all the points of a rectangular grid.
To exploit this multiplexing, the static SLM traps of $\mathsf{P}$ and $\mathsf{R}$ lie on a square lattice aligned with the AOD grids, and the atoms of a code block are grouped so that they undergo the same move, local gate or readout together.
An operation on a whole logical block then counts as a single elementary operation, which is the level exposed by the ISA of Sec.~\ref{sec:isa}.

\paragraph{Processing plane $\mathsf{P}$.}
Quantum information stays in $\mathsf{P}$.
Between operations, the global Raman beam applies dynamical decoupling to the whole plane (Sec.~\ref{sec:operations}).
The Rydberg sheet drives fast, high-fidelity CZ gates in one strip at a time~\cite{evered2026highfidelityentanglinggatesnonlocal}.
Entangling gates being among the largest error sources, atoms stay out of the lit strip unless they take part in the next CZ layer, and atoms of a lit strip that must not interact are moved to a dark strip beforehand.

\paragraph{Measurement plane $\mathsf{M}$.}
Fluorescence readout in $\mathsf{M}$ is non-destructive and loss-resolved~\cite{Bluvstein_2025, zeng2026}: an atom stays trapped whatever its state, and an empty trap reveals a loss.
This has two benefits.
Loss events are told apart from measurement errors, so that the decoder can treat them differently.
Atoms also survive the measurement, which reduces the demand for fresh atoms from~$\mathsf{R}$. The atoms are imaged and cooled using a pair of counterpropagating beams at \qty{780}{\nano\metre} along $Oz$~\cite{Bluvstein_2025}.
After each measurement, empty traps are refilled from $\mathsf{R}$ and all atoms of $\mathsf{M}$ are reset to $\ket{0}$ by global optical pumping, ready to serve as ancillas in the next round (steps (5), (6), then (1) of \cref{fig:arch-b}).

\paragraph{Reservoir plane $\mathsf{R}$.}
$\mathsf{R}$ supplies atoms to replace those lost during the computation.
We assume continuous reloading at a sufficient rate, so that the QPU runs indefinitely and $\mathsf{R}$ only needs to hold the losses of a single measurement round.
The rate that suffices depends on the program:
Ref.~\cite{Chiu2025} demonstrated \valReload.
Without continuous reloading, as in Ref.~\cite{Bluvstein_2025}, $\mathsf{R}$ is filled once at the start and depletes over time. It must then be sized for the whole computation, which ends when $\mathsf{R}$ runs out of atoms.

\subsection{Beam shaping\label{app:gaussian}}

Several constraints below involve light aimed at one plane that reaches another, and they depend on the profile of the laser beams.

We shape each beam aimed at one plane with a Gaussian profile along $Oy$ and a flat top along the other transverse axis, $Oz$ or $Ox$. For a beam propagating along $Ox$, with its flat top along $Oz$, the intensity profile reads
\begin{equation}
I(x,y,z)=\frac{I_0}{\sqrt{1+\left(x/x_R\right)^2}}\,
\exp\!\left[-\frac{2y^2}{w(x)^2}\right]\,
\mathrm{rect}\!\left(\frac{z}{L}\right)
\end{equation}

where
\begin{align}
w(x) &= w_0\sqrt{1+\left(\frac{x}{x_R}\right)^2}, \qquad
x_R = \frac{\pi w_0^2}{\lambda}, \\
\mathrm{rect}\!\left(\frac{z}{L}\right) &=
\begin{cases}
1 & |z|\le L/2 \\
0 & |z|>L/2
\end{cases}
\end{align}

with $w_0$ the waist, $\lambda$ the laser wavelength and $L$ the flat top size.

For the beams that are tightly focused on the planes (such as the traps and addressability beams for local single-qubit gates), we use tweezers which are approximated as Gaussian beams focused along both $Ox$ and $Oz$. The beams with wavelength $\lambda$ are focused to a waist $w_0$, their radius grows along the propagation axis~$s$ as
\begin{equation}
  w(s)=w_0\sqrt{1+s^2/s_R^2},\qquad s_R=\frac{\pi w_0^2}{\lambda},
  \label{eq:gauss_w}
\end{equation}
with $s_R$ the Rayleigh length. The trapping tweezers propagate along $Oy$, with wavelength $\lambda_t=\valLambdaT$, waist $w_0=w_t=\valWt$ (\cref{tab:hardware}) and Rayleigh length $y_R=\pi w_t^2/\lambda_t=\valYR$.
With its focus at a depth $y_f$ below $\mathsf{P}$, a tweezer gives in $\mathsf{P}$, at a distance $\rho$ from its axis, the intensity $I=I_0\,\varepsilon(y_f,\rho)$, with $I_0$ its peak intensity and
\begin{equation}
  \varepsilon(y_f, \rho)=\frac{w_t^2}{w^2(y_f)}\exp\!\left[-\frac{2\rho^2}{w^2(y_f)}\right]
  \label{eq:eps}
\end{equation}
the geometric profile, or relative intensity.

\begin{figure}[h]
  \centering
  \includegraphics[width=\columnwidth]{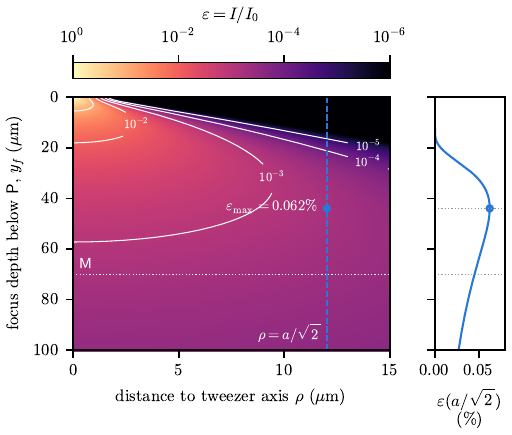}
  \caption{\textbf{Light of a defocused tweezer on a data atom.}
  Relative intensity $\varepsilon(y_f,\rho)$ of \cref{eq:eps} for $w_t=\valWt$ and $\lambda_t=\valLambdaT$, versus the distance $\rho$ to the tweezer axis and the focus depth $y_f$ below~$\mathsf{P}$ (log scale; white lines: decades).
  The side panel shows the profile for data atoms at $\rho=a/\sqrt{2}$, the distance to a neighboring ancilla: it peaks at $\varepsilon_{\max}=w_t^2/2e\rho^2=\valEpsMax$ for $y_f^*=y_R\sqrt{2\rho^2/w_t^2-1}=\valYstar$, before $\mathsf{M}$.}
  \label{fig:eps_map}
\end{figure}

\subsection{Interplane spacing $\Delta_{\mathsf{P}\mathsf{M}}$}\label{app:spacing}
The spacing between the processing and measurement planes balances two needs. The planes must be far enough apart that a beam focused on one plane does not affect the other, and close enough that the moves between them stay short.

The main constraint comes from the \qty{1529}{\nano\metre} shelving beam that hides the data qubits during the readout of the ancillas~\cite{Hu2025, Chiu2025, Bluvstein_2025}. On $\mathsf{M}$, its light shift of the $5P_{3/2}$ state must not perturb the fluorescence imaging: we require $\delta_{1529}^{\mathsf{M}} \lesssim 2\pi \times \qty{100}{\kilo\hertz} \ll \Gamma_{5P}$. On $\mathsf{P}$, it must detune the data qubits from the readout light: we require $\delta_{1529}^{\mathsf{P}} \gtrsim 2\pi \times \qty{1}{\giga\hertz} \gg \Gamma_{5P}$, so that the residual \qty{780}{\nano\metre} light reaching $\mathsf{P}$ does not depump them. The same detuning protects them from the fluorescence photons scattered by the imaged ancillas, which we do not quantify further. Both conditions are thresholds: only the smallest shift on $\mathsf{P}$ and the largest on $\mathsf{M}$ matter, so the non-uniformity of the beam across a plane is irrelevant.

We here fix the \qty{1529}{\nano\metre} laser parameters to be $L \simeq \qty{1.5}{\milli\metre}$, $w_0 = \qty{15}{\micro\metre}$ and $\Delta_{\mathsf{P}\mathsf{M}} = \valDzone$. Using an effective Rabi frequency of around $2\pi \times \qty{6}{\giga\hertz}$ on the $5P_{3/2} \rightarrow 4D_{5/2}$ transition at the beam center (obtained using $\sim \qty{5}{\watt}$ of laser power) gives a light shift of at least $\delta_{1529}^{\mathsf{P}} \simeq 2\pi \times \qty{2.5}{\giga\hertz}$ on $\mathsf{P}$ and at most $\delta_{1529}^{\mathsf{M}} \simeq 2\pi \times \qty{100}{\kilo\hertz}$ on $\mathsf{M}$, which satisfies both constraints.

Tweezer light, in contrast, only weakly constrains the spacing.
We discuss it in the next sections.

\subsection{Axial transport between planes}\label{app:transport}

Ancillas are moved between the processing and measurement planes by the AOD tweezers that hold them, translated along their own optical axis. These tweezers stay on at their depth $U_0^\text{ax}$ during the whole cycle, with no hand-off to a static trap in $\mathsf{M}$. The ancillas are read out, refilled and reset in their tweezers before the $\mathsf{M}\rightarrow\mathsf{P}$ transfer brings them back. To perform interplane transport along the tweezer axis propagation as well as interplane movement, we use three dimensional acousto-optic deflector lens (3D-AODL)~\cite{Lu2026, Picard2026}, which requires 4 AODs, i.e.\ two pairs, and is compatible with the typical traveling distances and movement speed that are required. Dynamic holograms also move atoms along the tweezer axis~\cite{Engel2026, Hoare2026, Duan2026}, but at the kilohertz refresh rate of the light modulator. While this technique will surely improve, we focus on AOD controls for axial tweezers.
For interplane transport not to slow down the error-correction cycle, a move over $\Delta_{\mathsf{P}\mathsf{M}}$ should take about as long as a typical in-plane move. In-plane transport of optical tweezers routinely reaches effective accelerations $A \approx \valAcc$, corresponding to \qty{55}{\micro\metre} in \qty{200}{\micro\second}~\cite{bluv2021, Bluvstein2023, Zhou_2025}. A move that accelerates and then decelerates symmetrically at $A$ covers $\Delta_{\mathsf{P}\mathsf{M}}$ in
\begin{equation}
  t_m = 2\sqrt{\Delta_{\mathsf{P}\mathsf{M}}/A},
\end{equation}
so matching this acceleration for axial transport gives $t_m \approx \qty{225}{\micro\second}$ for $\Delta_{\mathsf{P}\mathsf{M}} = \valDzone$, the ramp of the move model of \cref{sec:primitives}.

From \cref{eq:eps}, the maximal restoring force of a tweezer of depth $U_0$ is $1.21\,U_0/w_t$ radially and $0.65\,U_0/y_R$ axially, a ratio $1.87\,y_R/w_t\approx4.8$ for $w_t=\valWt$ at $\lambda_t=\valLambdaT$.
Static SLM tweezers have depths $U_0/h=\valUslm$ and moving AOD tweezers $U_0^\text{ax}/h = \valUmt$ (\cref{tab:hardware}). Axially, the latter then exert about the force of a \qty{5.2}{\mega\hertz} trap radially, more than the \qty{4}{\mega\hertz} at which Ref.~\cite{bluv2021} reaches $A$.

These deeper tweezers also shine more light on the data atoms of~$\mathsf{P}$.
At the distance $\rho=a/\sqrt{2}$ between a data atom and a neighboring ancilla, the light of a tweezer focused at a depth $y_f$ below $\mathsf{P}$ reaches at most $\varepsilon_{\max}=\valEpsMax$ of its peak intensity, for $y_f^*\approx\valYstar$ (\cref{fig:eps_map}). Every transfer crosses this maximum before reaching $\mathsf{M}$.
In units of the depth of the data traps, the four neighboring ancillas transferred at once thus add at most $4\times5\times0.062\%\approx1.25\%$, and up to $1.9\%$ if two of these tweezers share an optical frequency and interfere. The four tweezers parked in $\mathsf{M}$, at $\varepsilon(\Delta_{\mathsf{P}\mathsf{M}},a/\sqrt{2})=0.045\%$ each, add $0.9\%$.
This light is red-detuned, hence attractive: it deepens the data traps rather than releasing their atoms.
Its radius at the data atoms, $w(y_f^*)=\sqrt{2}\rho=a\approx\qty{17}{\micro\metre}$, is much larger than $w_t$. Over a data trap it therefore acts as a nearly uniform offset, which leaves the motion unchanged, plus a gradient and a weak curvature.
The curvature changes the frequencies of the data trap by less than $10^{-4}$.
The gradient displaces the trap center while the tweezers move. In the plane, each tweezer displaces it by at most \qty{0.09}{\nano\metre}, and the four contributions cancel. Along $Oy$, each tweezer displaces it by \qty{0.33}{\nano\metre}, and the four contributions add up to \qty{1.3}{\nano\metre}, since all the foci lie below $\mathsf{P}$.
A force $F(t)$ that goes from one constant value to another leaves a harmonic oscillator of frequency $\omega$ with
\begin{equation}
  \Delta n=\frac{\left|\int\dot F(t)\,e^{i\omega t}\,dt\right|^2}{2m\hbar\omega^3}
  \label{eq:heating}
\end{equation}
additional motional quanta, whatever its initial state.
In the plane, the transfer is adiabatic for the data trap ($\omega_\text{rad}t_m\approx98$, $\omega_\text{rad}/2\pi=\qty{68.9}{\kilo\hertz}$) and $\Delta n<10^{-10}$.
Along $Oy$, the trap is softer ($\omega_\text{ax}/2\pi=\qty{18.8}{\kilo\hertz}$) and the force rises and falls within about one period, so that the bang-bang transfer leaves $\Delta n=\num{2.2e-4}$ axial quanta, i.e.\ at most \num{9e-4} per SE round.
For a classical thermal atom of temperature $T$, an energy kick $\delta E$ raises the probability that its axial energy exceeds the trap depth $U_0$ by $(\delta E/U_0)\,x(1+x)e^{-x}$, with $x=U_0/k_BT$. For any $T$, this is at most $0.84\,\delta E/U_0=0.84\,\Delta n/N$, with $N=U_0/\hbar\omega_\text{ax}\approx266$ quanta, i.e.\ \num{7e-7} per transfer.
Mid-SWAP replaces every data atom within two rounds, i.e.\ four transfers, so that tweezer light adds at most \num{3e-6} to the loss probability of a data atom, against \num{1.3e-4} per CZ gate (\cref{tab:stated-noise-amplitudes}).

Data-qubit loss errors from interplane movements can thus be considered negligible compared to the other error mechanisms.

Note that a larger spacing would barely improve the numbers: beyond $y_f^*$ the stray light falls only by a factor 3 when the focus depth doubles, from $0.045\%$ at \qty{70}{\micro\metre} to $0.015\%$ at \qty{140}{\micro\metre}.
Hence, in our setting, ancilla tweezer light does not set $\Delta_{\mathsf{P}\mathsf{M}}$.

\subsection{Tweezer light on data qubits\label{app:tweezer_light}}
\begin{figure*}
  \centering
  \includegraphics[width=0.8\textwidth]{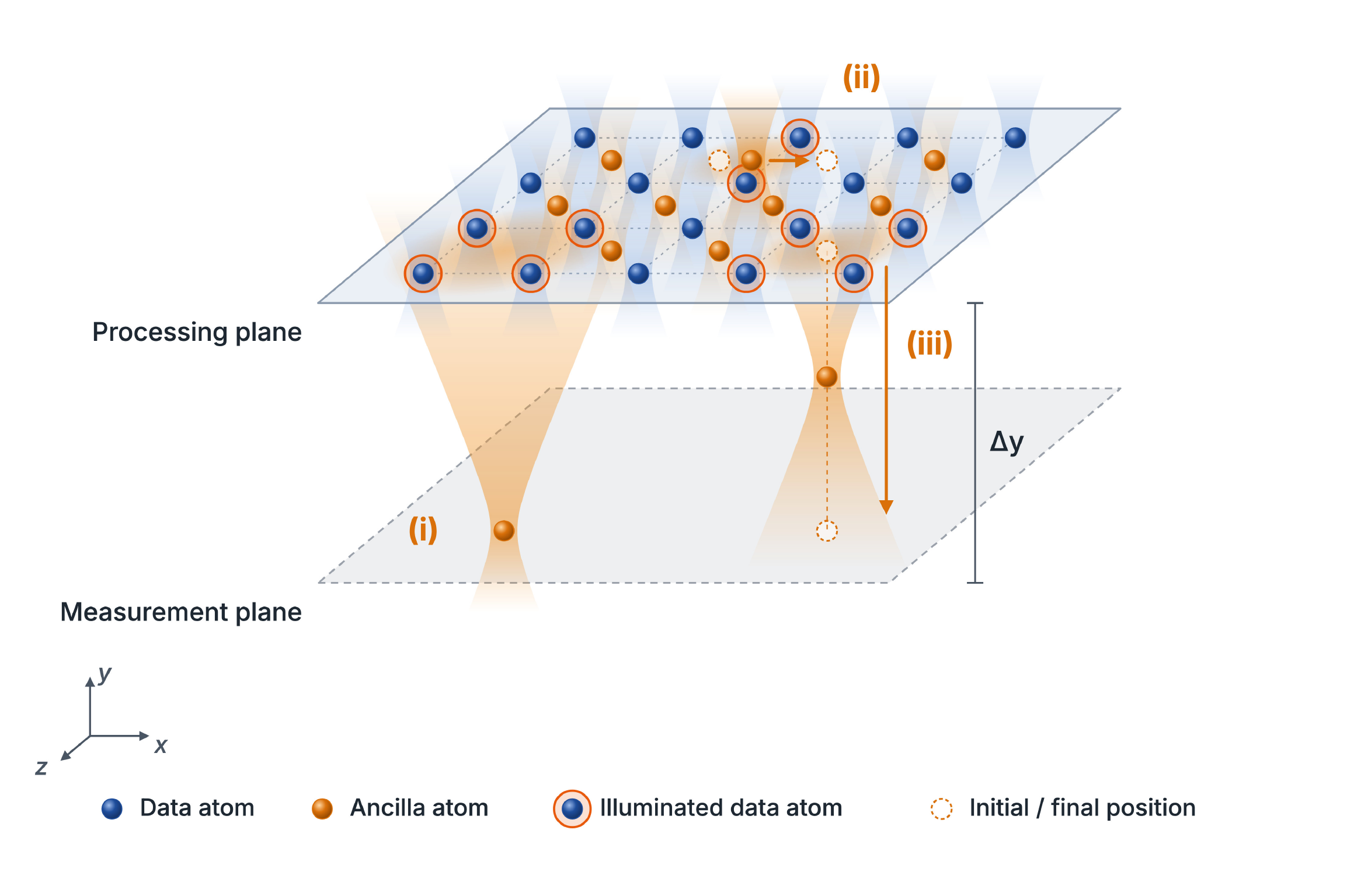}
  \caption{\textbf{Tweezer light on data atoms.}
  Data atoms (blue) sit in the processing plane~$\mathsf{P}$ and ancillas (orange) at the plaquette centers; the measurement plane~$\mathsf{M}$ lies $\Delta_{\mathsf{P}\mathsf{M}}$ below.
  (i)~Tweezer holding an ancilla in~$\mathsf{M}$ during readout and reset: its defocused light reaches the data atoms around its axis.
  (ii)~In-plane move in~$\mathsf{P}$: the neighboring data atoms see only the Gaussian tail of the focus.
  (iii)~Axial transfer from~$\mathsf{P}$ to~$\mathsf{M}$: the moving focus places the four data atoms around the ancilla inside the cone of the beam.
  Circled: illuminated data atoms; dashed circles: initial and final ancilla positions.}
  \label{fig:crosstalk}
\end{figure*}

Tweezers aimed at atoms in other planes deposit part of their light on data atoms (\cref{fig:crosstalk}) and shift their qubit frequency.
We here discuss the magnitude of the induced $Z$ errors on data qubits.
For the $m_F=0$ hyperfine clock qubit states of ${}^{87}$Rb, light that lowers the ground-state energy by $U$ shifts the qubit frequency by
\begin{equation}
  \delta=\frac{\eta\,U}{\hbar},
  \label{eq:delta}
\end{equation}
with $\eta\simeq\omega_\text{hf}/\Delta_\text{eff}\sim\valEta$ at $\lambda_t=\valLambdaT$, where $\omega_\text{hf}=2\pi\times\qty{6.8}{\giga\hertz}$ is the hyperfine splitting and $\Delta_\text{eff}$ the detuning of the trap light from the D lines, weighted by their line strengths.

The ancillas never leave their tweezers, which stay on at the depth $U_0^\text{ax}/h=\valUmt$ (\cref{tab:hardware}) during the whole cycle (\cref{app:transport}).
The light of these ancilla tweezers reaches a data atom in three situations (\cref{fig:crosstalk}).
When the ancillas move within $\mathsf{P}$, a data atom sees at most $\varepsilon(0,b)\approx\num{8e-8}$, which we neglect.
Two phenomena remain: the ancillas parked in $\mathsf{M}$, and their transfers between $\mathsf{P}$ and $\mathsf{M}$.
For a data qubit at the center of a patch, we sum the light of all the ancilla tweezers of the register.

\paragraph{Ancillas parked in $\mathsf{M}$.}
Parked ancillas shift the data qubit by $\delta_\mathsf{M}=\qty{42}{\milli\radian\per\milli\second}$ (\cref{eq:delta}).
The ancilla tweezers are focused $\Delta_{\mathsf{P}\mathsf{M}}=\valDzone$ below $\mathsf{P}$, and each of the four around a data atom lights it with $\varepsilon(\Delta_{\mathsf{P}\mathsf{M}},a/\sqrt{2})=0.045\%$ of its peak intensity.
The ancillas stay in $\mathsf{M}$ for their readout, cooling and reset, $T_\text{Meas}+T_\text{cool}+T_\text{reset}=\qty{370}{\micro\second}$ (\cref{tab:hardware}), and then until the next SE round of their patch.
Between two SE rounds, a patch waits for its logical gates, its moves and the reaction time, up to \valIdleMax{} (\cref{sec:isa}).
Of an SE round of $\tau_\bullet=\valTse$, the ancillas spend these \qty{370}{\micro\second} in $\mathsf{M}$, and the remaining \qty{1.38}{\milli\second} in the two transfers and in $\mathsf{P}$ (\cref{app:physical}).
In the synchronized adder, two consecutive SE rounds of a patch start on average \qty{5.1}{\milli\second} apart (\cref{sec:results}).
The ancillas thus stay parked for $T_\text{park}\approx\qty{5.1}{\milli\second}-\qty{1.38}{\milli\second}\approx\qty{3.7}{\milli\second}$ per round.

\paragraph{Transfers between $\mathsf{P}$ and $\mathsf{M}$.}
During a transfer, the data atoms enter the cone of the ancilla tweezers, where $\varepsilon$ reaches up to $\varepsilon_{\max}=\valEpsMax$ at $y_f^*=\valYstar$ (\cref{fig:eps_map}).
The focus moves by $\Delta_{\mathsf{P}\mathsf{M}}$ in $t_m=\tau(\Delta_{\mathsf{P}\mathsf{M}})\approx\qty{0.23}{\milli\second}$ (\cref{eq:move}), along the profile $y_f(t)$ of \cref{app:transport}.
Each transfer thus shifts the phase of the data qubit by
\begin{equation}
  \varphi_\text{tr}=\frac{\eta U_0^\text{ax}}{\hbar}\sum_i\int_0^{t_m}\varepsilon\big(y_f(t),\rho_i\big)\,\dd t\approx\qty{5.2}{\milli\radian},
  \label{eq:phi}
\end{equation}
where the sum runs over the ancilla tweezers $i$, at distances $\rho_i$ from the data atom, and $\eta=\valEta$.
A round has two transfers, $\mathsf{P}\rightarrow\mathsf{M}$ and back, hence $2\varphi_\text{tr}\approx\qty{10.4}{\milli\radian}$.

\paragraph{Phase per round and residual error.}

Over a round, the data qubit acquires $\varphi=\delta_\mathsf{M}T_\text{park}+2\varphi_\text{tr}$.
That is \qty{0.17}{\radian} for an average round of the adder.
Left uncompensated, this known phase rotation can be interpreted as an equivalent $Z$ error with probability $p_Z=\sin^2(\varphi/2)\approx\num{7e-3}$, so that it must be cancelled.

Dynamical decoupling in $\mathsf{P}$ cancels most of this phase (along with other acquired phases), provided that the data qubits acquire the same phase before and after each echo pulse.
We estimate the effect of an imperfect cancellation, for example of a change of the tweezer intensity between the two halves of the echo.
Consider an illustrative relative variation of the ancilla tweezer intensity of $\sigma_I=\valSigmaI$.
The residual phase is $\sigma_I\varphi$.
It gives a $Z$ error $p_Z=\sin^2(\sigma_I\varphi/2)\approx\num{7e-7}$ per data qubit for an average round, and at most \num{5e-6} after a wait of \valIdleMax, both negligible.

For an uncompensated transfer $\mathsf{P}\rightarrow\mathsf{M}$, the $Z$ error has probability $p_Z=\sin^2(\varphi_\text{tr}/2)\approx\num{7e-6}$.
This is negligible compared to the processing errors on data qubits (\cref{tab:stated-noise-amplitudes}).
If needed, dynamical decoupling tailored to the $\mathsf{P}\leftrightarrow\mathsf{M}$ round trip would help suppress this error.

Overall, data-qubit $Z$ errors from interplane movements can be considered negligible compared to the other error mechanisms.

\section{Architecture of fault tolerance}

\begin{figure*}
      \centering
    \includegraphics[width=1.\linewidth]{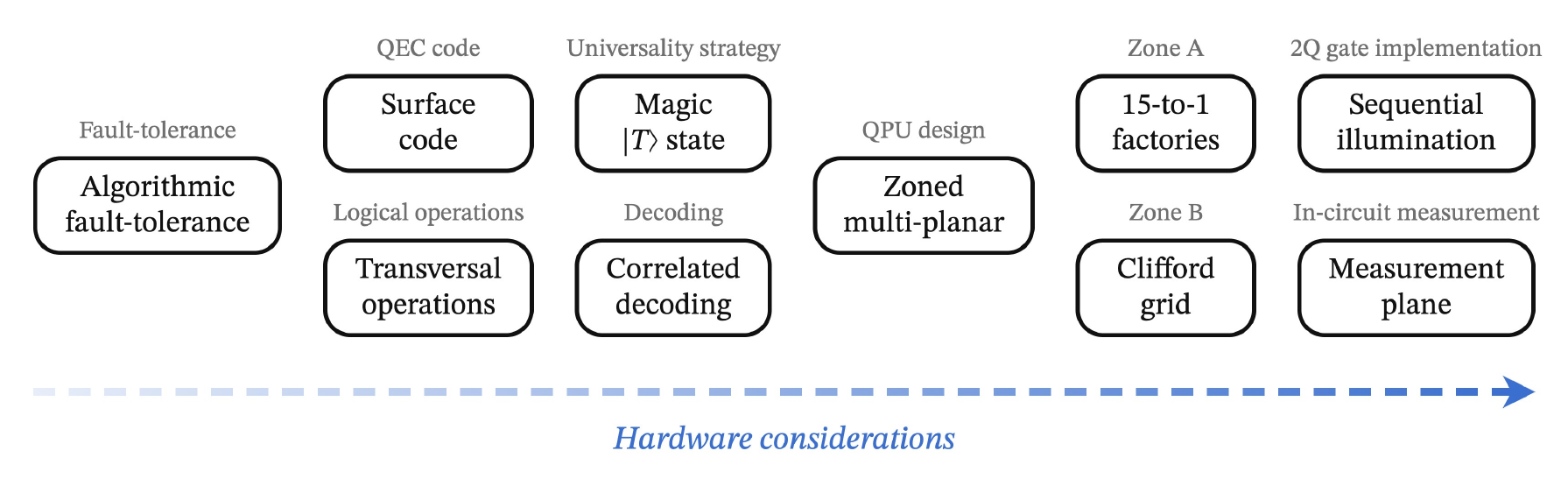}
    \caption{Architecture of fault tolerance and design choices for the surface code instance, ranging from fault-tolerant schemes to hardware zones on a neutral-atom computer.}
    \label{fig:our_ft_strat}
\end{figure*}

This appendix motivates the fault-tolerance choices of \Cref{sec:archi_surface_code}: for each building block, it gives the rationale, the alternatives considered, and the resulting error budgets. The retained design choices are summarized in \Cref{fig:our_ft_strat}. 

The fault-tolerance bricks of \Cref{fig:our_ft_strat} are detailed below (correlated decoding is covered by the fault-tolerance strategy); the hardware bricks are described in \Cref{sec:hw_architecture} and Appendix~\ref{app:stack}. First, we go over the fault-tolerance strategy, algorithmic fault tolerance (\Cref{app:FT-strategy}), then the quantum error-correcting code instance chosen here (\Cref{app:QEC-rotated-surface-code}). Logical operations then follow, together with their associated errors (\Cref{app:Logical-protocols}) and the source of universality (\Cref{app:magic_states}).

\subsection{Fault-tolerance strategy}
\label{app:FT-strategy}
Recent breakthroughs have challenged the conventional fault-tolerance (FT) strategy~\cite{Litinski_2019}, which treats logical qubits independently during decoding and emphasizes checking each logical state regularly. While this may be needed for lattice-surgery implementation of gates, transversally implemented operations enable a new paradigm — coined algorithmic fault tolerance~\cite{cain2025fastcorrelateddecodingtransversal, Zhou_2025, Zhou_2025b}, which is the chosen high-level fault-tolerance strategy in this study.
In this new paradigm, correlated decoding is only used to interpret \textit{some} logical in-circuit measurements — conditional on the already measured logical patches. Indeed, because logical operators propagate the same way as a Calderbank–Shor–Steane (CSS) code’s stabilizers during a transversal circuit, such mid-circuit measurements are either deterministic or random by construction, and their values are set by the backpropagation of the logical operators measured. If they are classified as random, no logical correction needs to be inferred for them: an error that flips such an outcome is equivalent to a logical operator that already makes it uniformly random, so the decoder may resolve this ambiguity arbitrarily, e.g.\ by a random draw, provided that subsequent outcomes and feedforward are interpreted consistently. Should they be deterministic, correlated decoding over the circuit is needed to infer whether the transversal measurement outcome should be flipped.

Because algorithmic fault tolerance focuses on the classical measurement distribution and its statistical distance to the ideal one, it alleviates requirements on the state of the logical qubit at each timestep. As such, performing $\mathcal{O}(d)$  rounds of syndrome extraction after each operation is unnecessary, and even detrimental, when using correlated decoding: under reasonable neutral-atom noise assumptions, a single round per logical Clifford primitive ($\mathrm{I}, \mathrm{H}, \mathrm{S}, \mathrm{CX}$) gives the lowest logical error rate, which grows with the number of rounds per gadget~\cite[Appendix~C]{Ismail_2026}. An immediate consequence is that the space-time volume of Clifford operations goes from $\mathcal{O}(d^3)$ in conventional FT to $\mathcal{O}(d^2)$, a reduction by a factor of order $d$ ($\valD$ here).
Having outlined the FT strategy, we now turn to the code that serves as its building block: the rotated surface code. 
\subsection{Quantum error-correcting code: the rotated surface code} 
\label{app:QEC-rotated-surface-code}
The surface code~\cite{Dennis_2002} is a CSS stabilizer code defined on a two-dimensional lattice. It is labeled by the triplet notation $[[n=d^2,k=1,d]]$ encoding $k=1$ logical qubit into $d^2$ physical qubits with code distance $d$. 
Its stabilizer group $S$ is thus generated by $n-k=d^2-1$ independent stabilizers, and standard SE circuits require the same number of ancilla qubits. Due to the CSS nature of the code, generators are split into two types: $X$-type stabilizers (measuring products of Pauli-$X$ operators) and $Z$-type stabilizers (measuring products of Pauli-$Z$ operators), these two types commuting by construction. As a 2-D local code, the $d^2$ data qubits can be arranged on a $d\times d$ grid, while the $d^2-1$ ancilla qubits measuring the stabilizers act only on neighboring qubits. 

For $d=3$ (\textit{resp.} $d=7$), the code parameters are $[[9,1,3]]$ ($[[49,1,7]]$): $9$ ($49$) data qubits encoding 1 logical qubit with distance 3 ($7$), correcting any single-qubit (three-qubit) Pauli error.
The $X$-type stabilizer generators (and likewise the $Z$-type ones) consist of:
\begin{itemize}[noitemsep,topsep=2pt]
    \item[-] $4$ (\textit{24}) $X$-type stabilizers, of which
    \begin{itemize}[noitemsep,topsep=0pt]
        \item[-] $2$ (\textit{18}) weight-4 (bulk plaquettes)
        \item[-] $2$ (\textit{6}) weight-2 (boundary plaquettes)
    \end{itemize}
\end{itemize}
The $X$-type and $Z$-type plaquettes alternate in a checkerboard pattern, with the weight-2 $X$ and $Z$ plaquettes on opposite pairs of boundaries (\Cref{fig:surfacecode}). Each logical qubit of the processor is such a $d=\valD$ patch.

\subsection{Logical protocols}\label{app:Logical-protocols}

In this subsection, we describe the logical protocols envisioned for the surface code. Each acts on whole patches at once, relying on the parallel control of AODs and on atom shuttling for non-local connectivity, as implemented in \Cref{sec:hw_architecture} and Appendix~\ref{app:physical}. The main text (\Cref{sec:sc_logical}) summarizes the retained implementations; here we motivate them and review the alternatives.

\subsubsection{Transversal and fold-transversal gates}
We first recall the formalism of transversal and fold-transversal operations, on which all the protocols below rely.
A logical gate $U_L$ is called \textit{transversal} if its action on the code can be implemented by applying a physical gate $u_i$  to each physical qubit $i$ of the block(s) independently, and hence, in parallel. More formally:

$$
U_L = \bigotimes_{i=1}^n u_i \quad
$$

where $u_i$ is a single-qubit (or two-qubit) gate acting on one qubit (or one pair of qubits) of the codeblock(s) considered. If $\forall i, u_i = u$, then the gate is called \textit{strictly} transversal. The CNOT is an example: it is strictly transversal for any CSS code, such as the rotated surface code. Such gates are of interest as they are inherently fault-tolerant due to the containment of fault propagation inside a codeblock.

More generally, a logical gate is $k$-fold transversal~\cite{chakraborty2026nogotheoremfaulttolerant} if there exists a disjoint partition in $m$ parts of the physical qubits $\{s_i\}_{i=1}^m$
  such that

\begin{equation}
    \bigcup_{i=1}^m s_i = \{1, 2, \dots, n\} \quad \text{,} \quad s_j\cap s_i = \emptyset \quad \text{and} \quad \left| s_i \right|<k+1
\end{equation}

The corresponding logical operator is then

$$
U_L = \bigotimes_{i=1}^m U_{s_i} \quad
$$

Using this generalization, transversal gates can be seen as 1-fold transversal gates, and the case of 2-fold transversal is what the literature usually calls fold-transversal gates: one performed by applying one- and two-qubit physical gates on a disjoint partition of the qubit patch.

\subsubsection{$\ket{0}_L$ and $\ket{+}_L$ transversal initializations}

$\ket{0}_L$ initialization is transversal on the surface code: initializing all data qubits in $\ket{0}$, then measuring stabilizers projects its quantum state onto the codespace, up to Pauli corrections, inferred from the syndromes and tracked in software. The first round of $Z$ stabilizer measurements is deterministic under noiseless execution, as opposed to random-outcome $X$ stabilizer measurements. A measurement error on an $X$ stabilizer in this first round therefore cannot be distinguished from a genuine outcome, and conventionally $\mathcal{O}(d)$ rounds of syndrome extraction are required to reliably infer the $X$-stabilizer values. These rounds allow the reconstruction of the physical state from noisy stabilizer measurements, before doing any computation with the patch. These $\mathcal{O}(d)$ rounds can however be trimmed down to $\mathcal{O}(1)$ thanks to algorithmic fault tolerance~\cite{Zhou_2025} (\Cref{app:FT-strategy}). For initialization specifically, the argument goes as follows. The only undetectable errors left by a single noisy round are $Z$-type, and emerge from measurement errors on the randomly initialized $X$ stabilizers. Those are, at worst, equivalent to a harmless logical $Z_L$ acting on $\ket{0}_L$, i.e.\ to the logical stabilizer of the initial state, which leaves it invariant. Since all subsequent logical operations are transversal Clifford gates, such an error propagates through the circuit in the same way as its companion logical stabilizer does. Consequently, a propagated error that commutes with a later logical measurement leaves its outcome unchanged, while one that anticommutes with it flips an outcome that its companion stabilizer already makes uniformly random: the joint measurement distribution is thus unaffected. With correlated decoding and in-software consistency restoration, the logical measurement distribution of the whole algorithm is reproduced up to a deviation exponentially small in $d$~\cite{Zhou_2025}, even though the physical state is not close to a codeword. A single round of syndrome extraction is thus sufficient for $\ket{0}_L$ initialization. As $\ket{+}_L$ initialization is only the dual of $\ket{0}_L$ initialization, the same reasoning holds by exchanging the roles of $X$ and $Z$.\\

Initializing in $\ket{0}_L$ (\textit{resp.} $\ket{+}_L$) is therefore done by initializing all data qubits in $\ket{0}$ (\textit{resp.} $\ket{+}$), then performing one round of syndrome extraction.
\subsubsection{Logical \texorpdfstring{$Z_L$ and $X_L$}{ZL and XL} measurements}
Likewise, a logical $\mathrm{Z_L}$ (\textit{resp.} $\mathrm{X_L}$) measurement is transversal in the surface code. Its protocol is simply a global measurement of all data qubits in the $Z$ (\textit{resp.} $X$) basis. Besides reading out the logical operator, it enables a final stabilizer measurement of the $Z$ (\textit{resp.} $X$) plaquettes. On a neutral-atom processor, this amounts to shuttling data patches to the measurement plane $\mathsf{M}$, then measuring them in the $Z$ basis. A logical $\mathrm{X_L}$-basis measurement requires an additional global Hadamard $ \rm H^{\otimes{n}}$ gate before inter-plane shuttling.

\subsubsection{Syndrome extraction \label{app:se}}
Logical patches in computation require frequent syndrome extraction to project them back onto the code space and to gain information on both the stabilizer outcomes and qubits' physical states. The detector values, inferred from the syndromes, are then fed to the decoder, which can in turn correct the error channels each physical qubit undergoes. Since atom loss takes up to 60\% of the error budget of the entangling gate in neutral-atom processors~\cite{evered2026highfidelityentanglinggatesnonlocal}, syndrome extraction strategies need to handle both Pauli errors and atom loss~\cite{Perrin2025, Baranes_2026, liu2026achievingoptimaldistanceatomlosscorrection}.

\paragraph{Loss-handling syndrome extraction circuit.}
Such loss-handling SE strategies for neutral-atom surface codes have already been studied~\cite{liu2026achievingoptimaldistanceatomlosscorrection, Baranes_2026}. When combined with state-selective readout~\cite{Bluvstein_2025}, which distinguishes the outcomes $\{0, 1, \textit{Lost}\}$, these strategies detect and correct atom loss.

Among these, Mid-SWAP SE~\cite{liu2026achievingoptimaldistanceatomlosscorrection, atomcomputing2026} achieves one of the best logical performances under both Pauli and loss channels, with little-to-no circuit overhead. The exact implementation of the Mid-SWAP surface code SE circuit requires each ancilla qubit interacting with a data qubit in the first CZ of a standard surface code SE round to have its role swapped (using a physical SWAP gate) with the corresponding data qubit. This small overhead, consisting of physical SWAPs after the first entangling gate of the circuit on some data and ancilla qubits, enables earlier detection of data-qubit loss and mitigates motional heating, improving both the effective circuit distance and threshold for loss-aware decoders~\cite{liu2026achievingoptimaldistanceatomlosscorrection}.

\paragraph{SE circuit scheduling.}
Designing syndrome extraction circuits also involves choosing a schedule of stabilizer extraction, possibly compromising performance because of harmful gate ordering, creating undesired \textit{hook errors}~\cite{Dennis_2002, Tomita_2014}. \textit{Hook errors} are single $X$ (or $Y$) faults on an ancilla qubit\footnote{Neutral-atom Clifford circuits are compiled in $\set{\mathrm{H},\mathrm{CZ}, \mathrm{S}}$, and as noted in Refs.~\cite{Krinner_2022, Bluvstein_2025}, only $X$ and $Y$ errors on the ancilla propagate through the subsequent CZ gates in surface code compiled SE circuits.} between the second and third CZ of the surface code SE circuit, that propagate onto two data qubits. Since they are dependent on the scheduling of the CZ gates, clever schedules can reduce their impact on performance~\cite{Bluvstein_2025, Krinner_2022, Tomita_2014, hirai2026hookssurfacecodedistancepreserving, kishony2026surfacecodeoffthehookdiagonal}. While it seems straightforward that loss-resistant SE circuits demand more hardware, two different schedules can also substantially change the hardware complexity of an SE round. For example, a standard scheduling of the rotated surface code~\cite{Tomita_2014}, denoted \textit{NZ} in the following, alternates different schedules spatially: the \textit{N} schedule is used for $Z$ plaquettes and the \textit{Z} schedule for $X$ plaquettes (\Cref{fig:clifford_operations}). This choice requires at least two pairs of AODs to achieve fast cycles and avoid harmful hook errors completely. Its Pauli circuit distance, defined as the minimal number of faults that flip an observable without being detected by the circuit's detectors, $d_{\mathrm{circ}}=\min(d^X_{\mathrm{circ}}, d^Z_{\mathrm{circ}})$, is unaffected: $d_{\mathrm{circ}}=d$. In contrast, a temporally alternated global schedule, such as \textit{Z-N-N$_r$-Z$_r$}~\cite{Bluvstein_2025}, requires only one pair of AODs. While it mitigates the distance-halving effects of hook errors on both basis, it does not completely negate them, giving $d_{\mathrm{circ}}=\lfloor(2d+1)/3\rfloor\approx 2d/3$.

\paragraph{Retained SE circuit.} Even though \textit{NZ} scheduling performs best against Pauli errors, it still needs to be coupled with Mid-SWAP SE to handle atom loss. In a strict \textit{Mid-SWAP-NZ} circuit, only a subset of the data qubits is reloaded. Alternating \textit{Mid-SWAP-NZ} and \textit{Mid-SWAP-N$_r$Z$_r$} in time refreshes the whole support of the logical qubit, boundary included, in two SE rounds~\cite{liu2026achievingoptimaldistanceatomlosscorrection}. This is the retained circuit for the study (\Cref{fig:clifford_operations}).

\subsubsection{Entangling gate}

The rotated surface code being a CSS code, its CNOT is \textit{strictly} transversal. Once lowered to a physical transversal CNOT, a physical $\rm H_{target}\, CZ\, H_{target}$ protocol for every corresponding pair of qubits is enough\footnote{Patches should however share the same orientation.}.

\subsubsection{Hadamard gate}
    \label{app:hadamard}

Performing a global physical $\mathrm{H}$ gate on all data qubits does not yield a logical $\mathrm{H_L}$ gate: it does so up to a rotation of the patch, as $Z$ (\textit{resp.} $X$) stabilizers are sent to $X$ (\textit{resp.} $Z$) stabilizers~\cite{Dennis_2002}. As such, the Hadamard gate is transversal up to a code automorphism: the physical operations that need to be performed are a physical Hadamard on all data qubits, and a patch rotation of $\pi/2$, implemented by moving atoms around. This is not a strict protocol: if a logical $\mathrm{H_L}$ arises at the beginning of a patch lifecycle, the cumbersome rotation may be absorbed in the initialization. Similarly, if a logical $\mathrm{H_L}$ appears at the end of the lifecycle of a patch, the logical operators can be interpreted correctly by accounting for the rotation in post-processing.
The rotation is, however, necessary if one of the two patches that need to be entangled does not share the same orientation as the other.
We retain the rotation by two reflections, about a horizontal axis with a regular AOD pair and then about the diagonal with a tilted AOD~\cite{chen2024transversallogicalcliffordgates}, each reversing the order of the lines with the divide-and-conquer algorithm~\cite{xu2023constantoverheadfaulttolerantquantumcomputation}; its cost is given in \Cref{sec:sc_logical} and Appendix~\ref{app:physical}.
This rotation lasts \valThRot, about twice an SE round, and can dominate a program: patch rotations take 55\% to 78\% of the execution time of the benchmarks of NAQsim~\cite{ueno2026naqsim}.
Its authors reduce this share by skipping the rotations that two entangled patches do not need, and by turning a patch as a whole on dedicated sites whose static traps are switched off.
We have not explored these directions.
Three shears along the axes of a regular AOD pair would also rotate the patch without the tilted AOD, in 10 moves at $d=7$ instead of \valHmoves~\cite{Hartweg2026}.

\subsubsection{Phase gate}

The phase ($\mathrm{S}$) gate is important for a surface code based universal quantum computer, as it makes it possible to realize the full Clifford group — combined with the Hadamard and $\mathrm{CNOT}$ gates. For $\mathrm{T}$-gate teleportation requiring Clifford feedforward, it even unlocks the implementation of arbitrary unitaries to desired precision~\cite{dawson2005solovaykitaevalgorithm, Barenco_1995, Nielsen_Chuang_2010, boykin1999universalfaulttolerantquantumcomputing}. To our knowledge, three protocols implement this gate in transversal surface-code computation, each with its trade-offs: gate teleportation (t$\mathrm{S}$), and the inter-SE and intra-SE fold-transversal gates\footnote{Excluding non-transversal procedures such as that of Ref.~\cite{Gidney_2024_Y_basis}.}.

\paragraph{Gate teleported phase gate (t$\mathrm{S}$ gate).}

Phase gates can be teleported \textit{via} a 1-bit teleportation circuit~\cite{Zhou_2000} using a $\ket{\mathrm{Y}} = \ket{+i} = \mathrm{S}\ket{+} = \frac{1}{\sqrt{2}}(\ket{0}+i\ket{1})$ state, prepared at arbitrary fidelity using cultivation~\cite{gidney2024magicstatecultivationgrowing} or distillation~\cite{Zhou_2025}. These resource states can then be \textit{catalyzed}~\cite{gidney2017slightlysmallersurfacecode} using existing high-fidelity states, enabling a reduction in the space-time footprint of the t$\mathrm{S}$ gate~\cite{sunami2025transversalsurfacecodegamepowered}.

\paragraph{Inter-SE fold-transversal protocol (Inter-$\mathrm{S}$ gate).}

The $\mathrm{S}$ gate is also fold-transversal on the rotated surface code~\cite{Ismail_2026}, enabling a constant-depth $\mathrm{S}$-gate circuit with no need for ancilla qubits, as opposed to the previous method. This identity requires $\rm CZ$ gates to be performed between data qubits of the same patch, along a shifted diagonal, and physical $\mathrm{S}$ gates to be applied to qubits on that same diagonal. Since the gate can be implemented between SE rounds, the protocol is coined \textit{Inter-$\mathrm{S}$ gate}. The price is an effective distance reduced by one, compared to performing the fold-transversal gate during the SE circuit~\cite{Ismail_2026}.

\paragraph{Intra-SE fold-transversal $\mathrm{S}$ gate (Intra-$\mathrm{S}$ gate).}
The $\mathrm{S}$ gate is fold-transversal on the unrotated surface code, and the rotated surface code and its ancillas form an unrotated surface code in the middle of the SE circuit. The phase gate can therefore be performed during syndrome extraction~\cite{chen2024transversallogicalcliffordgates}. This modifies the decoding graph, but keeps the full circuit distance.

\paragraph{Retained phase gate strategy.}

While the Intra-$\mathrm{S}$ protocol introduces difficulties in the decoding problem because of hyper-edge errors~\cite{chen2024transversallogicalcliffordgates}, its logical performance remains on par with other logical Clifford gates~\cite{Ismail_2026}, yielding slightly better performance than the CNOT gate for instance, using the MWPF decoder~\cite{wu2025minimumweightparityfactordecoder}. We retain the Intra-$\mathrm{S}$ protocol for this study. Its error rates are low, its circuit distance is higher than that of the Inter-$\mathrm{S}$ gate, and its space-time overhead is lower than that of t$\mathrm{S}$, which requires distillation and resource-state storage.

\subsubsection{Clifford logical performances under neutral-atom noise}\label{app:noise_model}

We detail here the expected logical performances of the Clifford gate implementations considered above (stated in \Cref{tab:failure_probabilities}). Under neutral-atom noise and algorithmic fault-tolerance assumptions, independent logical error channels from surface code Clifford gates can be extracted~\cite{Ismail_2026}\footnote{It however neglects boundary contributions from transversal initialization and measurements. This assumes sufficiently deep circuits and a logical measurement and initialization failure probability of the same order as that of one idle gadget.}. These low logical failure rates justify the use of distance-\valD{} rotated surface codes for the megaquop regime, assuming below-threshold physical noise $p_{\mathrm{ph}} = p_{\mathrm{CZ}} + 2p_{\mathrm{CZ,loss}} + p_{\mathrm{move}} + p_{\mathrm{move,loss}} \approx \valPph$ (\Cref{tab:stated-noise-amplitudes})~\cite{Ismail_2026}. Even in the magic state factory, Clifford infidelities dominate over the contribution of the $\ket{T}$ state inputs: the distillation output is Clifford-limited (\Cref{app:magic_states}).

Physical idling is left out of the noise model of \Cref{tab:stated-noise-amplitudes}.
Because we cap the interval between 2 SE rounds at $\qty{10}{\milli\second}$,
we expect a typical $T_2\gtrsim\valTtwo$ (under dynamical-decoupling) to be high enough so that physical idling contribution is minimal.

\begin{table}[htbp]
\caption{Projected experimental noise
($p_{\rm ph}\approx \valPph$), obtained by uniformly scaling the current-hardware noise model of Table II of Ref.~\cite{Ismail_2026}. Unless stated otherwise, $p$ is a depolarizing probability.}
\label{tab:stated-noise-amplitudes}
\tablestyle
\begin{tabular}{@{}ll@{}}
\toprule
Atomic operation & Noise magnitude \\
\midrule
Initialization  & $p = 3\times10^{-4}$ \\
1-qubit gate         & $p = 3\times10^{-4}$ \\
Atom move       & $[4\times10^{-6},\, 4\times10^{-6},\, 2\times10^{-5}]^{\dagger}$ \\
Atom move loss  & $p_{\rm loss} = 2\times10^{-6}$ \\
CZ gate         & $[5\times10^{-5},\, 6.3\times10^{-5},\, 1.3\times10^{-4}]^{\ddagger}$ \\
CZ spectator    & $[5\times10^{-5},\, 5\times10^{-5},\, 1.3\times10^{-4}]^{\dagger}$ \\
CZ loss         & $p_{\rm loss} = 1.3\times10^{-4}$ \\
Measurement     & $p_{\rm flip} = 4\times10^{-4}$ \\
\bottomrule
\end{tabular}

\vspace{2pt}
\parbox{\columnwidth}{\scriptsize\raggedright

$^{\dagger}$\,One-qubit Pauli channel $[p_X, p_Y, p_Z]$.\\
$^{\ddagger}$\,Two-qubit Pauli channel: the first value is for each single $X$ or $Y$ error on
either qubit ($p_{IX}, p_{XI}, p_{IY}, p_{YI}$), the second for each single $Z$ error
($p_{IZ}, p_{ZI}$), and the third for the correlated $ZZ$ error ($p_{ZZ}$). All other terms are zero.}
\end{table}

\subsubsection{$\rm T$ gate}

\begin{figure}[htbp]
    \centering
    \begin{subfigure}{0.46\linewidth}
        \centering
        \includegraphics[width=\linewidth]{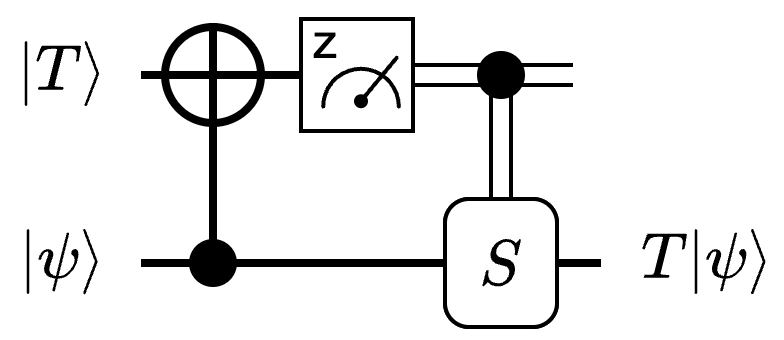}
        \caption{$\rm T$ gate teleportation procedure~\cite{Zhou_2000}. The $\rm T$ gate is teleported onto the logical patch, up to a probabilistic phase gate. No Pauli feedforward is required.}
        \label{fig:t_gate_teleport}
    \end{subfigure}
    \hfill
    \begin{subfigure}{0.5\linewidth}
        \centering
        \includegraphics[width=\linewidth]{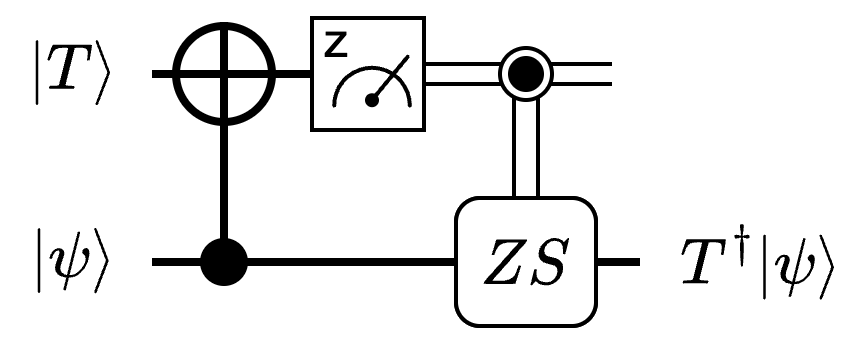}
        \caption{$\rm T^{\dagger}$ gate teleportation procedure~\cite{Zhou_2000}. The $\rm T^{\dagger}$ gate is teleported onto the logical patch, up to a probabilistic phase gate and tracked-in-software Pauli.}
        \label{fig:t_dag_gate_teleport}
    \end{subfigure}
    \caption{Space-efficient logical circuits for $\rm T$ gate teleportation using $ \ket{T}$ resource states. White dots denote classical control triggered when the outcome is 0.}
    \label{fig:t_state}

\end{figure}

\begin{figure}[htbp]
    \centering
    \begin{subfigure}{0.49\linewidth}
        \centering
        \includegraphics[width=\linewidth]{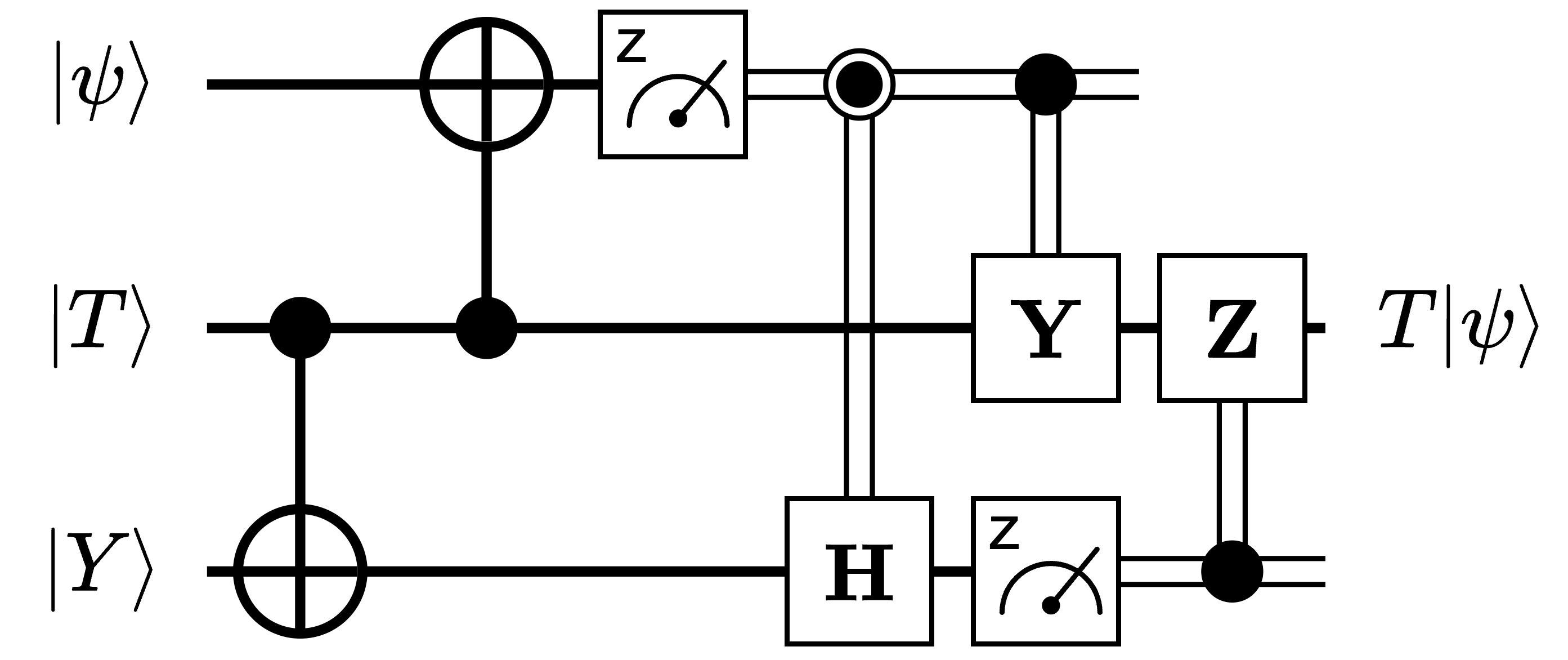}
        \caption{Auto-corrected $\rm T$ gate teleportation procedure~\cite{Litinski_2019}.}
        \label{fig:auto_t}
    \end{subfigure}
    \hfill
    \begin{subfigure}{0.49\linewidth}
        \centering
        \includegraphics[width=\linewidth]{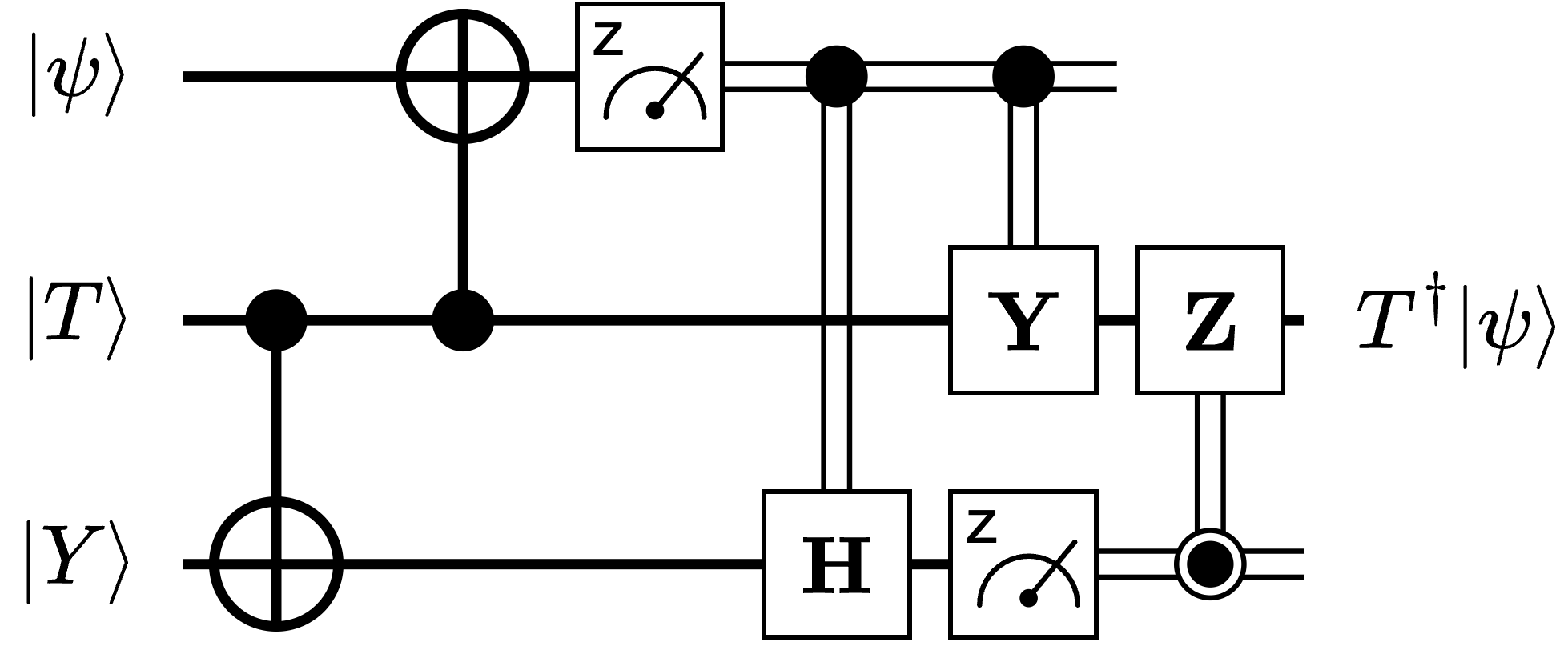}
        \caption{Auto-corrected $\rm T^{\dagger}$ gate teleportation procedure~\cite{sunami2025transversalsurfacecodegamepowered}.}
        \label{fig:auto_t_dag}
    \end{subfigure}
    \caption{Logical circuits for the auto-corrective $\rm T$ gate teleportation using $\ket{T}$ and $\ket{Y}$ resource states. In each circuit, the logical patch is teleported onto a fresh one while a $\rm T$ (or $\rm T^{\dagger}$) gate is applied. This holds up to a probabilistic $X$ or $Z$ basis measurement of an ancillary patch, and a probabilistic Pauli feedforward on the computational patch, tracked in software. White dots denote classical control triggered when the outcome is 0.}
    \label{fig:auto_t_state}
\end{figure}

The rotated surface code does not permit transversal $\rm T$ gate implementations due to the Eastin--Knill theorem~\cite{Eastin_2009}\footnote{Since all Clifford gates are implemented transversally.}. Instead, gate-teleportation schemes~\cite{zheng2026magicgateteleportationstructure} using high-fidelity $\ket{T} = {\frac{1}{\sqrt2}}( \ket0+e^{i\pi/4}\ket1)$ states enable a fault-tolerant implementation of the non-Clifford gate. The space-efficient ones (\Cref{fig:t_state}) require only two patches and a probabilistic Clifford feedforward — which forces the computational qubit to wait for measurement results to operate. Conversely, more time-efficient auto-corrective protocols (\Cref{fig:auto_t_state}) circumvent this limitation by using a $\ket{Y}$ state, albeit by increasing the number of logical patches required.\footnote{It is worth noting that other non-Clifford gates like $\rm CCZ$ also have their auto-corrective protocols~\cite{gidney2019flexiblelayoutsurfacecode}.}

While the time-efficient protocol has interesting properties, the space-efficient one was retained for this study. Indeed, the megaquop processor is limited by space rather than by time. Once enough factories run in parallel, the number of free sites bounds the adder before its error budget does (\Cref{sec:level_isa_sync}). The extra $\ket{Y}$ patch of the auto-corrective protocol would thus cost more than the reaction time it saves. The error budget of the retained gadget is derived in \Cref{par:t-gate-error}.

\subsection{Universality strategy: Magic $\ket{T}$ states}
\label{app:magic_states}

Algorithmic fault tolerance assumes high-fidelity $\ket{T}$-state inputs to attain universality of the logical computations. In this subsection, we detail the strategy for providing such high-fidelity magic resources. First, multiple attempts of medium-fidelity $\ket{T}$ states are conducted in parallel, using non-fault-tolerant Lao--Criger state injection. Magic state distillation then purifies the resulting logical patches issued from successful injection attempts. Chained together, these protocols are expected to issue low-enough infidelity $\ket{T}$ states for running a megaquop quantum processor.
 \subsubsection{$\ket{T}$ state injection} 

State injection circuits typically fall into two categories: unitary encoders~\cite{tsai2025unitaryencodersurfacecodes, claes2025lowerdepthlocalencodingcircuits} and projective (measurement-based) ones~\cite{Li_2015, LaoCriger, gidney2023cleanermagicstateshook, Jacoby_2025} — based on SE rounds and error detection. Unitary encoders may in some instances achieve lower infidelity and execution time than projective ones~\cite{tsai2025unitaryencodersurfacecodes}, but this depends on the distance, and they typically require a number of operations that grows with the code distance\footnote{Another drawback is the limitation in the encoding process, where distance expansion is restricted to $d \rightarrow 2d-1$ for non-local encoders~\cite{tsai2025unitaryencodersurfacecodes}. Also, at relevant distances of injection, \textit{i.e.} $d = 3$, unitary and projective encoders perform the same.} — whereas projective measurement ones have constant depth. For these reasons, projective measurement schemes on the rotated surface code like the Lao--Criger~\cite{LaoCriger} or Hook~\cite{gidney2023cleanermagicstateshook} injections were favored for the rest of the study.

\paragraph{Lao--Criger and Hook injections.}

For both Lao--Criger and Hook injections, qubits are initialized in a product state of $\ket{0}$ and $\ket{+}$ states. The magic state information is then carried on a subset of physical qubits using a physical $\rm T$ gate, before~\cite{LaoCriger} or during~\cite{gidney2023cleanermagicstateshook} the SE rounds, which will propagate this information at the logical qubit level, while projecting the quantum state onto the logical subspace. SE rounds are repeated, post-selecting after each round on deterministic stabilizers and on time-paired syndromes, until satisfactory\footnote{Usually two SE rounds suffice.}. The two protocols differ in how they introduce the magic into the circuit. The Lao--Criger protocol applies a physical $\rm T$ gate to the corner or middle data qubit before any SE round. The Hook protocol applies it to an ancilla qubit and uses hook errors to inject the magic on two qubits. 
Neither protocol is fault-tolerant, so the output infidelity of both is proportional to the physical error rate. The Hook protocol nevertheless gives a higher fidelity on relevant instances, by a factor of about seven\footnote{For a depolarizing noise model around $p_{\mathrm{dep}}=10^{-3}$ and distance-3 surface code.}, because of a smaller prefactor~\cite{Jacoby_2025}. Retained solutions should not overly focus on performance but account for the architecture as a whole. Indeed, the Lao--Criger protocol requires the same SE circuit as the computational patches, repeated for $r_{\mathrm{inject}} = 2$ rounds, so its parallel integration inside the processing plane $\mathsf{P}$ is simpler. Moreover, as noted in \Cref{sec:magic}, the distillation infidelity output here is Clifford-limited, so the advantage of Hook injection is lost when considering the entire magic state generation process. Before going over the distillation circuit, the next paragraph aims at explaining how resource-efficient injection circuits are crafted with regard to the upcoming purification procedure. 

\paragraph{Injection strategy for space-time volume reduction.}

For injection, the goal is a $\ket{T}$ state at the full distance $d=\valD$, large enough to idle without losing the low infidelity reached by state purification~\cite{gidney2024magicstatecultivationgrowing}.
Several routes to high-distance $\ket{T}$ states exist, and they differ substantially in their expected space-time cost and resulting fidelity.
In this study, injection distance is chosen small ($d_{\mathrm{inject}}=\valDinject$), and successful attempts are grown in single-shot to $d=\valD$ before entering the distillation circuit. This keeps the expected space-time volume low, while retaining high fidelity. Indeed, discard rate increases when injection distance grows, as well as the number of qubits required, whereas infidelity stays roughly the same as it is limited by distance-1 or distance-2 errors. Patch growth protocols~\cite{gidney2023cleanermagicstateshook, Zhou_2025} are however bounded in the logical failure probability by the input distance ($d_{\mathrm{inject}}=\valDinject$ here). We expect, however, that the contribution of single-shot patch growth~\cite{Zhou_2025} from distance $d_{\mathrm{inject}}=\valDinject$ to $d=\valD$ to the overall input infidelity is minimal. Combining recent studies~\cite{Jacoby_2025, Zhou_2025} with the noise model introduced earlier (\Cref{tab:stated-noise-amplitudes}), we estimate an input infidelity $\varepsilon_T$ of order $\varepsilon_T=\valEpsT$ and an acceptance rate of \valAccInject{} (\Cref{tab:instance}) for the full injection and growth process at distance $d_{\mathrm{inject}}=\valDinject$, immediately before distillation.
A 15-to-1 distillation circuit~\cite{Bravyi_2005} then takes these in-place magic states as inputs (\Cref{fig:factory-circuit}).

\subsubsection{Magic state distillation}

For this study, a 15-to-1 distillation circuit tailored for transversal implementation~\cite{fazio2025lowoverheadmagicstatecircuits} was chosen, and later optimized for the QPU architecture. We first give the reasons for this choice, then describe the circuit, and finally estimate its output infidelity. 

\paragraph{Motivation for magic state distillation.}
While magic state distillation (MSD) space-time volume may appear less alluring than other protocols like magic state cultivation~\cite{gidney2024magicstatecultivationgrowing, claes2025cultivatingtstatessurface} or code switching~\cite{Daguerre_2025, gao2026extremelylowcostmagicstate}, it has other perks that motivated its use. First of all, correlated decoding has been numerically validated on the transversal versions of these circuits from surface-code simulations~\cite{cain2025fastcorrelateddecodingtransversal, wan2026iterativelydecodedmagicstate}. Second, the ISA logic and system-wide decoding problem is simplified, as the QEC code used to perform Clifford operations is the same as the one used in the magic state factory. As a result, its compilation on neutral-atom hardware is relatively straightforward, as the factory only relies on transversal logical operations, as opposed to physical-level instructions that may appear in cultivation procedures. Last, the commonly quoted figures for in-place surface code cultivation or $d=5$ color code cultivation underestimate its practical cost by up to three orders of magnitude~\cite{mehta2026practicalcostmagicstate}. 

Similarly, the Space-Time efficient Analog Rotation (STAR) architecture~\cite{Akahoshi_2024, toshio2024practicalquantumadvantagepartially, choi2023faulttolerantnoncliffordstate}, studied in Ref.~\cite{Ismail_2026}, appears ill-suited to our setting, due to the large $\pi/4$ rotations (i.e.\ $\rm T$ gates) inherited from the logical $\rm AND$ decomposition in the adder circuit. 

All these arguments point to the use of MSD
circuits for our fault-tolerance architecture. Assuming input $\ket{T}$ state infidelity of $\varepsilon_T=\valEpsT$ from the injection procedure, $\ket{CCZ}$ state synthillation~\cite{Jones2012LowoverheadCF, fazio2025lowoverheadmagicstatecircuits} native error suppression is not enough\footnote{Halving the input infidelity, e.g.\ with Hook injection, would bring the $\ket{CCZ}$ infidelity before consumption to $\varepsilon_{CCZ} \approx7\times10^{-6}$, still not enough for the megaquop regime.}: $\varepsilon_{CCZ}\ge 28\varepsilon_T^2\approx 3 \times 10^{-5}$.
Error suppression of the 15-to-1 distillation scheme, however, is quite strong, with cubic suppression of the input infidelity. Running the same calculation as before gives: $\varepsilon_{\rm dist}\ge 35\varepsilon_T^3\approx 3.5 \times 10^{-8}$. These infidelities are lower bounds, as they assume perfect, noiseless Clifford operations. Taking into account the finite distance of the surface code patches requires a more thorough investigation, and is detailed below. 

\paragraph{Distillation circuit construction.}

The standard 15-to-1 distillation circuit construction originates from a Bell pair $(\ket{0_{c_1}0_{qRM(c_1)}}+\ket{1_{c_1}1_{qRM(c_1)}})/\sqrt{2}$ circuit~\cite{sunami2025transversalsurfacecodegamepowered} constructed using a $[[15,1,3]]$ quantum Reed--Muller (qRM) code, encoded unitarily in $\ket{0_{qRM(c_1)}}_L$, and concatenated upon a base code $c_1$ (here, a surface code). In addition to the 15 patches, a logical qubit is initialized in $\ket{+_{c_1}}_L$ and performs logical entangling operations with the newly initialized qRM block. Applying a transversal $\rm T^{\otimes 15}$ gate to the qRM code, which implements a logical $\rm T_L$ up to conjugation~\cite{Bravyi_2005}, and measuring all 15 patches in the $X$ basis then propagates this gate to the auxiliary patch: the parities of the $X$ stabilizers are post-selected to detect faulty $\rm T$ gates, and the parity of $\bar X$ sets a Pauli $Z$ correction. Reference~\cite{fazio2025lowoverheadmagicstatecircuits} alternatively compiles this circuit into alternating layers of transversal CNOTs and $\rm T$ gates, using fewer qubits. We optimize its depth further, accounting for teleportation gadgets and conditional $\rm S$ gates, and end up with a circuit of 11 transversal CNOT layers and 3 $\rm S$-correction stages, spanning 17 SE rounds (\Cref{fig:factory-circuit}). 

\paragraph{Distillation performance under noiseless Cliffords.}
\label{par:distillation_perf}

The key metrics for a distillation circuit are its acceptance rate $P_{\rm acc}$, its output infidelity $\varepsilon_{\rm dist}$, and its emission rate $P_{\rm acc}/\sum_i t(L_i)$, i.e.\ the number of accepted output states per unit time. The latter is estimated simply by enumerating the slowest logical operation $L_i$ of each layer $i$ of the distillation circuit, including reaction time, and summing their durations $t(L_i)$, assuming no $\ket{T}$-state injection backlog.
Estimating the first two quantities is usually done assuming perfect Clifford operations. As such, errors on the injected $\ket{T}$ states dictate the output infidelity $\varepsilon_{\rm dist}$ and the acceptance rate $P_{\rm acc}$. Notably, these input errors can be modeled as $Z$ errors without loss of generality. Indeed, $Z\ket{T}= \ket{T^{\perp}}$ is orthogonal to $\ket{T}$, whereas, up to a global phase, $X\ket{T}=\tfrac{1}{\sqrt2}\left(\ket{T} + i\,\ket{T^{\perp}}\right)$ and $Y\ket{T} = \tfrac{1}{\sqrt{2}}\left(\ket{T} - i\,\ket{T^{\perp}}\right)$ retain a fidelity of $1/2$ with $\ket{T}$, that can be observed when writing them on the Bloch sphere. As such, any Pauli error channel $(p_X, p_Y, p_Z)$ acting on a $\ket{T}$ state yields an infidelity $\varepsilon_T = p_Z + \tfrac{1}{2}(p_X + p_Y)$. The coherent terms induced by these $X$ and $Y$ errors are however suppressed by post-selection and twirling. For in-place $\ket{T}$ states, the $\ket{T}$ and $\ket{T^{\perp}}$ components of a faulty state differ by a $Z$ error, which produces a nonzero syndrome at leading order (the undetected weight-3 configurations are those counted below); post-selection therefore removes their coherence, and the input acts as a stochastic $Z$ error with probability $\varepsilon_T$. For teleported $\rm T$ gates, the gadget itself twirls the noise of the $\ket{T}$ state: averaging over its uniformly random measurement outcome cancels the coherent part, so that a resource of infidelity $\varepsilon_T$ results exactly in an ideal $\rm T$ gate followed by a $Z$ error with probability $\varepsilon_T$. The analysis then reduces to counting $Z$-error configurations on the 15 $\rm T$ gates. By construction of the qRM code, each single $Z$ error flips a distinct, nonzero pattern of the four checks, so that all single and double errors are detected. The leading undetected configurations are the 35 triplets of $Z$ errors that leave the syndrome trivial and map $\ket{T}$ onto $\ket{T^{\perp}}$. At leading order, $\varepsilon_{\rm dist} \approx 35\,\varepsilon_T^3$. The acceptance rate is the probability that the syndromes of all errors cancel, $P_{\rm acc} = \tfrac{1}{16}\left[1 + 15\,(1 - 2\varepsilon_T)^8\right] \approx 1 - 15\,\varepsilon_T$, where each of the 15 nonzero parity combinations of the four checks is sensitive to exactly 8 of the 15 $\rm T$ gates.

The perfect-Clifford baseline therefore gives $\varepsilon_{\rm dist} \approx 35\,\varepsilon_T^3$   and $P_{\rm acc} \approx 1 - 15\,\varepsilon_T$. Plugging in the expected injection infidelity gives an optimistic $\varepsilon_{\rm dist} \approx 3.5 \times 10^{-8}$ and $P_{\rm acc} \approx \valPacc$. The remainder of the analysis adds the contribution of noisy Clifford operations on top of this baseline.

\begin{figure}[t]
\centering
\includegraphics[width=\columnwidth]{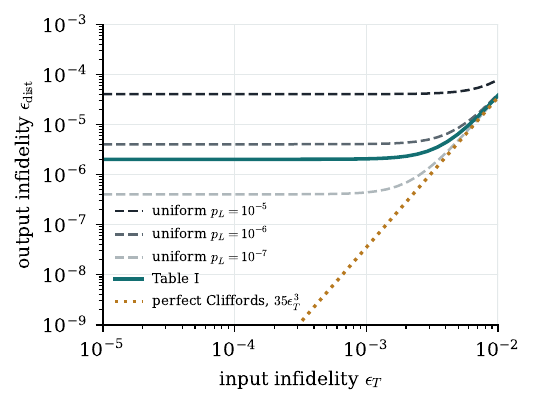}
\caption{Output infidelity of \Cref{fig:factory-circuit} distillation circuit versus input infidelity, for uniform logical depolarizing noise $p_L$ (dashed) and for \Cref{tab:failure_probabilities} noise model from Ref.~\cite{Ismail_2026} (solid). Dotted: perfect-Clifford limit $35\,\varepsilon_T^3$.}
\label{fig:clifford_floor}
\end{figure}

\paragraph{Distillation performance under noisy Cliffords.}
At the logical level, Clifford operations are not perfect: finite code distances leave each logical gadget with a residual error rate, which is not suppressed by distillation and sets a floor on the output infidelity. Circuit-level simulations of surface-code distillation circuits built from transversal CNOTs indeed reproduce the ideal $35\,\varepsilon_T^3$ scaling only down to a distance-dependent floor reached at low injection error~\cite{cain2025fastcorrelateddecodingtransversal, wan2026iterativelydecodedmagicstate}. This floor is estimated here at the logical level, using the Clifford noise model of Ref.~\cite{Ismail_2026} (\Cref{tab:failure_probabilities}). While the latter was extracted in deep Clifford circuits, we assume its composability carries over in such post-selected magic state circuits. In the adder analysis (\Cref{sec:largest_adder}), every Clifford failure counts conservatively as a failure of the circuit. In the distillation circuit, by contrast, not every such error adds to the output infidelity~\cite{fazio2025lowoverheadmagicstatecircuits}. Indeed, Clifford failures may corrupt the final state, but can also be detected by the checks, and thus, be post-selected. Similarly, undetected errors may have some overlap with the correct $\ket{T}$ state (an $X\ket{T}$ error retains $1/2$ fidelity). Therefore, the first-order contribution of each logical fault is its probability multiplied by $a(1-F)$, where $a$ is the probability that the run is accepted and $1-F$ the infidelity of the accepted output. Coherent terms from propagated Clifford faults in the circuit are suppressed by post-selection, in the same way in-place $\ket{T}$ states are. Summing over all fault locations in the same fashion as Ref.~\cite{fazio2025lowoverheadmagicstatecircuits} gives exact rational coefficients, which we verified using a full density-matrix simulation. For a uniform depolarizing noise of rate $p_L$ on every logical qubit and round, the circuit analysis yields
\begin{equation}
\varepsilon_{\rm dist} \approx \tfrac{73}{16}\,p_L + 35\,\varepsilon_T^3 ,
\end{equation}
while the gadget-specific channel of \Cref{tab:failure_probabilities} gives
\begin{equation}
\begin{split}
\varepsilon_{\rm dist} \approx{}& \tfrac74 p_{IX} + \tfrac{23}{16} p_{XI} + p_{IZ} + \tfrac{47}{16}p^{(I)}_X\\
&+2\,p^{(I)}_Z + \tfrac{5}{16}p^{(S)}_X + 35\,\varepsilon_T^3 \\
\approx{}& \valEpsDist + 35\,\varepsilon_T^3 ,
\end{split}
\end{equation}
where the Pauli components of each gadget are given in \Cref{tab:pauli_components}.
This floor coincides with that of the uniform model for $p_L\approx5\times10^{-7}$ on \Cref{fig:clifford_floor}.

\begin{table}[t]
\caption{Pauli decomposition of the logical noise of each gadget at $d=7$, extracted in Ref.~\cite[Appendix~F]{Ismail_2026}. Summing them gives \Cref{tab:failure_probabilities}.}
\label{tab:pauli_components}
\tablestyle
\begin{tabular}{@{}lll@{}}
\toprule
Gadget & Pauli components & Probabilities ($\times10^{-7}$) \\
\midrule
$\mathrm{I_L}$ & $p^{(I)}_X,\ p^{(I)}_Y,\ p^{(I)}_Z$ & $1,\ 0,\ 1$ \\
\addlinespace[3pt]
$\mathrm{S_L}$ & $p^{(S)}_X,\ p^{(S)}_Y,\ p^{(S)}_Z$ & $5,\ 0,\ 10$ \\
\addlinespace[3pt]
$\mathrm{CNOT_L}$ & $p_{IX},\ p_{XI},\ p_{IZ},\ p_{ZI},\ p_{ZZ}$ & $2,\ 7,\ 1,\ 6,\ 2$ \\
\bottomrule
\end{tabular}
\end{table}

Logical measurement errors are not part of the Clifford error model of Ref.~\cite{Ismail_2026}, which neglects boundary events. However, the logical flip probability per readout is $q_M\ll10^{-7}$: with physical flips of probability $p_m = 4\times10^{-4}$ (\Cref{tab:stated-noise-amplitudes}), a logical readout error of a $d=7$ patch requires at least four flips along a logical operator. A single flipped check readout causes a false rejection, and a single flipped teleportation readout applies the wrong $\rm S$ correction, i.e.\ a $Z$ error with probability $1/2$ that the checks detect like any input $\rm T$ error. Single readout errors therefore only lower the acceptance rate. Similarly, combining a single readout error with a injection failure does not corrupt the output too much. An input $Z$ error whose syndrome involves a single check (4 out of 15) that is not flagged due to a flip of that check's readout contributes at most $4\,\varepsilon_T q_M\ll4\times10^{-10}$. The same goes for higher order faults involving a flipped readout. Therefore, the sole impact of readout noise is a reduced acceptance rate. Noisy Clifford operations also lower the acceptance rate $P_{\rm acc}$ by a small amount, since a logical fault that flips the checks causes the run to be rejected. However, since a run suffers a Clifford fault with probability $\sim 6.0\times10^{-5}$, its impact on $P_{\rm acc}$ is negligible. Because each of these two mechanisms operates at much smaller infidelities, we keep $P_{\rm acc} \approx\valPacc$.

\paragraph{Teleported \,$\rm T$-gate error.}
\label{par:t-gate-error}
The distilled state is consumed by teleporting it onto a computational qubit (\Cref{fig:t_state}), whose state is unknown, so the relevant figure of merit is the total Pauli error probability $\mathrm{F}_{\rm T\text{-gate}} = p_X + p_Y + p_Z$ of the implemented gate. Since the teleportation gadget twirls the resource, the infidelity of the distilled state translates exactly into a $Z$ error of the same probability. With perfect Clifford operations, the gate error would therefore simply be $\mathrm{F}_{\rm T\text{-gate}} = \varepsilon_{\rm dist} \approx 35\,\varepsilon_T^3$. With noisy Clifford operations, three further contributions arise: the idling of the distilled state, the CNOT and $S$-correction gadgets of the teleportation, and the logical readout error $q_M$ of the consumed resource, which yields a wrong correction and hence a $Z$ error with probability $q_M/2$. With our values, this gives:
\begin{equation}
\begin{split}
\mathrm{F}_{\rm T\text{-gate}} \approx{}& \varepsilon_{\rm dist} + n_{\mathrm{idle}}\big(\tfrac12 p^{(I)}_X + p^{(I)}_Z\big) + p_{XI}\\
&+ p_{ZI} + p_{ZZ} + \tfrac12 p_{IX} + \tfrac12\big(p^{(S)} + p^{(I)}\big) + \tfrac12 q_M \\
\approx{}& \valFT \text{ assuming }n_{\mathrm{idle}}=\valNidle, 
\end{split}
\end{equation}
where $p^{(S)}$ and $p^{(I)}$ denote the total error probabilities of the $S$ and idle gadgets, and $n_{\mathrm{idle}}$ is the number of times the distilled state undergoes syndrome extraction while waiting to be teleported. Decoding is assumed to take $T_{\mathrm{react}}=\valTreact$, shorter than the longest idle between two SE rounds, so that the number $m_{\mathrm{RT}}$ of SE cycles that patches endure while waiting for classical processing is $m_{\mathrm{RT}}=0$ (\Cref{tab:key}). This value is a design choice (\Cref{tab:instance}), not a demonstrated latency for the correlated decoding of transversal circuits~\cite{cain2025fastcorrelateddecodingtransversal, ikari2026letcnotsoverwhelmdecoder}. The failure chance of a $\rm T_L$ gate is thus that of a gate consuming its state right after its delivery, \valFTmin, plus $\tfrac12 p^{(I)}_X + p^{(I)}_Z\approx1.5\times10^{-7}$ per SE round of the distilled state between its delivery and its consumption. In the synchronized adder with $N_f=3$ distillations at $n=22$, a distilled state waits for an average of $\valNidle$ rounds, adding around $1.4\times10^{-6}$ to the failure chance $\mathrm{F}_{\rm T\text{-gate}} $ of the $\rm T_L$ gate. The resulting failure rate is about 185 times the perfect-Clifford estimate, and the distilled state itself accounts for only about a third of it. Clifford noise thus dominates the error of the teleported $\rm T$ gate, both inside the factory and in the consumption gadget.

\newpage
\section{Instruction set architecture}
\label{app:isa}

This appendix details the ISA of \Cref{sec:isa}: the physical layer that sets the durations of its instructions (\Cref{app:physical}), the reference of the instructions (\Cref{app:instructions}), the software tool (\Cref{app:tool}), a complete example program (\Cref{app:bell}), and the rules that count atoms and reaction time (\Cref{app:costs}).

\subsection{Physical layer}
\label{app:physical}

\subsubsection{Parameters}

The physical layer uses the hardware parameters of \Cref{tab:hardware} and the parameters of the code instance of \Cref{tab:instance}.
The preset used throughout (\texttt{MegaQuopsTimeCosts}) implements these values, every entry of which is a free parameter of the model.
The durations it compiles at $d=7$ are those of \Cref{tab:isa}; this section derives them.

\subsubsection{Compiled durations}

We approximate move duration with the following ansatz
\begin{align}
T_\text{Move}(\ell_x,\ell_y,\ell_z) &= T_\text{load} + \sum_{\ell_i\neq0}\tau(\ell_i) + T_\text{store}, \\
\tau(\ell) &= \valTauCoef\sqrt{\ell},
\end{align}
with $\ell_i$ the geometric distances between the sites, in m. A move to the neighboring site of $\mathsf{P}$ (\valPitchRow{} along a row, \valPitchCross{} across rows at $d=7$) costs \valTmoveRow{} (\valTmoveCross), and a hop $\mathsf{P}\leftrightarrow\mathsf{M}$ ($\Delta_{\mathsf{P}\mathsf{M}}$ between the planes) costs \valThop. The ramp makes three quarters of the cost of a move, and the AOD hand-off ($T_\text{load}+T_\text{store}$) the rest. Atoms can stay in the tweezers between two instructions: consecutive moves of the same patches pay a single load, and the
store is charged to the next instruction that releases them. No move is performed
during the measurement that ends an SE round: a coherent move waits for the end of the readout.

The Rydberg sheet lights one row of patches at a time, its $d$ lines of data atoms included, so a
$\mathrm{CZ}$ layer on the $N_\text{s}$ rows of $\mathsf{P}$ lasts $T_{CZ,r} = N_\text{s}T_{CZ}$ (\cref{sec:primitives}),
that is \qty{1}{\micro\second} for $N_\text{s}=10$.\\

\paragraph{SE duration.} A syndrome-extraction (SE) round (Appendix~\ref{app:se}) is split into two halves, so that an $\mathrm{S_L}$ can fold the patch between them, when the ancillas are back at the centers of their plaquettes. Each half comprises two
$\mathrm{CZ}$ layers and its share of the $n_H$ $\mathrm{H}$ moments ($n_H=5$ for $d=7$). The ancillas sit in tweezers
that move in 3D for the whole round, with no load or store:
\begin{align}
T_{SE_{\text{half},1}} &= T_\text{cool} + T_\text{reset} + \tau(\Delta_{\mathsf{P}\mathsf{M}}) + 2\tau(a/\sqrt2) + 2\tau(a/2) \nonumber\\
  &\quad + 2T_{CZ,r} + 2T_H + 2\tau(a) \\
T_{SE_{\text{half},2}} &= 2\tau(a/\sqrt2) + 2\tau(a/2) + \tau(\Delta_{\mathsf{P}\mathsf{M}}) \nonumber\\
  &\quad + 2T_{CZ,r} + 3T_H + T_\text{Meas},
\end{align}
where $T_\text{cool}=\valTcool$ and $T_\text{reset}=\valTreset$ are the cooling and the reset of the ancillas in $\mathsf{M}$, and $2\tau(a)$ the two moves of the mid-SWAP. Cooling, reset and readout are never performed at the same time as an instruction in $\mathsf{P}$. After the measurement that ends a round, the refill of the ancillas is computed from the images in $T_\text{proc}=\valTproc$, after which the ancillas in $\mathsf{M}$ are rearranged and atoms are brought from the reservoir plane to $\mathsf{M}$ to fill the gaps, $\Delta_{\mathsf{P}\mathsf{M}}$ away:
\begin{equation}
T_\text{refill} = T_\text{proc} + \tau(a) + \tau(\Delta_{\mathsf{P}\mathsf{M}}) = \valTrefill.
\end{equation}
The refill overlaps the instructions performed meanwhile in $\mathsf{P}$ (moves, $\mathrm{CNOT_L}$, $\mathrm{H_L}$, conditioned instructions $T_\text{react}$ after their measurement) and the cooling of the ancillas at the beginning of the next \texttt{SE\_half\_first}. The reset then waits only for what is left of the refill.

In \texttt{SE\_half\_first}, the ancillas, cooled and reset in $\mathsf{M}$, are brought to $\mathsf{P}$ and land at the center of their plaquettes, where they receive one $\mathrm{H}$ moment at $d=7$.
They are held by regular AODs, the ancillas forming rectangular grids, so that every trap of a regular AOD pair holds an ancilla.
$X$ ancillas have both plaquette indices even or both odd, and $Z$ ancillas one even and one odd.
This takes 8 grids for the $10\times10$ patches (4 sublattices of 1200 ancillas, each split in 2 grids of $600$ traps to be below our cap of $10^3$ traps per AOD pair), each moved in 3D by 2 AOD pairs: these \valAODanc{} pairs are only used to hold the ancillas during their interplane movements, and their movement inside the $\mathsf{P}$ plane, and no other atoms. They are then moved by $a/\sqrt2$ to be $b$ away from their first data atom and undergo their first $\mathrm{CZ}$. They then all move by $a$, in two moves of $a/2$ with an $\mathrm{H}$ moment between them, undergo a second $\mathrm{CZ}$, and return to the centers of their plaquettes ($a/\sqrt2$), where an $\mathrm{S_L}$, if any, can fold the patch. The mid-SWAP adds two moves of $a$.

In \texttt{SE\_half\_second}, they move by $a/\sqrt2$ to their third data atom and undergo their third $\mathrm{CZ}$, then by $a$, again in two moves of $a/2$ such that $2$ $\mathrm{H}$ moments can be performed. After these 2 moves, the ancillas undergo the last $\mathrm{CZ}$ and move back to the centers of their plaquettes, a distance $a/\sqrt2$. They receive an $\mathrm{H}$ moment and are brought back to $\mathsf{M}$. At $d=7$ this gives $T_{SE_{\text{half},1}}=\valTseBegin$ and $T_{SE_{\text{half},2}}=\valTseEnd$, so that a full round lasts \qty{1.743}{\milli\second}, rounded to $\tau_\bullet=\valTse$ in the programs of the paper.
Of these, \qty{1.36}{\milli\second} are moves (\qty{0.45}{\milli\second} between the planes, \qty{0.22}{\milli\second} for the mid-SWAP), \qty{0.32}{\milli\second} the ancilla cooling and reset, \qty{0.05}{\milli\second} the ancilla measurement, and \qty{9}{\micro\second} the 4 $\mathrm{CZ}$ layers and 5 $\mathrm{H}$ moments.\\

\paragraph{S duration.} The fold-transversal gates cost their AOD moves plus their gate layers. Each move
of an $\mathrm{S_L}$ is charged its worst distance, a line going from one side of the diagonal to the other, with a load and a store:
\begin{multline}
T_{S,\text{mid-}SE} = 2\,n_\text{fold}(d)\,T_\text{Move}(\sqrt2(d-1)a) \\
+ T_{CZ,r} + 2T_S,
\end{multline}
with $n_\text{fold}(7)=4$, $n_\text{fold}(9)=6$ and $n_\text{fold}(d)=d-1$ otherwise, i.e.\ \valTsl{} at $d=7$ (\qty{3.43}{\milli\second} with the exact lengths of
the moves). The patch is not dilated: at $a=\valA$ the fold is done at the spacing of the SE round. The fold at $d=7$ (in Fig.~\ref{fig:s_fold}) is done such that the tilted AOD sticks out of the patch by 2 spacings at most, so that it sweeps no neighboring patch on its row or column. Patches performing $\mathrm{S_L}$ together are spread over up to \valAODtilt{} tilted AOD pairs, each carrying patches whose pairs it can fold without sweeping another patch; a set that does not fit is folded in successive groups.

\begin{figure}
  \centering
  \includegraphics[width=\linewidth]{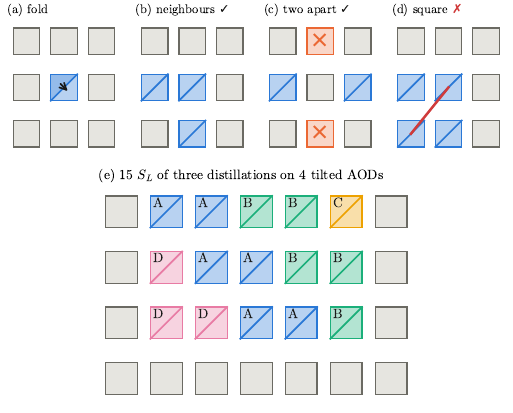}
  \caption{Parallel $\mathrm{S_L}$ with tilted AODs, at the site pitch of $\mathsf{P}$. (a) Fold of one patch along its diagonal. (b) Neighbors on a line, a column or an anti-diagonal fold on one AOD without sweeping any other patch. (c) Two patches two sites apart sweep the two patches beside the site in between ($\times$), which are moved away and back. (d) One AOD never folds a square: its corners on the diagonal cannot share an AOD (red). (e) The 15 $\mathrm{S_L}$ of three distillations (lines 0--2), split among 4 of the \valAODtilt{} tilted AOD pairs (A--D) so that no AOD's traps pass near the atoms another one folds.}
  \label{fig:s_parallel}
\end{figure}

\begin{figure*}
  \centering
  \includegraphics[width=\textwidth]{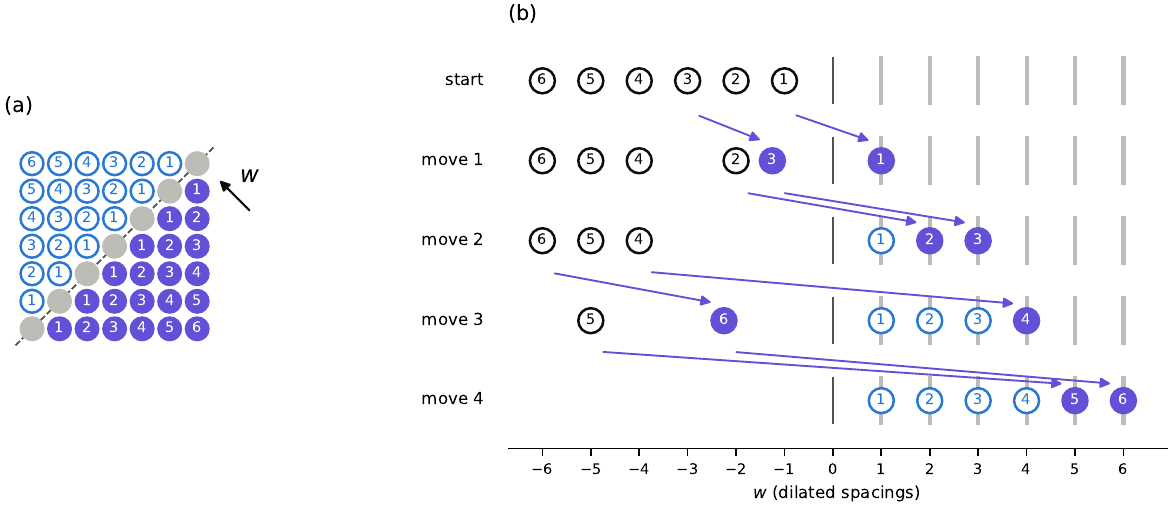}
  \caption{Fold of $\mathrm{S_L}$ at $d=7$: the 4 moves charged for it (and 4 more to unfold). (a) The lines
  $k=1\ldots6$ below the diagonal (dashed; gray: the atoms on it) are filled, their mirror images open: the line $k$
  goes onto its mirror image, along $w$, perpendicular to the diagonal. (b) Position along $w$, in spacings, of
  the 6 lines at the start and after each move of the tilted AOD. Filled: the 2 lines it moves (arrows), both towards
  $+w$: lines 1 and 3 (move 1), 2 and 3 (move 2), 4 and 6 (move 3), 5 and 6 (move 4); the inner one goes to its target,
  the outer one is parked a quarter of a spacing off the lattice (3 at $w=-1.25$, 6 at $w=-2.25$) until a later move.
  Open black: the lines waiting or parked; open blue: the lines arrived next to their mirror atoms. Gray ticks: the
  mirror lines, which stay; dark tick: the diagonal.}
  \label{fig:s_fold}
\end{figure*}

\paragraph{Parallel S.} A tilted AOD, short for a pair of crossed AODs tilted by $45^\circ$, has a trap at every crossing of its tones. When it folds several patches, the tones of one patch cross those of the others, and these traps may pass over the atoms of other patches. We simulate the moves of the fold at the pitch of $\mathsf{P}$ to find which pairs of patches can share a tilted AOD and which sites their traps sweep (Fig.~\ref{fig:s_parallel}a--d).
Neighbors on a line, on a column or on an anti-diagonal sweep no other patch.
Two patches two sites apart on a line sweep the two patches beside the site between them, which are moved away before the fold and back after it.
The two corners of a square on its diagonal cannot share an AOD, because their tones would cross.
This holds for diagonal neighbors and for patches $k$ columns and $k$ lines apart, up to the simulated $k=4$, so that one AOD never folds a square (Fig.~\ref{fig:s_parallel}d). The patches folding together are split among the \valAODtilt{} tilted AOD pairs, which move in step, so that no trap of an AOD passes within $2\,\mu$m of an atom that another AOD folds or parks, and sweeping as few other patches as possible. The 15 $\mathrm{S_L}$ of three distillations thus fold at once, without sweeping any other patch (Fig.~\ref{fig:s_parallel}e), and so do the up to 25 and 30 $\mathrm{S_L}$ of five and six distillations, of which five lie on one diagonal and take the \valAODtilt{} tilted AOD pairs; a set that would not fit these constraints would be split into groups of parallel S gates to be performed successively.

\paragraph{H duration.} The reorganization after an $\mathrm{H_L}$ uses AODs and two reflections (\ref{app:hadamard}), in \valHmoves{} moves at $d=7$.
Each move is charged a load, a store and the distance across the patch, $(d-1)a$ for the horizontal reflection and $\sqrt2(d-1)a$ for the diagonal one, which gives $T_{H,\text{reorder}} = \valThRot$. This ignores the shifts of the moving traps along the lines while they cross static ones; with them, the rotation takes \qty{4.42}{\milli\second}. For other distances, the two reflections are charged
$\lceil\log_2 d\rceil+\lceil\log_2(2d-1)\rceil+2$ moves.

\subsubsection{Magic states}

\emph{Injection $+$ growth} prepares a noisy $\ket{T}$ at distance
$d_{\mathrm{inject}}$ on an available site in two SE rounds, after which the injection is checked
(rejection rate $p_\text{rej}=8\%$ at $d_{\mathrm{inject}}=3$, $15\%$ at 5): a failed injection is
repeated on the site, a successful one is grown to distance $d$ in
1 SE round, $3\tau_\bullet=\valTgrow$ in all without failure. In a distillation, the probability that
too few injections have succeeded is evaluated before each $\mathrm{CNOT_L}$ layer: it is small at every
layer but one, which waits two more SE rounds with probability $0.51\%$ (\Cref{fig:factory}).\\

\emph{Distillation} takes the cost of a 15-to-1 factory from its own compiled ISA program. A \texttt{DISTILL\_T} instruction asking for $n$ patches runs $n/k$ distillations in parallel, with $k$ the number of patches left at the end of the factory program. Each distillation lasts as long as the factory program and needs its own copy of the entangling sites that the program uses. \texttt{INJECT\_T}, \texttt{GROW\_T} and
\texttt{DISTILL\_T} are the ISA's interface to these models.\\

\emph{Distillation inside the program.} A distillation can also be written in the
program that consumes its output, instead of being priced by \texttt{DISTILL\_T}.
Its noisy $\ket{T}$ states are injected by \texttt{INJECT\_T} with the
\texttt{factory} flag: the injection is performed by the next two SE rounds the
state undergoes, the growth by the following ones, as for any injected state, and
\texttt{n\_attempts} sites can hold parallel attempts. States injected together
on a line are interchangeable: any successes become the data patches of the
distillation and the others its first consumed states, by relabeling. The
$\mathrm{CNOT_L}$ layers, the conditional $\mathrm{S_L}$ corrections and the $X$
readout of the checks are ordinary instructions, scheduled with those of the
algorithm; the program's SE rounds serve both. While it belongs to the factory, a patch carries no $\ket{T}$ infidelity, and its round errors are accumulated apart (\texttt{factory\_error\_per\_patch}), not in the logical error of the program. The checks detect these errors, except for the undetected part, which the output carries. \texttt{DELIVER} ends this bookkeeping when the checks are measured. The output then becomes a patch of the algorithm, with the infidelity of a distilled state, $35\,p_{\ket{T}}^3$ plus the undetected Clifford faults ($p_\text{out}=\valEpsDist$ with the MegaQuops parameters), and its later errors count in the error of the program. The 15-to-1 factory of the paper
(\texttt{fazio\_distillation\_rastering\_grouped}) is written this way, and the
synchronized adder (\texttt{band\_ripple\_add\_parallel}) runs its batches in the
same program as the adder, the adder waiting for each delivery.

\subsection{Instruction reference}
\label{app:instructions}

Notation: $P$ is a list of patches, $\Sigma$ a list of sites of the same
length, $c$ an optional condition on classical registers. All instructions act
elementwise and in parallel over their lists.

\paragraph{\texttt{PREPARE}$(P,\ket{\psi},\Sigma)$.}
Creates the patches of $P$, initialized in the surface code's native states
$\ket{0},\ket{1},\ket{+},\ket{-}$, at the sites $\Sigma$.
\emph{Preconditions:} names in $P$ must be fresh; the sites of $\Sigma$ are in the processing plane.
\emph{Cost:} one physical $\mathrm{H}$ layer for $\ket{\pm}$, nothing otherwise; the next
syndrome-extraction round, a separate instruction, completes the preparation. ($\ket{1}$ and $\ket{-}$ are respectively $\ket{0}$ and $\ket{+}$ followed by a
Pauli tracked in software, hence free.) A variant with \texttt{has\_cost=False}
declares a patch that already exists, at any site, at no cost --- useful for
analyzing a subroutine in isolation.

\paragraph{\texttt{GROW\_T}$(P,\Sigma)$, \texttt{DISTILL\_T}$(P,\Sigma,\text{program})$.}
Create $\ket{T}$ patches by injection-and-growth or by 15-to-1 distillation
(Appendix~\ref{app:physical}), priced by a model instead of the program's own
rounds (for those, see \texttt{INJECT\_T} below). \texttt{GROW\_T} charges the
whole injection and growth at once. \texttt{DISTILL\_T} is charged the
duration of the factory program.

\paragraph{\texttt{INJECT\_T}$(P,\Sigma,n_\text{attempts},p,\text{factory})$, \texttt{DELIVER}$(P)$.}
\texttt{INJECT\_T} places the states of $P$ on free sites $\Sigma$ of the processing plane, each on
$n$ sites (the state and $n-1$ parallel attempts, discarded after the injection
rounds). \emph{Preconditions:} the sites are free and in the processing plane; until it is
grown, a state can only be moved and undergo SE rounds. \emph{Cost:} none of its
own, the injection and growth being performed by the next SE rounds; the grown
state carries the infidelity $p$ (by default that of injection and growth), or,
with \texttt{factory}, none until it is delivered. \texttt{DELIVER} hands the
factory patches of $P$ (outputs of distillations run in the program) to the
algorithm: from then on their errors count in the program's, starting with the
infidelity of a distilled state. \emph{Cost:} free; it is issued when the checks
are measured.

\paragraph{\texttt{MOVE}$(P,\Sigma,c)$.}
Transports patches to new sites. \emph{Preconditions:} patches exist; target
sites exist; along each axis, all the patches move in the same direction and keep
their order (they are carried by the same AOD pair); at most one patch per site in the
measurement plane, three in the processing plane. \emph{Cost:} the transport formula along the
three axes; plus any classical stall if conditioned. \texttt{MOVE} is the instruction
that both \emph{stacks} patches onto a shared site before a $\mathrm{CNOT_L}$ and
\emph{unstacks} them afterwards.

\paragraph{\texttt{RELABEL}$(P_1,P_2,\Sigma_1,\Sigma_2,c)$.}
Exchanges the identities of two lists of patches, i.e.\ a logical SWAP performed
by renaming rather than by moving atoms. \emph{Preconditions:} no patch owes an
extraction round or is mid-round or is disordered. \emph{Cost:} free.

\paragraph{\texttt{CX\_L}$(P_\text{ctrl},P_\text{targ},\Sigma,c)$.}
Transversal $\mathrm{CNOT_L}$ on each (control, target) pair.
\emph{Preconditions:} control \emph{and} target are both at the same site
$\sigma_i\in\Sigma$, in the processing plane; no operand is mid-round, disordered, or
owing an extraction round. \emph{Postcondition:} every operand now owes an
extraction round. \emph{Cost:} $T_{CZ,r}+2T_H$.

\paragraph{\texttt{SE\_half\_first}$(P,\Sigma,c)$, \texttt{SE\_half\_second}$(P,\Sigma,c)$.}
The two halves of a syndrome-extraction round. \emph{Preconditions:} patches are
at $\Sigma$, in the processing plane, each alone on its site; \texttt{SE\_half\_first} requires that no patch is already
mid-round; \texttt{SE\_half\_second} requires that every patch is mid-round.
\emph{Postconditions:} \texttt{SE\_half\_first} marks the patches mid-round and owing
completion; \texttt{SE\_half\_second} clears both flags. Between the two, only
\texttt{S\_mid\_SE} and \texttt{SE\_half\_second} are legal on those patches. A variant,
\texttt{SE\_half\_second\_MEASUREMENT}, also measures the data atoms of some of the patches
with the ancillas, at the cost of \texttt{SE\_half\_second}: the data atoms are loaded in
their inter-plane AODs while the ancillas move back by $a/\sqrt{2}$ and undergo
their last $H$, go to the measurement plane with the ancillas, are measured with
them, then deleted.

\paragraph{\texttt{S\_mid\_SE}$(P,\Sigma,c)$.}
Fold-transversal $\mathrm{S_L}$, executed inside an open round.
\emph{Preconditions:} the sites of $\Sigma$ are in the processing plane; every patch is mid-round and alone on its
site; no patch is disordered; no other patch lies in the region swept by the
tilted AODs folding $P$ together, and $P$ fits on the \valAODtilt{} tilted AOD pairs. \emph{Cost:} $T_{S,\text{mid-}SE}$. \texttt{s\_se} wraps it in
a syndrome-extraction round, moving the swept patches away before the round and back
after it, or, with \texttt{sequential=True}, folding the patches one after the other
within the round, which sweeps nothing. It is the idiom used for classically conditioned $\mathrm{S_L}$
corrections after $\mathrm{T}$ teleportation: the round is unconditional, only the $\mathrm{S_L}$
layer is conditioned, so the schedule is outcome-independent.

\paragraph{\texttt{H\_L}$(P,\Sigma,\text{reorganize},c)$.}
Fold-transversal logical Hadamard. \emph{Preconditions:} patches at $\Sigma$;
none disordered, mid-round, or owing an extraction round; if \texttt{reorganize}
is set, a single patch, in the processing plane. \emph{Cost:} $T_H$, plus $T_{H,\text{reorder}}$ if
\texttt{reorganize} is set. \emph{Postcondition:} the patches owe an extraction
round; if not reorganized, the patches are marked disordered and may only be measured.

\paragraph{\texttt{X\_L}$(P,\Sigma,c)$, \texttt{Z\_L}$(P,\Sigma,c)$.}
Logical Paulis, tracked in the Pauli frame. \emph{Cost:} free, except for a
classical stall if conditioned.

\paragraph{\texttt{MEASUREMENT}$(P,\Sigma,B,c)$.}
Destructive logical readout, writing outcome $i$ into classical bit $B_i$ (or
discarding it if $B_i$ is \texttt{None}). \emph{Preconditions:} the sites of $\Sigma$ are in the
measurement plane and the patches are \emph{already} at those sites (a \texttt{MOVE} must
precede); no patch mid-round or owing an extraction round; the bits of $B$ exist
in the classical register. \emph{Postcondition:} the patches cease to exist and
the written registers start their reaction-time clock. \emph{Cost:}
$T_\text{Meas}$.

\subsection{The software tool}
\label{app:tool}

\paragraph{Input.} A program is built imperatively in Python: declare the zones
(here the planes $\mathsf{P}$ and $\mathsf{M}$) and the classical register, then issue instructions on lists of patches and
sites. Device parameters come as a single \texttt{TimeCosts} object.
A symbolic object returns the cost of a program as an algebraic expression in the primitives ($T_{SE_{\text{half},1}}$, $T_{\mathrm{CNOT_L}}$, $T_\text{Move}$, \dots).
A preset for a concrete machine expands each primitive into atom operations (Appendix~\ref{app:physical}). A built program can be replayed against a
different device, or truncated after any instruction, without being rewritten.
Subroutine generators (15-to-1 distillation, ripple-carry adders) are provided as
parameterized functions returning programs.

\paragraph{Output.} Three families of results:

\begin{itemize}\itemsep2pt
  \item \textbf{Space cost}, resolved per instruction rather than as a single
  peak: live data patches contribute $d^2$ atoms each, patches undergoing
  extraction contribute $d^2-1$ ancilla atoms each, and magic-state
  instructions contribute the internal footprint of the factories they
  imply. The result is a dynamical profile of the atom budget over the program,
  whose maximum is the machine's space requirement
  (Appendix~\ref{app:space}).
  \item \textbf{Time cost}: the total duration, the per-instruction and per-kind
  breakdown, and the stalls incurred waiting on classical feedback. Symbolic mode
  makes the sensitivity to any single hardware parameter immediate.
  \item \textbf{Logical error}: the failure probability of the program, instruction by instruction and per patch, counted as in \Cref{sec:isa_error}.
\end{itemize}

\paragraph{Limits.} The tool schedules instructions and counts their costs; it does not decode or simulate noise.
Apart from the moves and ancilla refills that overlap other instructions, every instruction is a synchronization barrier, so that the reported duration is an upper bound on that of a fully pipelined schedule.
The tool checks the rules of \Cref{sec:isa} on the positions of the patches, but not that the declared number of sites fits the physical width of the planes.
The correctness of the underlying logical circuit remains the responsibility of the user, who can check it independently with the \texttt{cirq} export.

\subsection{The Bell-pair program}
\label{app:bell}

\subsubsection{Program}

The complete ISA program that prepares two surface-code patches in a Bell state and reads them out, written with the tool of \Cref{app:tool}, is

{\footnotesize
\begin{verbatim}
q0, q1 = PatchName("q", 0), PatchName("q", 1)
P0, P1 = PatchSite("P", 0, 0), PatchSite("P", 0, 1)

prog.prepare([q0, q1], ["+", "0"], [P0, P1])  # |+>|0>
prog.se([q0, q1], [P0, P1])    # completes the preparation
prog.move([q1], [P0])          # stack q1 onto q0
prog.cx_l([q0], [q1], [P0])    # transversal CNOT_L
prog.move([q1], [P1])          # unstack
prog.se_half_first([q0, q1], [P0, P1])
prog.se_half_second_measure(  # the round owed by
    [q0, q1], [P0, P1], [q0, q1],  # the CX, measured
    [PatchName("creg", 0), PatchName("creg", 1)])
\end{verbatim}
}

Its zones \texttt{P}, declared as processing, and \texttt{M} are the planes $\mathsf{P}$ and $\mathsf{M}$.
It follows the rules of \Cref{sec:isa}:
\begin{itemize}
    \item \texttt{PREPARE} must sit in $\mathsf{P}$ because it is completed by an
extraction round, which must take place before the $\mathrm{CNOT_L}$;
    \item \texttt{CX\_L} is legal only because both patches were first
brought to site $\mathsf{P}_{0,0}$;
    \item the unstacking \texttt{MOVE} is required because the
SE round that follows needs one data patch per site. Only one SE round is needed after the $\mathrm{CNOT_L}$ according to Ref.~\cite{Ismail_2026};
    \item the readout ends that round (\texttt{SE\_half\_second\_\allowbreak MEASUREMENT}): the data atoms go to $\mathsf{M}$ with the ancillas and are measured with them.
\end{itemize}

\subsubsection{Cost}

Table~\ref{tab:bell} lists the per-instruction costs at $d=7$.

\begin{table}[htbp]
\caption{Bell-pair preparation and readout (SE round of \valTse, $T_\text{react}=\valTreact$: no instruction is conditioned, so the
reaction time costs nothing). The numeric costs follow the tweezers. $T_{\text{Move},\mathsf{P}}(1)$ is the move of a patch to the next site of $\mathsf{P}$ (the tool calls it \texttt{Move,intraZ}). The first move starts after the measurement of the preparation round (load and ramp, \qty{0.37}{\milli\second}), and the unstacking move keeps $q_1$ loaded, without a new load. The second \texttt{SE\_half\_first} includes the store of $q_1$ and waits \qty{0.29}{\milli\second} for the refill of the ancillas (\valTrefill{} after the previous measurement, partly hidden by the moves and by the \valTcool{} of cooling). The readout ends the second extraction round: the data atoms are loaded on the inter-plane AOD pairs during the last $a/\sqrt{2}$ move and $H$ of the ancillas, go to $\mathsf{M}$ with them, are imaged with them and deleted, so that it lasts as long as \texttt{SE\_half\_second}. A (longer) alternative would have been to first measure the ancillas, then move $q_0$ and $q_1$ to the measurement zone (sites $M_0$ and $M_1$) to finally measure them.}
\label{tab:bell}
\tablestyle
\newcommand{\isacell}[1]{\begin{tabular}[t]{@{}l@{}}#1\end{tabular}}
\begin{tabular}{@{}rllr@{}}
\toprule
\# & Instruction & Symbolic cost & $d=7$ \\
\midrule
0 & \isacell{\texttt{PREPARE}\\ $q_0\!=\!\ket{+}$ @ $\mathsf{P}_{0,0}$,\\ $q_1\!=\!\ket{0}$ @ $\mathsf{P}_{0,1}$} & $T_H$ & \qty{0.001}{\milli\second} \\
1 & \isacell{\texttt{SE\_half\_first}\\ $\{q_0,q_1\}$}                                                      & $T_{SE_{\text{half},1}}$           & \qty{1.123}{\milli\second} \\
2 & \isacell{\texttt{SE\_half\_second}\\ $\{q_0,q_1\}$}                                                        & $T_{SE_{\text{half},2}}$           & \qty{0.624}{\milli\second} \\
3 & \isacell{\texttt{MOVE} \emph{(stack)}\\ $q_1 \rightarrow \mathsf{P}_{0,0}$}                  & $T_{\text{Move},\mathsf{P}}(1)$   & \qty{0.375}{\milli\second} \\
4 & \isacell{\texttt{CX\_L}\\ $q_0 \rightarrow q_1$ @ $\mathsf{P}_{0,0}$}                                      & $T_{\mathrm{CNOT_L}}$                  & \qty{0.0021}{\milli\second} \\
5 & \isacell{\texttt{MOVE} \emph{(unstack)}\\ $q_1 \rightarrow \mathsf{P}_{0,1}$}                & $T_{\text{Move},\mathsf{P}}(1)$   & \qty{0.325}{\milli\second} \\
6 & \isacell{\texttt{SE\_half\_first}\\ $\{q_0,q_1\}$}                                                      & $T_{SE_{\text{half},1}}$           & \qty{1.459}{\milli\second} \\
7 & \isacell{\texttt{SE\_half\_}\\ \texttt{second\_}\\ \texttt{MEASUREMENT}\\ $\{q_0,q_1\}\rightarrow$\\ $\mathrm{creg}_{0},\mathrm{creg}_{1}$}   & $T_{SE_{\text{half},2}}$           & \qty{0.624}{\milli\second} \\
\midrule
  & \textbf{Total} & & \textbf{\qty{4.53}{\milli\second}} \\
\bottomrule
\end{tabular}
\end{table}

Grouping them:

\begin{center}
\tablestyle
\newcommand{\isacell}[1]{\begin{tabular}[t]{@{}l@{}}#1\end{tabular}}
\begin{tabular}{@{}lrr@{}}
\toprule
Contribution & Duration & Share \\
\midrule
\isacell{Preparation, syndrome extraction\\ and readout (2 rounds: one\\ completing \texttt{PREPARE}, one after\\ the $\mathrm{CNOT_L}$, ended by the readout)} & \qty{3.83}{\milli\second} & $85\%$ \\
Transport (2 moves) & \qty{0.70}{\milli\second} & $15\%$ \\
Transversal $\mathrm{CNOT_L}$ & \qty{0.0021}{\milli\second} & $0.05\%$ \\
\midrule
\textbf{Total} & \textbf{\qty{4.53}{\milli\second}} & \\
\bottomrule
\end{tabular}
\end{center}

Two observations hold for every program we have compiled.
First, logical gates take little time.
The $\mathrm{CNOT_L}$ that creates the Bell pair lasts \qty{0.0021}{\milli\second}, more than three orders of magnitude less than the rest of the program.
Second, the dominant terms are all set by atom transport: an extraction round
is \valTse, of which \qty{1.36}{\milli\second} are move ramps, against
\valTmeas{} of ancilla measurement. Faster moves would therefore speed up a Clifford circuit the most.
The symbolic mode returns the total as
$2T_{SE_{\text{half},1}}+2T_{SE_{\text{half},2}}+2T_{\text{Move},\mathsf{P}}(1)+T_H+T_{\mathrm{CNOT_L}}$, from which such sensitivities can be read without re-running the program.
In symbolic mode, each primitive includes its own loads and stores, and no overlap with the measurements is assumed.

\subsubsection{Space}

At $d=7$ a patch is $49$ data atoms and its extraction ancilla is $48$. Both patches are live for the whole program, so the data cost is flat at $98$ atoms. The ancilla cost is $96$ atoms during the extraction half-rounds (\texttt{SE\_half\_first}, \texttt{SE\_half\_second}, \texttt{SE\_half\_second\_MEASUREMENT}), and zero otherwise. The peak is $194$ atoms. In larger programs,
the machine size can be set by peaks of ancilla demand rather than by the number of
algorithmic qubits, for example when extraction rounds coincide with the internal
footprint of a magic-state factory.

\subsection{Cost accounting}
\label{app:costs}

This section gives the rules by which the ISA counts the atoms of a program (\Cref{app:space}) and the time it waits on classical feedback (\Cref{app:reaction}).
The durations of the instructions are derived in \Cref{app:physical}, and the logical error is counted in \Cref{sec:isa_error}.

\subsubsection{Atom budget}
\label{app:space}

The atom budget is evaluated instruction by instruction, and reported as a pair
(data, ancilla) alongside the cumulative time, so that the output is a space
profile over the program rather than a single number:

\begin{itemize}\itemsep2pt
  \item every live patch contributes $d^2$ data atoms;
  \item every patch in an extraction half-round contributes $d^2-1$ ancilla atoms, including the round that completes a \texttt{PREPARE} and the rounds of the other patches of $\mathsf{P}$ during a \texttt{GROW\_T} or a \texttt{DISTILL\_T};
  \item \texttt{GROW\_T} contributes $d^2$ data atoms per patch it creates, and
  $d^2-1$ ancillas per site of $\mathsf{P}$ it uses (injection at $d_{\mathrm{inject}}$ and
  growth both involve SE rounds, counted at distance $d$);
  \item \texttt{DISTILL\_T} contributes the internal footprint of the factory: the
  largest numbers of data and of ancilla atoms over the space profile of the
  factory program, times the number of distillations run in parallel;
  \item a distillation run inside the program (\texttt{INJECT\_T} with
  \texttt{factory}, \texttt{DELIVER}) has no footprint of its own: its patches are
  live patches of the program, counted as the others, and its sites are sites
  of $\mathsf{P}$.
\end{itemize}

The maximum over the profile is the machine's space requirement.

\subsubsection{Classical feedback and reaction time}
\label{app:reaction}

The duration of a program includes the reaction time, the delay between a logical measurement and the
moment the machine can act on its decoded outcome. This is especially important for the distillation and the adder circuit, which both involve classical feedback, as well as for dimensioning the time required to perform decoding for future applications.

Each classical register records which patch's outcome it holds and how much time
has elapsed since that measurement. Every instruction advances all such clocks
by its own duration. When an instruction is issued under a condition, the
program is charged $T_\text{stall}$, the time still owed on the slowest register the condition depends on:
\begin{equation}
T_\text{stall} = \max_{r \in \text{cond}}\ \max\bigl(0,\ T_\text{react} - t_r\bigr),
\end{equation}
with $t_r$ the time elapsed since the measurement of register $r$.

After the synchronization, all registers are considered settled, so a feed-forward block
of several conditioned instructions pays the stall once. A compiler therefore gains by scheduling useful work, typically an extraction round or a move that was needed anyway, between a measurement and the correction that depends on it, rather than issuing the correction immediately.

In a magic-state factory, and in an algorithm consuming $\ket{T}$ states by
teleportation, the most frequent classical feedback follows one pattern: a batch of
$\ket{T}$ patches is measured out, and the teleported $\mathrm{T}$ gates are repaired by
an $\mathrm{S_L}$ layer conditioned on those outcomes. Each repair is expressed as \texttt{s\_se}, i.e.\ an unconditional extraction round with a \emph{conditioned} \texttt{S\_mid\_SE} inside it. The positions of the patches and the schedule thus do not depend on the measurement result, and only the gate does.
Other conditioned instructions, such as the $\mathrm{CZ_L}$ fix-up of the measurement-based uncomputation of the logical AND in each block of the adder~\cite{Gidney2019}, follow the general rule above.
The opening half-round then hides the reaction time: at $T_\text{react}=\valTreact$,
the \valTseBegin{} of \texttt{SE\_half\_first} cover it entirely, and a correction scheduled
this way never waits. The ISA makes it possible to study how fast this margin disappears
as $T_\text{react}$ grows. Since the factory's duration is what prices
every \texttt{DISTILL\_T} instruction, the reaction time paid inside the factories
propagates to the algorithm without appearing as a stall in its own trace.

\section{Largest adder at four levels of detail\label{app:levels}}

\begin{figure*}
  \centering
  \includegraphics[width=\textwidth]{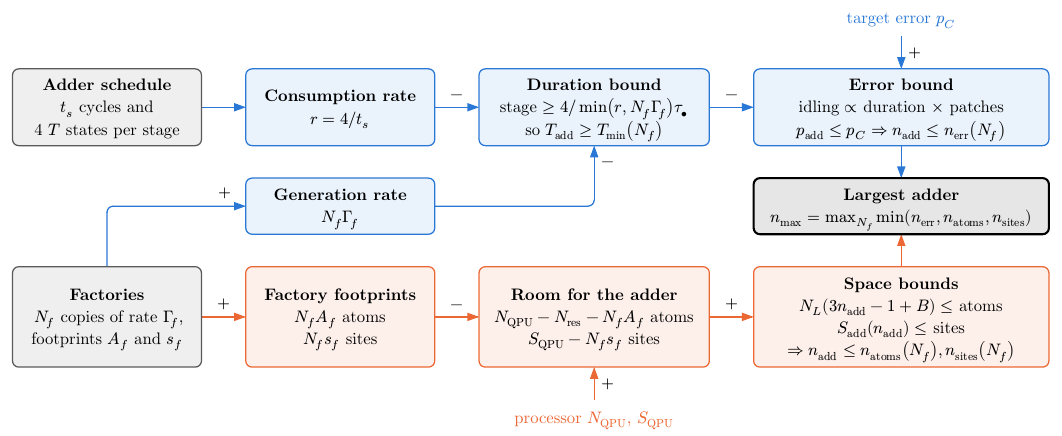}
      \caption{\Cref{fig:methodology-simple} with the relation behind each step. The consumption rate $r$ and the generation rate $N_f\Gamma_f$ are now separate inputs of the duration bound, and the target error $p_C$ and the processor budgets $N_\mathrm{QPU}$, $S_\mathrm{QPU}$ enter where they set the bounds. Symbols as in \Cref{tab:application,tab:key}.}
  \label{fig:methodology}
\end{figure*}

This appendix details the four levels of \Cref{sec:arithmetic} (\Cref{fig:four_levels}), each refining the previous one; \Cref{sec:results} gives their results. The method that bounds the width of the adder, and its inputs, are those of \Cref{sec:largest_adder} (\Cref{fig:methodology-simple,tab:application}); \Cref{fig:methodology} gives the relation behind each of its steps.

\subsection{Logical circuit\label{sec:level_logical}}

The analysis at this level is the least constrained. Here we work solely with the logical circuits of the adder in Fig.~\ref{fig:adder}a, obtaining the circuit error by counting the error locations and their contributions (\Cref{tab:failure_probabilities,tab:distillation_quantities}). The distillation circuit discussed in Section~\ref{sec:distillation_circuit} sets the emission rate of a factory, $\Gamma_f$, and $N_f$ factories supply $N_f \Gamma_f$ $T$ states per cycle. The adder consumes four per forward stage and when the supply falls short of this consumption, every forward stage stalls with all its live patches idle until its $T$ states arrive. This is how the circuit error depends on the number of $T$-factories $N_f$, through the idle time of the adder imposed by the mean emission rate of the factories. The adder is not compiled at this level, in particular its $\mathrm{CNOT_L}$ gates are not addressed via selective rastering over the rows of logical patches. There is also no constraint due to movement. Since a site holds one patch of $N_L = 97$ atoms, and all atoms of the processor beyond a reservoir of 300 are free for the adder and the factories, the site budget of 100 and the atom budget of $10^4 = 100\,N_L + 300$ give the same limit.

\Cref{fig:factories} shows the three constraints at this level: within $p_C = 10^{-2}$, the largest adder has 22 bits, at $N_f=3$, bound by the sites.

\subsection{Compiled adder, factories on their own storage line ($s_f = 20$)\label{sec:level_isa20}}
At this level, the adder and the factory are compiled as two separate ISA programs. Each of the $N_f$ factories is the ISA program of the distillation of Section~\ref{sec:distillation_circuit}, used like a \texttt{DISTILL\_T} instruction. It is not merged into the program of the adder, which sees it only through its emission rate $\Gamma_f$, its $A_f$ atoms and its $s_f$ sites. The tool compiles the adder for every width from 3 to 31 bits, under the rules of the ISA. The moves bring the patches of each gate to the entangling line. Each $\mathrm{CNOT_L}$ layer is followed by one SE round, and the round of an $S$ gate by a second one. Every patch gets an SE round whenever possible, and no patch idles longer than \valIdleMax. From each program we keep its counts (SE rounds, reaction times, patch-rounds, sites), from which its error, duration and footprint follow. As at the logical level in Section~\ref{sec:level_logical}, a forward stage whose four $T$ states have not arrived at the mean rate $N_f\Gamma_f$ stalls with all its patches idle.

The error bound is the same as at the logical level at $p_C = 10^{-2}$, since it is mainly set by the idling of the adder while it waits for $T$ states, and compilation does not change their supply rate $N_f \Gamma_f$. What changes is the spatial footprint, as every added factory takes sites from the adder. We considered a first layout in which each factory keeps its own storage line, $s_f = 20$ sites. As shown in Fig.~\ref{fig:factories}, one factory then leaves room for an adder of width 21. However, its supply only allows a width of 15 within the error budget, and a second factory would shrink the room to a width of 14. Hence, the best layout is one factory and an adder of width 15, limited by the error.

\subsection{Compiled adder, factories sharing the storage line ($s_f = 10$)\label{sec:level_isa10}}
Without further optimization, the spatial layout has a serious impact on the width of the adder. We therefore introduce a second layout, in which the idle patches of a factory are stored on sites of the adder (stacking, up to $3$ patches per site), so that only its entangling line counts ($s_f = 10$). As in the previous level, the error bound remains the same and only the spatial footprint changes. Now, two factories fit next to an adder of 20 bits, again limited by the error (Fig.~\ref{fig:factories} and Table~\ref{tab:nmax}). Without further optimization, the site budget therefore costs the adder 2 bits with respect to the logical level.

\begin{table*}
  \caption{Key quantities at three levels (synchronized not shown), in cycles $\tau_\bullet$ unless stated. Atom-time and site-time costs in atom-cycles and site-cycles per $T$ state. A reaction time adds $m_\mathrm{RT} = \lfloor T_\mathrm{react}/\tau_\mathrm{idle} \rfloor$ cycles; $\tau_\mathrm{idle} = 5\,\tau_\bullet$ bounds the time a patch idles between two SE rounds in the compiled programs (the tool rejects more than \valIdleMax, and the longest wait of the synchronized adder is \qty{8.0}{\milli\second}), so that $m_\mathrm{RT}=0$.}
  \label{tab:key}
  \tablestyle
\begin{tabular}{@{}lccc@{}}
  \toprule
  & & \multicolumn{2}{c}{Compiled (ISA)} \\
  \cmidrule(lr){3-4}
  Quantity & Logical circuit & No stacking & Stacking \\
  \midrule
  Forward stage $t_s$ & \multicolumn{3}{c}{$18 + 2 m_\mathrm{RT} = 18$} \\
  Backward stage & \multicolumn{3}{c}{$6 + m_\mathrm{RT} = 6$} \\
  Consumption rate $r$ & \multicolumn{3}{c}{$0.222$ per SE round} \\
  Adder error $p_\mathrm{add}$, leading term & \multicolumn{3}{c}{$1.20 \times 10^{-5} n_\mathrm{add}^2$} \\
  Atom-time cost $A_f/\Gamma_f$ & \multicolumn{3}{c}{$2.0 \times 10^4$} \\
  Matched supply $N_f^*$ & \multicolumn{3}{c}{5 (4850 atoms)} \\
  \addlinespace
  Adder duration $T_\mathrm{add}/\tau_\bullet$ & $24 n_\mathrm{add} - 27$ & $24 n_\mathrm{add} - 28 + \lceil n_\mathrm{add}/5 \rceil$ & $24 n_\mathrm{add} - 28 + \lceil n_\mathrm{add}/5 \rceil$ \\
  Adder spatial footprint $S_\mathrm{add}$ & $3 n_\mathrm{add} + 3$ sites & $\approx 2.9 n_\mathrm{add} + 17$ sites & $\approx 2.9 n_\mathrm{add} + 17$ sites \\
  Factory spatial footprint $s_f$ & 10 sites & 20 sites & 10 sites \\
  Site-time cost $s_f/\Gamma_f$ & 200 & 410 & 200 \\
  Matched-supply footprint & 50 sites & 100 sites & 50 sites \\
  \bottomrule
\end{tabular}
\end{table*}

\subsection{Adder synchronized with its distillations\label{sec:level_isa_sync}}

As a further optimization, we compile an adder and its $N_f$ distillations as a single program on the $10\times10$ sites of $\mathsf{P}$. The two are synchronized, since they share their SE rounds and each round carries one step of the distillations along with the gates of the adder. A $T$ state is handed to the adder as soon as the checks of its distillation are measured (using the \texttt{DELIVER} instruction). The mean rate $\Gamma_f$ is thus replaced by the actual schedule, in which every wait of the adder for a $T$ state, or of a $T$ state for the adder, appears explicitly and is counted in the error. Space is shared as well. The distillations keep the first $N_f$ lines for their gates, and the adder fits its patches on the remaining ones, including the storage lines of the distillations.

\paragraph{Limits of the compiled levels.} One could expect the compiled levels, in which the factories run concurrently with the adder as a \texttt{DISTILL\_T} instruction, to be an upper bound of the synchronized adder. They are not, for two reasons. First, their space is static: a factory holds its $s_f$ sites for the whole adder, and the adder holds every site it ever uses. At $N_f = 3$, the $30$ sites of the factories and the $2.9\,n_\mathrm{add} + 17$ sites of the adder stop it at $n_\mathrm{add} = 17$. In the synchronized program, a site is held only while a patch is on it. The adder stores its patches on the storage lines of the distillations and on its own entangling line, and takes over the lines of the factories after their last batch, which brings it to $22$. The supply of $T$ states, on the other hand, is the same: with $N_f = 2$, both are limited by the error at $n_\mathrm{add} = 20$. Second, the compiled levels are optimistic in time and blind to conflicts. These levels count each round as one SE round of \valTse, whereas a synchronized round lasts \qty{5.1}{\milli\second} on average. They also do not check that the moves of the adder fit between the rounds of the factories.

The synchronized adder reaches the best $n_\mathrm{add}$ for $N_f = 1$ and $N_f = 2$, limited by the error. Matching the logical $n_\mathrm{add}$ for $N_f = 3$ requires an additional optimization. The entangling line of the adder also stores patches, which undergo their SE rounds there. During the $\mathrm{CNOT_L}$ and $S$ gates in which they do not take part, these patches are moved aside to the adjacent line. With this, we obtain $n_\mathrm{add} = 22$, the best width of the logical level, and fully recover the width lost while considering the spatial footprint as in Sec.~\ref{sec:level_isa20}.

\paragraph{Details added by synchronous description.} A \texttt{DISTILL\_T} instruction hides how the factory and the adder interleave; compiling them as one program exposes it, and the tool rejects the schedule as soon as one patch idles longer than \valIdleMax. Making both fit required the following changes.
\begin{itemize}
  \item \emph{One clock.} All the patches of $\mathsf{P}$, of the distillations and of the adder, undergo their SE round at the same time. An SE round is thus a tick of the whole program, and no patch passes from a round of one subroutine to a round of the other.
  \item \emph{$\mathrm{S_L}$ moments.} An $\mathrm{S_L}$ lengthens its round by $\SI{3.4}{\milli\second}$. When the distillations and the adder both have one, the $\mathrm{S_L}$ of the adder joins the fold of the distillations, on the same tilted AODs, and the patches it would sweep step aside. When only one of them has an $\mathrm{S_L}$, the other idles in that round.
  \item \emph{Distillation.} The round in which a $\mathrm{CNOT_L}$ layer and an $S$ stage met is split into a $\mathrm{CNOT_L}$ round and an $S$ round (rounds 10 and 11 of Fig.~\ref{fig:factory-circuit}), so that no round carries both a $\mathrm{CNOT_L}$ layer, with its moves, and a fold. With 5 or 6 distillations, the $S$ stages fold at once on the \valAODtilt{} tilted AOD pairs.
\end{itemize}
In the synchronous model, each SE round is a barrier for all the patches of $\mathsf{P}$. The program that the tool validates, with its idle times, sites, AODs and $\mathrm{S_L}$ sweeps, is therefore the one the hardware would ideally run, up to some control flow that we have accounted for differnetly.

\paragraph{Failure probability.} The tool counts the failure probability of the synchronized adder with the rules of \Cref{sec:isa_error}, over the patches of the adder only: its inputs, its carries and the $\ket{T}$ states delivered to it. The patches of the distillations are not charged, since their errors enter the infidelity $\varepsilon_\text{dist}$ of the delivered states. A delivered $\ket{T}$ state waits \valNidle{} SE rounds on average before its $\mathrm{CNOT_L}$ at $N_f=3$ and $n=22$, so that a $\mathrm{T_L}$ gate fails with probability \valFT{} on average (\Cref{par:t-gate-error}). The sum of these contributions is compared with $p_C$ to find the largest width $n_\mathrm{add}$.

At $N_f = 3$, the width is limited by space. However, the error is not far from its bound of $10^{-2}$. \Cref{fig:synchronized} breaks down the error at $N_f = 3$; the reaction time contributes nothing at $\qty{1}{\milli\second}$.

\paragraph{Number of distillations.} With $N_f$ distillations per batch (lines $0$ to $N_f-1$), the adder is compiled with
$\lceil 4(n-1)/N_f \rceil$ batches (Table~\ref{tab:distillations}). Fewer distillations leave more sites to the adder but
supply its $T$ states more slowly: with 3 the sites stop it at $n = 22$, and with 2 its error at
$n = 20$. From 4 distillations per batch, the factories supply more $T$ states than the adder consumes, and the error no longer bounds the width ($n_\mathrm{err} \geq 26$ at the logical level, Fig.~\ref{fig:factories}): only the sites do. A distillation batch then starts when the adder takes the first $T$ state of the previous batch, instead of at its delivery. Fewer distilled states then wait in storage, which leaves more sites to the adder and changes its duration by less than $3\%$. With 4, 5 and 6 distillations, the adder reaches $n = 18$, $14$ and $11$, against $17$, $12$ and $9$ when a batch starts at each delivery. As a margin for the retries of failed injections, each batch is lengthened by 2 or 4 SE rounds, which a distillation needs with probability $4.7\times10^{-3}$ and $3.7\times10^{-4}$ (Fig.~\ref{fig:factory}). With these margins, 3 distillations keep $n = 22$ ($p_{\mathrm{add}} = 9.69\times10^{-3}$ with 4 more rounds), and 1 or 2 distillations lose one bit.

\paragraph{Further improvements.} The schedule is not optimal. For instance, the adder performs its gates on line 9, far from the patches it stores near the factories. Taking line 6 as its entangling line shortens its moves and reduces its duration by about $2.5\%$ at $n = 22$, from \qty{3.57}{\second} to \qty{3.48}{\second}, within the same AOD budget. Other routing strategies could shorten it further. The number of distillations per batch can also adapt to the space the adder leaves: up to 4 while the adder is small, down to 2 as its patches fill $\mathsf{P}$. This reaches $n_\mathrm{add} = 23$ ($p_\mathrm{add} = 9.36\times10^{-3}$, \qty{3.97}{\second}, $9{,}409$ atoms), now limited by the error rather than by the sites: at $n_\mathrm{add} = 24$, $p_\mathrm{add} = 1.08\times10^{-2}$.

\begin{table}
  \caption{Largest width of the synchronized adder within $p_C = 10^{-2}$, versus the distillations per batch $N_f$ and
  the SE rounds added to each batch for failed injections, $T_\mathrm{react} = \valTreact$. From $N_f = 4$, a batch starts
  when the adder takes the first $T$ state of the previous one. Last rows: the theoretical
  analysis (Table~\ref{tab:nmax}), with its optimal number of factories.}
  \label{tab:distillations}
  \tablestyle
  \begin{tabular}{@{}lcccc@{}}
    \toprule
    $N_f$ & $+0$ & $+2$ & $+4$ & Binding \\
    \midrule
    6 & 11 & 11 & 11 & sites \\
    5 & 14 & 14 & 14 & sites \\
    4 & 18 & 18 & 18 & sites \\
    3 & 22 & 22 & 22 & sites \\
    2 & 20 & 19 & 19 & error \\
    1 & 15 & 14 & 14 & error \\
    \addlinespace
    logical circuit ($N_f = 3$) & 22 & & & sites \\
    mean rate, compiled ($N_f = 2$) & 20 & & & error \\
    \bottomrule
  \end{tabular}
\end{table}

\subsection{Estimated number of AODs\label{app:aod_count}}

One AOD pair is expected to generate up to 1000 traps. The ancillas of all the patches stay in \valAODancArr{} tweezer arrays of their own, each controlled by 2 AOD pairs, hence \valAODanc{} pairs, which move them in 3D between the planes (\Cref{app:physical}) and inside the $\mathsf{P}$ plane to perform the SE round or move idling ancillas during $S_L$ gates in the middle of an SE round. The data qubits are moved by regular AOD pairs, each carrying up to \valAODcap{} patches (each having 49 data atoms loaded in 49 traps). By looking at the synchronized adders with 1 to 6 distillations per batch, and the adaptive one, we estimated that we would need 6 to 10 regular AOD pairs to execute all our moves in parallel, but they could also execute with 4 AOD pairs at the cost of taking at most $4.1\%$ longer than with an unlimited number of pairs. We therefore went for \valAODreg{}, since the adders took at most $1.2\%$ longer. These constraints mainly come from moving the patches for the $\mathrm{CNOT_L}$ gate, where patches have to be moved close to each other, at the same time as others have to be moved out of the entangling lines used. A good scheduling of the atom position is therefore important to improve the number of movements that can be done in parallel, as well as diminishing the distance the patches have to cover. During $S$ stages, moving the patches impacted by the fold or the $CZ$ gates take at most 4 pairs, within the same \valAODreg{}. The distillations fold up to 15 patches at once with 3 distillations and 30 with 6, on \valAODtilt{} tilted AOD pairs; 4 suffice if the $S$ stages of 5 and 6 distillations are split over two rounds. At the end of an SE round, the measured data patches go to the measurement plane in \valAODinterArr{} inter-plane tweezer arrays of up to \valAODcap{} patches, each also controlled in 3D by 2 AOD pairs, hence \valAODinter{} pairs: up to $4N_f = 24$ patches during the adder and $2n_\mathrm{add}$, up to 46, for its final readout, in one trip of \qty{0.33}{\milli\second}. Five arrays would carry the 100 patches of the zone at once. The tool counts the tweezer arrays of every move, and of the moves overlapping the next instructions: a move that needs more is split into waves, and an overlapped move that finds no free array waits. At $n = 22$, none of the $697$ overlapped moves of the adder waits for lack of AOD pairs, and the largest demand is 5 regular AOD pairs in a plane. A fold whose patches do not fit on the \valAODtilt{} tilted AOD pairs is split into successive folds. At $n = 22$, none of the 141 folds needs more than 4 of them (28 use 4), and the adder's $\mathrm{S_L}$ joins the fold of the distillations 6 times.

\end{document}